\documentclass[a4paper, 12pt]{article}

\usepackage[left=1in,top=1in,right=1in,bottom=1in]{geometry}

\usepackage{graphicx}
\usepackage{rotating}
\usepackage{placeins}
\usepackage{tikz}
\usepackage{float}
\usepackage{epstopdf}
\usepackage{pdflscape}
\usepackage{booktabs}
\usepackage[flushleft]{threeparttable}
\usepackage{graphicx}
\usepackage{caption}
\usepackage{subcaption}
\usepackage{amsthm}

\usepackage{chngcntr}

\newtheorem{proposition}{Proposition}
\usepackage{amsmath, amsthm, amssymb}
\usepackage{bigints}
\usetikzlibrary{arrows.meta,calc}

\usepackage[T1]{fontenc}
\usepackage{tgpagella}

\usepackage{comment}
\usepackage{setspace}
\usepackage{enumitem}
\usepackage{accents}
\usepackage{sectsty}
\usepackage{pdfpages}

\usepackage{xcolor}

\usepackage[
  backend=biber,
  style=authoryear-comp,
  natbib=true,
  maxcitenames=2,
  mincitenames=1,
  maxbibnames=99,
  uniquelist=false,
  doi=false,
  url=true,
  isbn=false,
  eprint=false
]{biblatex}

\renewbibmacro*{in:}{}

\renewbibmacro*{date+extradate}{%
  \setunit*{\addperiod\space}%
  \printlabeldateextra}
\DeclareFieldFormat[article]{pages}{#1}
\DeclareFieldFormat[incollection]{pages}{#1}
\DeclareFieldFormat[inproceedings]{pages}{#1}
\DeclareFieldFormat[report]{pages}{#1}

\DeclareFieldFormat[article]{number}{\mkbibparens{#1}}

\renewbibmacro*{volume+number+eid}{%
  \printfield{volume}%
  \setunit*{\addspace}%
  \printfield{number}%
  \setunit{\addcolon}%
  \printfield{eid}}

\DeclareFieldFormat[article]{title}{\mkbibquote{#1}}
\DeclareFieldFormat[report]{title}{\mkbibquote{#1}}
\DeclareFieldFormat[misc]{title}{\mkbibquote{#1}}

\AtBeginBibliography{%
}

\usepackage[colorlinks=true,citecolor=violet,linkcolor=blue,urlcolor=blue]{hyperref}
\usepackage{bookmark}

\usepackage{titling}
\hypersetup{
  urlcolor=blue,
  citecolor=violet,
  linkcolor=blue,
  colorlinks=true,
  hyperfootnotes=true,
  raiselinks=false
}

\begin{document}
\title{Monetary Policy and Informal Labor Markets}

\author{
\shortstack{
Satadru Das\textsuperscript{1}\\
\small Reserve Bank of India
}
\qquad
\shortstack{
Chetan Ghate\textsuperscript{2}\\
\small ISI--Delhi, ISGH, \& CAMA
}
\qquad
\shortstack{
Subhadeep Halder\textsuperscript{3}\\
\small ISI--Delhi \& NYU Abu Dhabi
}
\\[6mm]
\shortstack{
Debojyoti Mazumder\textsuperscript{4}\\
\small Reserve Bank of India
}
\qquad
\shortstack{
Sreerupa Sengupta\textsuperscript{5}\\
\small Reserve Bank of India
}
\qquad
\shortstack{
Satyarth Singh\textsuperscript{6}\\
\small Reserve Bank of India
}
}

\date{\today}
\maketitle
\footnotetext[1]{%
\textbf{Das}: \href{mailto:satadrudas@rbi.org.in}{satadrudas@rbi.org.in};
\textbf{Ghate}: Corresponding Author, \href{mailto:cghate@isid.ac.in}{cghate@isid.ac.in};
\textbf{Halder}: \href{mailto:sh7991@nyu.edu}{sh7991@nyu.edu};
\textbf{Mazumder}: \href{mailto:debojyotim@rbi.org.in}{debojyotim@rbi.org.in};
\textbf{Sengupta}: \href{mailto:ssengupta1@rbi.org.in}{ssengupta1@rbi.org.in};
\textbf{Singh}: \href{mailto:satyarthsingh@rbi.org.in}{satyarthsingh@rbi.org.in}.
We thank V. Dhanya, Gautam Kumar Das, Michael Reiter, Barthélémy Bonadio,
Richard Dennis, Benjamin Moll, and Aditi Singh for detailed comments.
We thank seminar participants of the 6\textsuperscript{th} Asia KLEMS
Conference in Lonavala (June 2023), DEPR-RBI, the 2025 Indian Econometric
Society Meetings (TIES), the 2025 AIEFS Conference, the 2025 Labor-Macro
Workshop at Heriot-Watt University, the 2025 Philippine Economic Society
(PES) Meetings, the 2025 Delhi Macroeconomics Workshop at ISI-Delhi,
University of the Philippines School of Economics (UPSE), UIII
(Indonesia), the 2026 Shiv Nadar University Macro Conference, the
2026 CSW Asian Meetings of the Econometric Society, NYU Abu Dhabi, IGIDR, and the First Indo-Russian HSE-ISI Joint Workshop in Macroeconomics (2026) for
useful discussion. An earlier version of this study was funded by the Reserve Bank of India under the DRG Study Series (Study Number: 50). The authors acknowledge
the support received from the Reserve Bank of India. The opinions expressed in this paper are those of the authors and do not represent those of the Reserve Bank of India.
}
\vspace{-1.2cm}
\begin{abstract}
\footnotesize
\noindent 

Emerging market and developing economy labor markets are characterized by two salient yet ignored features: high self-employment in informal employment shares, and large public employment shares in formal employment. How do these features \textit{jointly interact} to affect monetary policy transmission (MPT)? Incorporating both features, we build a medium-scale NK-DSGE model with segmented (dual) labor markets and search and matching frictions. We derive the New Keynesian Phillips Curve (NKPC) and characterize analytically how its slope changes with the degree of formality in the economy. We identify a critical threshold of formality  before/after which the slope of the NKPC flattens/steepens. We calibrate the model to India and identify the mechanism behind how MPT can be unbundled and works through \textit{both} formal and informal labor markets in the presence of public employment and self-employment. Our analysis highlights new mechanisms behind the transmission of monetary policy in the presence of heterogeneous labor markets in EMDEs like India.  

\end{abstract}
Inflation Targeting, Business Cycles\\





\newpage

\newpage

\section{Introduction}\label{Intro}

Most emerging market and developing economy (EMDE) labor markets are characterized by two salient features: high informal employment shares in overall employment, mostly in the form of self-employment, and large public employment shares in formal employment. Structural features such as routine revisions in the public sector wage and varying degrees (or linkages) of informal product market participation in the production process are also prevalent. How do these features interact to affect monetary policy transmission
(MPT)? We address this by incorporating two important structural features into an otherwise standard medium-scale NK-DSGE model: large public employment shares in formal labor markets and large self-employment shares in informal labor markets.\footnote{In India, according to the 2025 Periodic Labor Force Dataset (\citet{plfs25}), roughly 10 percent of modern sector workers work in government / local body / public sector enterprises.} Allowing labor to be divided between public-formal, private-formal, casual,
and self-employed allows us to "unbundle" the MPT and study how aggregate economy-wide outcomes depend on the economy’s labor force composition. \\



Our paper yields new insights in the interaction between monetary policy and heterogenous labor markets. Analytically, we derive the New Keynesian Phillips curve (NKPC), and show that the aggregate marginal cost coefficient of the NKPC can flatten or steepen as formality changes. Formality changes the aggregate marginal cost coefficient through competing sectoral composition effects and the output-consumption ratio, leading to a calibrated higher level of  formality producing little change in aggregate inflation. Our analysis also highlights how the composition of employment (formal, informal) determines where the monetary policy adjustment occurs. The absence of a separate casual/self employment margin prevents an examination of how competitive informal wages and frictional casual hiring adjust differently to a monetary policy surprise. Understanding the mechanism behind sector specific transmission and an analytical characterization of the NKPC are our two major contributions.\\

\begin{figure}[htbp!]
    \centering
   
    \includegraphics[scale=0.13]{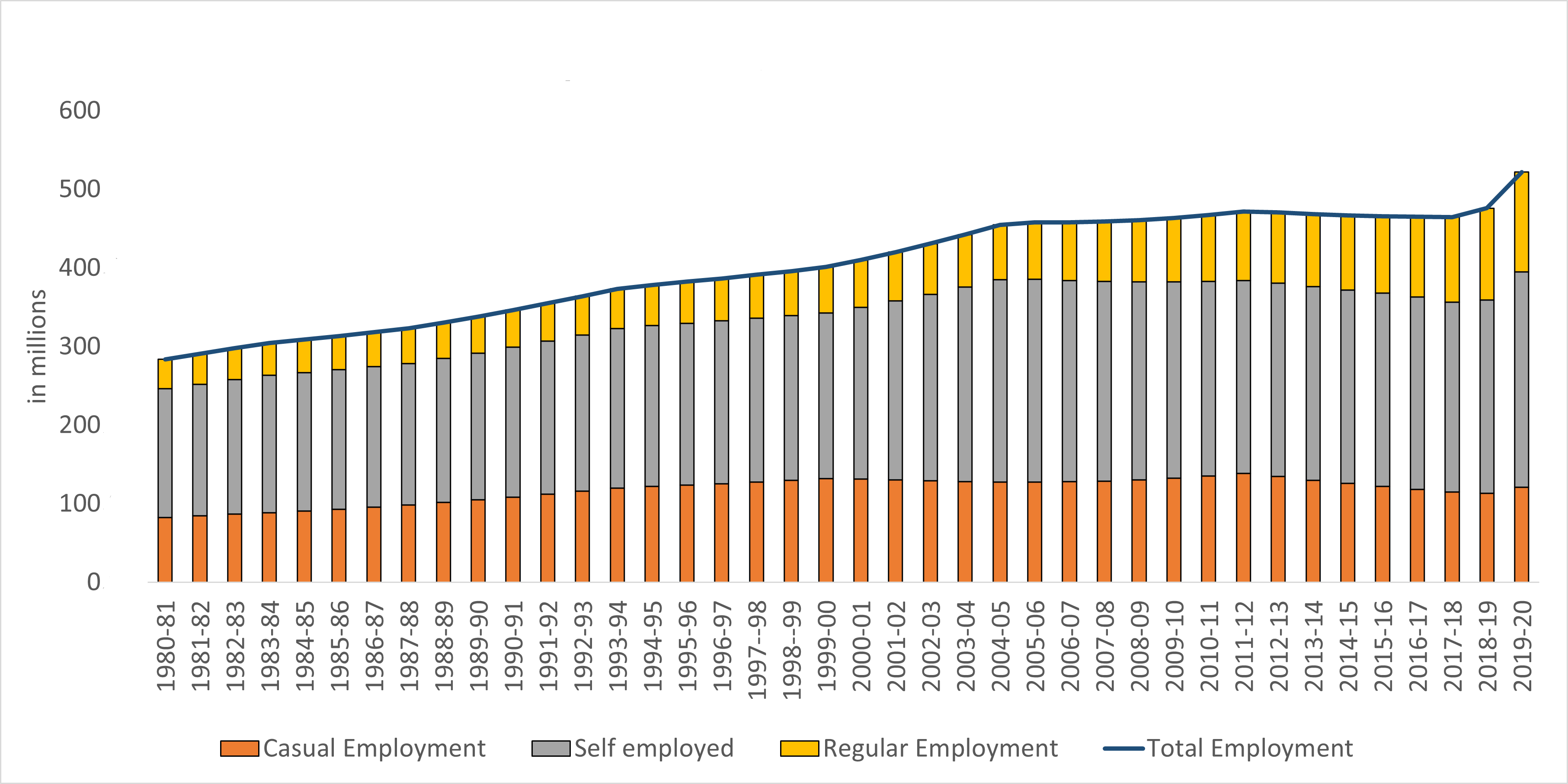}
    \caption{Composition of Total Employment}
    \label{fig:composition}
    \footnotesize Sources:  \citet{klems}, \citet{nss} ,\citet{plfs}  dataset; and Authors' calculations.
\end{figure}

 Figure \ref{fig:composition} uses the recently available and updated \citet{klems} dataset to depict formal and informal employment trends in the Indian economy, a large EMDE, between 1980-1981 and 2019-20. Informal employment consists of self-employed and casual workers, whereas formal employment consists of regular workers.\footnote{Based on the  Periodic Labor Force Survey (\citet{plfs}) 2022-23, 93.9 \% of the workers in the formal sector were regular, 6.3 \% were casual, and 0.01 \% were self-employed. In each of the previous years between 2017-2018 and 2021-22, more than 90 \% of the workers were regular-salaried. In the informal sector, in 2022-2023, only 10.4 \% of the workers were regular, 24 \% were casual, and 64.7 \% were self-employed. Hence, the formal sector is characterized predominantly by regular workers, while the informal sector is characterized predominantly by casual and self-employment. While a large proportion of regular employment is without contracts (58.2 \% in \citet{plfs} 2022-2023 based on Usual Principal Subsidiary Status (UPSS)), it is hard to ascertain whether these are high-salaried or low-salaried workers. By regular employment, we therefore include all workers with and without wage contracts (as classified by UPSS). One way to interpret regular workers without contracts is outsourced labor attached to the formal enterprise.} Figure \ref{fig:composition} shows that self-employment dominates the total employment structure.  Over time, its share has declined very slowly from 58\% in 1980-1981 to 53\% in 2019-20.\footnote{In India, a majority of the self-employed are engaged in agriculture, with an average share of 67 \%.} Casual workers constituted about 29 \% of employment in 1980-1981, which decreased to 23 \% during 2019-20. The share of informal employment (self-employment and casual) has declined very slowly over the years and still constitutes the bulk of employment today. Formal employment has increased from merely 13 \% in 1980-81 to 24 \% in 2019-20. This constitutes an annual average percentage increase of about $0.27$ \%, or one-fourth of one percent!\footnote{This is primarily driven by the formalization of workers in the manufacturing sector, where the share of regular employment has increased from 27 \% in 1980-81 to 50 \% in 2019-20.} Roughly constant informal and formal labor shares in India are also consistent with the experience of other middle-income economies where the size of the informal sector has not substantially shrunk (\citet{dixcarneiro2026trade}).\\

To capture the rich heterogeneity in the data, we build an NK-DSGE model that incorporates formal and informal labor markets that are segmented and characterized by search and matching frictions.  Our assumption that the labor market is segmented between formal and informal laborers is in line with the literature describing the labor market of emerging economies (\citet{gutierrez2019transitions}).\footnote{In Figure \ref{fig:transition} in Appendix \ref{Apnd_figures}, we plot the transition probabilities of different types of employment using data from the \citet{plfs} dataset from September 2018 to March 2024. These transition probabilities are reported in various issues of the \citet{plfs} Quarterly Bulletins published by the Ministry of Statistics and Program Implementation, and are only available for the urban sector. As can be seen in Figure \ref{fig:transition}, the transition probability for salaried (formal) employment into both casual and self-employment is very low (less than 4\%), but much higher (about 96\%) to other forms of salaried employment. Similarly, the transition probabilities from self-employment and casual employment (i.e., informal employment) to salaried employment are very low (about 2\%). These results are consistent with labor markets being segmented as shown in  Figure \ref{fig:composition} in which informal-formal employment shares are seen to be relatively constant over time.} Jobs in the formal sector are subject to search and matching frictions. In the informal sector, as in the data, there are self-employment and casual employment jobs. We assume that only casual jobs in the informal sector are subject to search and matching frictions. Wages in the self-employment sector are determined competitively. Adding informal labor via segmented labor markets allows us to study how each sector adjusts differentially to a monetary policy shock. In our model,  self-employment wages are competitively determined. This makes the informal sector volatile. The formal sector’s wages are Nash-bargained, and its jobs have lower job loss rates compared to the casual employment sector. While labor market responses depend on the interaction of several margins such as job-separation risk, wage determination, and competitive self-employment, the formal sector responds more slowly and is “cushioned" from monetary policy shocks. Homogeneous labor would average away these changes. \\



\subsection{Contribution of Our Paper}

 Our paper makes several contributions. First, we build on a growing literature on EMDEs using Dynamic Stochastic General Equilibrium (DSGE) models to study the importance of informal labor markets in shaping business cycles. We study the impact of monetary policy in an economy with a large informal labor market.\footnote{See \citet{alberola2020does}, \citet{batini2011monetary} and \citet{castillo2010monetary} for important contributions.} While DSGE models are widely used to study business cycles in emerging market economies and the Indian economy \citep{alberola2020does, gabriel2012estimated, gabriel2016estimated, ghate2018terms, banerjee2020monetary, bahl2025redistributive}, in many EMDE DSGE models (including the India NK-DSGE models cited here), the models are constructed \textit{without} reference to labor markets due to the lack of a comprehensive data set on formal and informal labor market indicators.\footnote{\citet{gabriel2012estimated}, and \citet{banerjee2020monetary} treat consumers as informal workers as a rule of thumb. The lack of labor market indicators means that the output gap is usually used as a measure of slack.}  In recent years, the \citet{klems} dataset has become publicly available and provides an annual time series of persons employed. The \citet{klems} database, with additional information from the National Sample Survey (\citet{nss}) and Periodic Labor Force Survey (\citet{plfs}) datasets, allows us to calculate the composition of total employment between regular workers (formal), and casual and self-employed workers (informal) in India, and therefore make our research possible.\footnote{As detailed in Appendix \ref{Apnd_dataset}, the \citet{klems}  dataset uses various rounds of the National Sample Survey (\citet{nss}) and the EUS (Employment-Unemployment Survey) to calculate regular, casual, and self-employment annually between 1980-81 and 2011-12. \citet{klems} uses the \citet{plfs} dataset, starting in 2017-18, to provide regular, casual, and self-employment series from 2017-18 onwards. The values between 2011-2012 and 2017-18 are interpolated.} Generating a novel set of stylized facts on labor market and business cycle dynamics for India -- using both KLEMS and CPHS -- is one of the contributions of our paper.\\

 One limitation of the \citet{klems} dataset is that it is available only at an \textit{annual} frequency. It is well recognized that a study of monetary policy requires higher-frequency data.
 To study the impact of monetary policy shocks at a higher frequency (monthly), we assemble high-frequency \textit{monthly} data using various macroeconomic and financial indicators.  The measure of the monetary shock is calculated using a methodology similar to \citet{coibion2019inflation}. The monthly informal employment data comes from the Consumer Pyramids Household Survey (\citet{cphs}) dataset compiled by CMIE, which provides monthly data on salaried workers, daily wage labor, and self-employment.\footnote{ Information about the \citet{cphs} dataset is relegated to Appendix \ref{Apnd_dataset}.  } In Section \ref{CPHS_data}, we use monthly \citet{cphs} data to measure total employment in the informal sector 
 and use it along with other macro variables available at a monthly frequency (with longer duration) to measure the impact of monetary policy shocks in a local projections (LP) framework.\footnote{The LP framework has increasingly been used to measure the effects of fiscal policy shocks  \citep{auerbach2013output,jorda2016time,ramey2018government} and monetary policy shocks \citep{coibion2019inflation} on macroeconomic variables, as the empirical strategy is free from misspecification issues found in VARs \citep{jorda2005estimation}.} Constructing a comprehensive monthly data set to generate impulse response functions is a contribution of our paper.\\

 
   
 
Second, our novel theoretical contribution is that we derive the aggregate New Keynesian Phillips Curve (NKPC) and analytically characterize the coefficient of the aggregate marginal cost term, which corresponds to the slope of NKPC. Under Rotemberg price adjustments, sectoral (formal, informal) inflation rates take the standard form: current sectoral inflation depends on future sectoral inflation, a demand scaling term, Rotemberg costs, and an "effective" markup-adjusted marginal cost gap (MC gap) relative to the flexible price benchmark (which adjusts for the formality/informality share). Importantly, the two (formal, informal) marginal cost coefficients  determine \textit{the slope} of the NKPC, and are a function of the degree of formality. Proposition~\ref{prop:formality_nkpc} formalizes this intuition analytically: essentially, adding formal varieties (or more formal labor) flattens the aggregate marginal cost relationship, while the informal contribution tends to steepen it. The resulting effect is
therefore not necessarily monotonic: depending on the strength of these forces, greater
formality can either flatten or steepen the slope of the NKPC as the flattening and deepening effects of changes cancel out. This may possibly account for why raising formality may not necessarily improve MPT.\\

 Third, for the quantitative analysis, we calibrate the model and provide model validation by matching key moments from the \citet{klems} data.  We use India as a laboratory for the quantitative analysis. While we conduct numerous experiments, we highlight how MPT works through both formal and informal labor markets, and are able to account for the differential impact of MPT on formal and informal labor market outcomes.  While our model matches the level targets closely, our fit of the cyclical targets are uneven, but match qualitatively. We run a series of policy counterfactuals. We show that higher public sector wages have a "cushioning" effect and mute the output losses from a contractionary monetary policy shock.  \\



In sum, our model provides a realistic and tractable framework to think about policy counterfactuals and the impact of monetary policy shocks via heterogeneous labor markets. Allowing labor to be divided between public-formal, private-formal, casual, and self-employed provides a transmission mechanism whose aggregate impacts depend on the economy’s labor force composition. This provides a richer understanding of why monetary policy might transmit very differently based on the labor composition across EMDEs like India.

\subsection{Literature Review}



Like \citet{alberola2020does}, we are interested in the implications of informality for inflation stabilization and monetary policy under inflation-targeting regimes. Like \citet{alberola2020does}, we also assume that labor markets are dualistic with search and matching frictions. However, we assume three different types of labor (regular (formal), casual (informal), and self-employed (informal)), which \citet{alberola2020does} do not. Our setup allows from jointly seperate frictional casual work from competitive self-employment. We also allow formal sector workers to search for public sector jobs. These features allow for an understanding of how the joint interaction between different types of formal and informal labor inputs affects monetary policy transmission. \\

Our NK-DSGE model incorporates some of the features of \citet{michaillat2014theory}.  He builds an NK-DSGE model to estimate the public employment multiplier in the US. He shows that the public employment multiplier doubles when the unemployment rate increases from 5\% to 8\% in the US.  While our model borrows some features from \citet{michaillat2014theory}, the focus of our study is different.  Like \citet{michaillat2014theory}, in our model, households derive utility from consuming a final private good and a public good. However, in \citet{michaillat2014theory}, there is only formal labor. Our focus is on monetary policy transmission with heterogeneous labor markets. Our treatment of heterogeneous labor inputs and wage determination is also related to \citet{cahucmarquewasmer2008}, who examine labor demand and wage bargaining in a matching framework with heterogeneous workers. Unlike their framework, our model distinguishes between formal private and public employment, casual labor, and self-employment. \\

While we build a RANK model, our paper contributes to a growing body of research exploring how monetary policy transmission is mediated through labor markets \citep{kaplan2018monetary,auclert2020micro, morrison2025does}. Related research has emphasized how interactions between labor-market frictions and other market imperfections can amplify aggregate fluctuations \citep{wasmerweil2004,petroskynadeauwasmer2013}.
Following the seminal contribution of \citet{kaplan2018monetary}, \citet{martinezcenteno2024monetary}    constructs a rich
two‐agent New Keynesian (TANK) model with labor informality to show how the high marginal propensity to consume (MPC) of informal workers can
amplify the impact of monetary policy on aggregate output and inflation. Utilizing detailed household‐level data from Peru’s National Household Survey, he shows that the MPC for informal workers is statistically higher than for formal workers. However, his model does not feature government spending or investment, important features of EMDEs. \\



An earlier literature uses RANK models to study the impact of monetary policy and informal labor markets  (\citet{batini2011monetary} and \citet{castillo2012inflation}). \citet{batini2011monetary} build a two-sector, formal-informal new Keynesian closed economy. Their model features labor and credit market frictions. These authors show that labor and financial market frictions make the time-inconsistency problem worse, highlighting the importance of commitment in economies with a large informal sector. \citet{castillo2012inflation} analyze the effects of informal labor markets on the dynamics of inflation and on the transmission of aggregate demand and supply shocks. Their NK DSGE model also features search and matching frictions. However, neither of these models differentiates between self-employment and casual employment dynamics; there is also no public sector employment, a key aspect of formal employment in EMDEs.   Our model allows us to examine how two informality margins interact with the structural characteristics of formal sector labor markets under monetary shocks.




\section{Stylized Facts on Indian Labor Markets}

In this Section, we produce key stylized facts governing Indian labor markets. Identifying these stylized facts has only recently become possible with the release of the \citet{klems} dataset. Due to space constraints, we confined the discussion to employment cycles in the modern sector (Table~\ref{tab:gavconst}). See Appendix \ref{Apnd_dataset} and Appendix~\ref{app:total_gva} for more details, and \cite{das2025monetary} for a fuller discussion on labor market dynamics and the Indian business cycle

\subsection{GVA and Employment: \citet{klems}, \citet{nss} and \citet{plfs} Datasets} \label{KLEMS_data}

 Real gross value added (GVA), our preferred proxy for GDP,  and regular, casual, and self-employment series for India for the period from 1980-81 to 2019-20 are obtained from \citet{klems} data with additional information from \citet{nss} and \citet{plfs} employment-unemployment survey rounds. We choose real gross value added (GVA) in the modern sector (manufacturing and services, including construction), and regular, casual, and self-employment (in numbers of people).\footnote{Our paper is not about the agriculture sector, so we exclude it from the main model analysis. For the sake of completeness, the corresponding results for total GVA are reported in
Appendix~\ref{app:total_gva}.} The cyclical components of GVA, RGDP, and the employment series are extracted using a full-sample asymmetric Christiano-Fitzgerald (CF) filter after removing a linear trend.\footnote{To extract a business cycle component from a time series model, $y_t$, two different approaches are used: frequency extraction and signal extraction. Under frequency extraction, one estimates the component of $y_t$ that fluctuates cyclically at a frequency in a range that corresponds to a business cycle between, for example, 1 and 8 years per cycle. This is done most efficiently by operating in the frequency domain. } The cyclical components of the variables are then used for correlations,  autocorrelations, standard deviations, relative standard deviations,  and the covariance.\\

\begin{table}[htbp!]

\centering
\begin{tabular}{@{}lllll@{}}
\toprule
\multicolumn{1}{|l|}{}                                                                         & \multicolumn{1}{l|}{\(\sigma_{x}\) } & \multicolumn{1}{l|}{\(\dfrac{\sigma_{x}}{\sigma_{GVA}}\)} & \multicolumn{1}{l|}{\(\rho_{x,GVA}\)}                 & \multicolumn{1}{l|}{ \(Cov(x,GVA)\) } \\ \midrule
\multicolumn{1}{|l|}{\textbf{Real GVA}}                                                        & \multicolumn{1}{l|}{0.40}          & \multicolumn{1}{l|}{1}                       & \multicolumn{1}{l|}{1}                           & \multicolumn{1}{l|}{0.16}       \\ \midrule
\multicolumn{1}{|l|}{\textbf{\begin{tabular}[c]{@{}l@{}}Regular   \\ Employment\end{tabular}}} & \multicolumn{1}{l|}{0.03}          & \multicolumn{1}{l|}{0.08}                     & \multicolumn{1}{l|}{0.8}                         & \multicolumn{1}{l|}{0.01}        \\ \midrule
\multicolumn{1}{|l|}{\textbf{\begin{tabular}[c]{@{}l@{}}Casual  \\  employment\end{tabular}}}  & \multicolumn{1}{l|}{0.02}          & \multicolumn{1}{l|}{0.073}                     & \multicolumn{1}{l|}{0.91}                        & \multicolumn{1}{l|}{0.01}       \\ \midrule
\multicolumn{1}{|l|}{\textbf{\begin{tabular}[c]{@{}l@{}}Self  \\  employment\end{tabular}}}    & \multicolumn{1}{l|}{0.008}          & \multicolumn{1}{l|}{0.020}                     & \multicolumn{1}{l|}{{0.17*}} & \multicolumn{1}{l|}{0.000}       \\ \midrule
                                                                   &                                              &  * indicates insignificance                                                &                                 \\ \bottomrule
\end{tabular}
\caption{Modern Sector GVA and Employment Cycles}
\caption*{
\footnotesize  Sources: \citet{klems}, \citet{nss}, \citet{plfs} dataset; and authors' calculations.
}
\label{tab:gavconst}
\end{table}

\begin{figure}[htbp!]
    \centering
    
\includegraphics[scale=0.71]{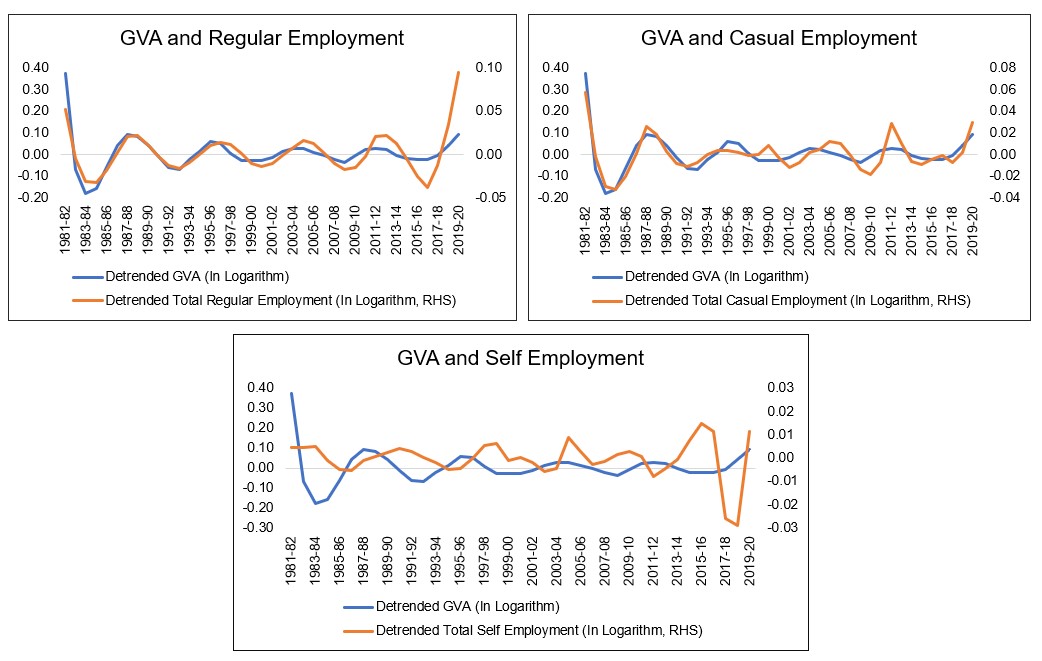}
\caption{Modern Sector GVA and Employment Dynamics: 1980 - 2020 
} 
      \label{fig:emp_gva_modern_const}
    \footnotesize Sources: \citet{klems}, \citet{nss}, \citet{plfs} dataset; and Authors' calculations.
\end{figure}

Table~\ref{tab:gavconst} reports the business-cycle moments
for modern-sector GVA. We find that regular employment  is pro-cyclical (covariance = 0.01). Self-employment is a-cyclical with respect to the real GVA cycle.\footnote{Self-employment in the modern sector with construction averages 44 \% between 1980 and 2019, and 36 \% during 2017-2019.} Casual employment is strongly pro-cyclical (covariance = 0.01), a result driven by the construction sector as it has emerged as the largest non-farm employment generator, rising from 6.6 \% of total employment in 1980-81 to 20.5 \% of total employment in 2019-20. Further, casual workers, on average, account for 76 \% of employment in construction. These results suggest that an upturn in the business cycle leads to a greater demand for both regular and casual workers (the latter driven by a greater demand for casual labor in the construction sector). As construction workers dominate the total pool of casual workers, this leads to the pro-cyclicality of casual employment and GVA. Table \ref{tab:gavconst} summarises these results.  Figure \ref{fig:emp_gva_modern_const} plots the modern sector GVA cycles against employment cycles. \\

\subsection{Impulse Responses using Linear Projections}\label{CPHS_data}

The primary focus of our paper is to study the impact of monetary policy transmission in an economy with heterogeneous labor markets. To supplement the stylized facts from Section \ref{KLEMS_data} with IRF analysis, we assemble high-frequency \textit{ monthly} data on various macroeconomic and macro-financial indicators. These include overnight indexed swap (OIS) rates, short-term and long-term benchmark interest rates, consumer price inflation, a multi-variable monthly economic activity indicator, an indicator of formal sector labor market tightness, and informal sector employment from the \citet{cphs} dataset compiled by CMIE. The data for interest rates, OIS, economic activity, and labor market tightness are from the period January 2010 to November 2019. The inflation data for the combined consumer price index are available from January 2012, while the employment data are only available from January 2014. Construction of the index of labor market tightness is described in Appendix \ref{Apnd_dataset}. \\

Using this data, we use a local linear projections (LLP) framework to identify the impact of a monetary policy shock on a variety of macroeconomic variables, including labor market indicators. Specifically, we estimate the following set of regressions.
\begin{equation}
    \triangle X_{t+h,t-1}= \alpha_{h}+\beta_{h}*(ee_{t})+\gamma*(\triangle X_{t-1,t-2})+\epsilon_{t}\hspace{0.4cm}\text{where $h$ = 1, 2,..., 40}
\end{equation}


In the model above, $X$ is a macroeconomic or macro-financial outcome variable, and $ee_{t}$ is the measure of the monetary policy shock. The coefficients $\beta_h$ are plotted against time to obtain the impulse response functions (IRFs) along with their confidence interval bands. The outcome variables analyzed in this model are short-term and long-term sovereign bond yields, the inflation rate as measured by the consumer price index - core (non-food, non-fuel), a high-frequency nine-indicator dynamic factor measure of economic activity which has been shown to track the year-on-year, quarterly GDP growth rate well \citep{bhadury2021constructing}, total informal sector employment, and formal sector labor market tightness. The level series of the economic activity indicator is seasonally adjusted, log-transformed, and de-trended using an asymmetric Christiano-Fitzgerald filter to obtain the cycles. The local linear projections are carried out on these cycles. The transformations on the other variables have been elaborated in the footnote.  \\


The measure of the monetary shock is calculated using a methodology similar to \citet{coibion2019inflation}. They use the movement of federal funds futures immediately after the announcement of monetary policy to calculate the unanticipated component of monetary policy. This strategy helps in filtering out the components of monetary policy that are in response to prevailing macroeconomic conditions and, therefore, already priced into future contracts. As a result, the movement in the yields of futures contracts immediately after the policy should represent innovations in the policy. However, in the case of India, there are no marketable futures contracts on the policy rate. To bypass this issue, the one-day change in the yield of one-month overnight indexed swap (OIS) contracts on the day of the policy is used as the measure of monetary policy surprise or innovation. The one-day change in yields of OIS contracts in India has been found to capture monetary policy or other macroeconomic shocks adequately; it has also been found to be an effective predictor of market reaction to monetary policy shocks \citep{das2020does}. In the present study, the monthly average of the shocks is used as the main explanatory variable.\footnote{\citet{lakdawala2025measuring} provide a novel method for the construction of shocks of monetary
policy in India. These authors use changes in OIS rates of different maturities and principal
component analysis to decompose monetary policy surprise measures into two factors: path and
target. When we constructed their ``path” measure by orthogonally rotating the principal
component, the correlation of the ``path” factor with some longer-term rates turns negative, which is
hard to interpret. Also, we compare the three measures (path, target, and our measure) using
a regression similar to \citet{kuttner2001monetary} to examine how they differ in their effect on short-term and
long-term interest rates. We find that our measure of policy surprise has a larger coefficient than the
decomposed factors. These results are available from the authors on request.}\\ 

The sample is restricted between January 2010 and November 2019 for the following reasons: first, the measure of the monetary policy shock, \textit{i.e.}, OIS data, is not available for all days prior to 2010. Second, the RBI undertook several unconventional monetary policy actions apart from changes in the policy rate from November 2019, which may complicate the relationship between OIS and the policy rate. Third, the study intends to avoid the COVID period.\\

\begin{figure}[htbp!]
    \centering
\includegraphics[scale=0.25]{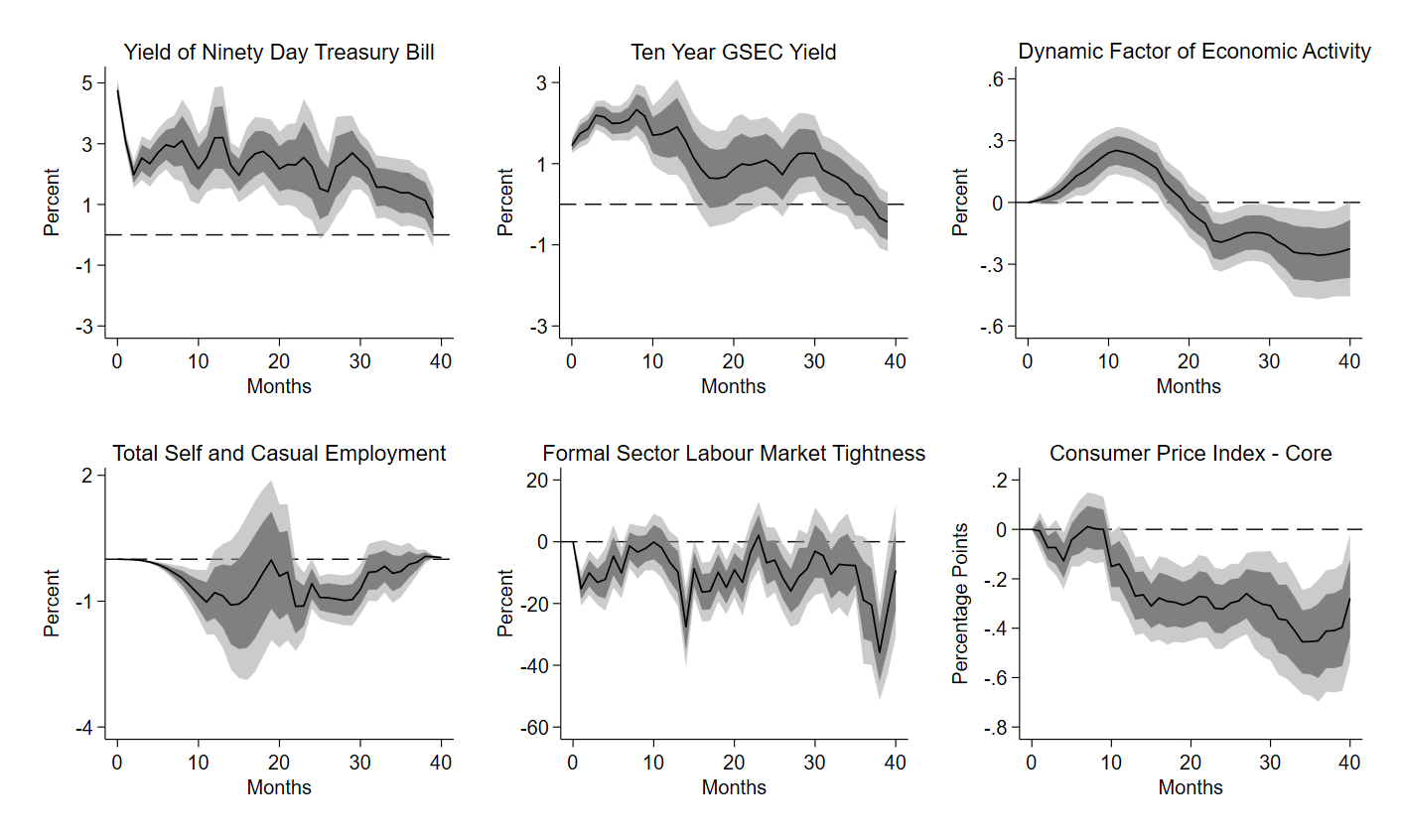}
     \caption{Local Linear Projections IRFs}
     \caption*{\footnotesize Note: Each panel plots the impulse response function (IRF) of the concerned variable to a one-standard-deviation shock in the monetary policy surprise variable. The lighter shaded area plots the 90 \% confidence interval of the impulse responses, while the darker shaded area plots one-standard-deviation confidence bands. All the panels except panel 6 are to be interpreted in terms of percentage change; panel 6 should be interpreted in terms of percentage point change. The \citet{cphs} publish data on total salaried employment as well, which can be a proxy for the formal sector. However, the IRFs for salaried employment are largely insignificant and volatile and therefore not reported here.}
     \footnotesize Source: Authors' calculations. 
  \label{fig:LLP}     
\end{figure}

The results of the empirical exercise are presented in the IRFs in Figure \ref{fig:LLP}. The black line plots the reaction of the macro variables to a one-standard-deviation shock in monetary policy. The darker shaded region is a one-standard-deviation confidence interval, and the lighter shaded region is the 90 \% confidence interval. The reaction of all the dependent variables should be interpreted in terms of percentage, except that of inflation, which is to be interpreted in terms of percentage points. The standard errors are obtained using Newey-West to make them robust to serial autocorrelation.\\

The first and second panels show the effect of a one-standard-deviation shock in monetary policy on short-term (T-Bill rates) and long-term government securities (10-year GSEC yield). The IRFs show that the effects are positive, immediate, and remain statistically significant for up to 40 months after the shock in the case of T-Bills and up to 18 months for GSECs. The third panel shows the effect of a monetary policy shock on output cycles as captured by the de-trended nine-indicator dynamic factor. The effect is initially positive for up to 15-16 months and then turns negative and remains negatively significant up to 40 months.\footnote{The official data on economic activity that is available at monthly frequency is the Index of Industrial
Production (IIP). However, IIP only captures the formal industrial sector, which contributes less than
a quarter of the overall GDP. The dynamic factor-based indicator we use captures a much larger
section of economic activity compared to IIP, as the latter is only a measure of industrial activity and
does not include the large service sector in India. In addition, IIP is not strongly correlated with GDP
growth, while the dynamic factor-based indicator tracks GDP growth with precision. Using IIP as a
gauge of economic activity also has several well-known drawbacks. It may also be mentioned that IIP
is one of the variables in the nine-indicator-based dynamic factor that we use in the paper.} The fourth panel shows a negative effect of the policy shock on informal employment. Informal employment falls from the $7^{th}$  month after the policy shock and remains negative up to 30 months, although it is not always statistically significant. The fifth panel plots the response of the index of labor market tightness to a positive policy shock. The impulse response is very volatile and statistically insignificant for most periods, although the response is largely negative, implying a reduction of tightness in the labor market. The last panel shows the response of core inflation to the policy. The impact is significant after about 10 months and remains negatively significant for the rest of the months.


\section{The Model}\label{Model}



Section \ref{CPHS_data} illustrates how monetary policy surprises lead to inflation outcomes via heterogeneous labor markets. This leads to the question: how does an economy with segmented and heterogeneous labor markets react to a monetary policy shock? To validate the IRFs and run policy experiments, we build a medium-scale NK-DSGE model with dual labor markets.  We calibrate the model to match moments of the Indian economy as presented in Table \ref{tab:gavconst}.
We use the calibrated model to understand the effect of a monetary policy shock on different types of employment. We show that the direction of the model-generated impulse response for relevant variables is largely in line with the empirically estimated impulses, estimated in Section \ref{CPHS_data}. We also study the outcomes from the monetary policy shock under different counterfactuals that capture different structural features of EMDEs. \\

\subsection{Final Good Production}\label{Final_good}

Our model features both formal private and public sector jobs, and casual and self-employment in the informal sector. As mentioned in the Introduction and shown in Figure \ref{fig:transition} in Appendix \ref{Apnd_figures}, Indian labor markets are highly segmented with very low transition probabilities between formal and informal employment.\footnote{See \citet{srivastava2019emerging}} Labor market segmentation means that households either supply hours in the formal sector or in the informal sector.\footnote{See \citet{esteban2021labor} for a structural life cycle model with equilibrium unemployment in a dual economy that models the effects of different labor market and fiscal policies, with workers moving across sectors. \citet{dixcarneiro2026trade} study the aggregate effects of trade reform in a model where informal labor markets are subject to search and matching frictions. } \\

The private final good, $p$, is produced by two types of monopolistically competitive intermediate good firms: formal intermediate good firms and informal intermediate good firms. The public good, $g$, is produced by formal labor, employed in the public sector ($L_{g,t}$). For simplicity, we assume that formal and informal intermediate goods are produced by $\phi$ and $1-\phi$ measures of monopolistically competitive firms, respectively. Formal firms are indexed by $i$ and informal firms are indexed by $j$. The production function of final good bundles \textit{formal} ($Y_F$) and \textit{informal} ($Y_I$) intermediate goods as follows,
\begin{equation}
Y_{t}=A\left[\left(\int_0^{\phi}{Y_{F,t}}(i)^{\frac{\epsilon-1}{\epsilon}}di\right)^{\frac{\epsilon}{\epsilon-1}}\right]^{\gamma}\left[\left(\int_{\phi}^{1}{Y_{I,t}}(j)^{\frac{\epsilon-1}{\epsilon}}dj\right)^{\frac{\epsilon}{\epsilon-1}}\right]^{1-\gamma}.
    \label{eq:final_production_fn}
\end{equation}
where $\epsilon$ is the common elasticity of substitution between formal varieties and informal varieties. The parameter $\gamma \in (0,1)$ depicts the importance of formal inputs in the production process. One way to interpret $(1-\gamma)$ is that it constitutes the production "linkage" between the informal intermediate input market and the final goods sector. A high value of $\gamma$ means that this linkage is small.\footnote{See \citet{castillo2010monetary}.} \\


We assume that the production of formal intermediate goods uses capital ($K_t$) and formal labor employed in the private sector ($L_p$). The production function of the formal $i^{th}$  firm is Cobb-Douglas and homogeneous of degree one. That is,
\begin{equation}
Y_{F,t}(i)=\Bar{z}_{F}z_{F,t} L_{p,t}(i)^{\alpha_F} K_t(i)^{1-\alpha_F}.
    \label{eq:formal_prod_fn}
\end{equation}
where $z_{F,t}$ is a time-dependent technology parameter of the formal sector, and $\bar{z}_{F}$ is the time-independent productivity parameter of the formal sector. The technology shock, $z_{F,t}$, is assumed to follow an AR(1) stochastic process (in logs).\footnote{Specifically, $ln(z_{F,t})=\rho_F ln(z_{F,t-1})+\varepsilon_{F,t}$.}The informal intermediate goods are produced by casual ($L_c$) and self-employed ($L_s$) workers. The production function $Y_{I,t}(j)$ is also Cobb-Douglas and is homogeneous of degree one,
\begin{equation}
Y_{I,t}(j)=\Bar{z}_{I}z_{I,t} L_{c,t}(j)^{\alpha_I} L_{s,t}(j)^{1-\alpha_I},
    \label{eq:informal_prod_fn}
\end{equation}
where $z_{I,t}$ is the time-dependent technology parameter of the informal sector, and $\bar{z}_{I}$ represents a time-independent productivity differential between the formal and informal sectors. By assumption, the informal sector uses an inferior time-independent technology compared to the formal sector. This implies $\bar{z}_{F}>\bar{z}_{I}$. Following \citet{fernandez2015informal}, we assume that the technology shock in the informal sector is related to the technology shock in the formal sector, as there is a pass-through of technological development from the formal to the informal sector. The relation is as follows: $z_{I,t}=z_{I,t-1}^{\rho_I} z_{F,t}^\omega$, where $0<\rho_I<1$ and $0<\omega<1$.\\

Monopolistically competitive firms face a quadratic Rotemberg price adjustment cost, given by $\psi>0$.\\

The total cost, $TC_t$ faced by a final good firm is 
\begin{equation}
TC_t=\int_0^{\phi}P_{F,t}(i)Y_{F,t}(i)di+\int_{\phi}^1P_{I,t}(j)Y_{I,t}(j)dj
    \label{eq:total_cost}
\end{equation}
where $P_{F,t}(i)$ is the price of $i^{th}$ variety of formal intermediate goods and $P_{I,t}(j)$ is the price of the $j^{th}$ variety of the informal intermediate good. The firm minimizes $TC_t$ with respect to $Y_{F,t}(i)$ and $Y_{I,t}(j)$ subject to the production function described in equation (\ref{eq:final_production_fn}). The first-order conditions (FOC) and the zero profit condition result in the demand equations for the formal and informal intermediate goods
\begin{equation}
Y_{F,t}(i)=\frac{P_t}{P_{F,t}}\left(\frac{P_{F,t}(i)}{P_{F,t}}\right)^{-\epsilon}\gamma Y_t
\label{eq:demand_eqs_formal}
\end{equation}
and, 
\begin{equation}
Y_{I,t}(j)=\frac{P_t}{P_{I,t}}\left(\frac{P_{I,t}(j)}{P_{I,t}}\right)^{-\epsilon}(1-\gamma) Y_t
\label{eq:demand_eqs_informal}
\end{equation}
where $P_t$, $P_{F,t}$, and $P_{I,t}$ are the price indices of the final good, formal intermediate good, and informal intermediate good, respectively. The price indices are defined as follows.

\begin{align}
    \
    P_t=\frac{1}{A\gamma^\gamma(1-\gamma)^{1-\gamma}}P_{F,t}^\gamma P_{I,t}^{1-\gamma}
    \label{eq:Agg_Price}
    \\
    P_{F,t}^{1-\epsilon}=\int_0^\phi P_{F,t}(i)^{1-\epsilon}di
    \label{eq:For_Price}
    \\
    P_{I,t}^{1-\epsilon}=\int_\phi^1 P_{I,t}(j)^{1-\epsilon}dj.
    \label{eq:Inf_Price}
    \
\end{align}

\noindent The terms of trade (${TT}_t$) between goods of the informal and formal sectors are defined as $\frac{P_{I,t}}{P_{F,t}}$. The per-unit formal good's cost deflated by the final good's price ($\frac{P_{F,t}}{P_t}$) can be expressed as a function of ${TT}_t$. Similarly, $\frac{P_{I,t}}{P_t}$, can be written as a function of ${TT}_t$ in the following way: 
\begin{align}
    \
    {\frac{P_{F,t}}{P_t}=A\gamma^\gamma (1-\gamma)^{1-\gamma} {{TT}_t}^{-(1-\gamma)}}
    \label{eq:real_for_cost}
    \\
   {\frac{P_{I,t}}{P_t}=A\gamma^\gamma (1-\gamma)^{1-\gamma} {{TT}_t}^{\gamma}.}
    \label{eq:real_infor_cost}
    \
\end{align}

\subsection{Labor Markets}\label{labor_market}
Job seekers in the formal labor market search for private and government jobs. In India, according to the 2025 Periodic Labor Force Dataset \citep{plfs25}, roughly 10 percent of modern (i.e., formal) sector workers work in government / local body / public sector enterprises. We assume that formal (private and public) and informal (casual) labor markets are subject to search and matching frictions. Firms and the government both search for workers by posting costly vacancies, and unemployed workers search for jobs. The term $\chi_F\bar{z}_F z_{F,t}$ is the cost of posting a vacancy faced by private firms in the formal sector. For public sector jobs, the cost of posting a vacancy is given by $\chi_g\bar{z}_g z_{F,t}$. Unemployed formal workers simultaneously search for private and government jobs, and only a fraction of them are matched through a common matching function. We assume that the job break rates of private and public jobs are different: the private sector job break rate ($\lambda_p$) is greater than the public sector job break rate ($\lambda_g$).  \\

In the informal labor market, only casual jobs face a search and matching friction. Self-employed workers in the informal sector face a competitive labor market. Therefore, in the case of self-employment, the labor market clears from the demand side. Firms in the informal sector are looking for casual workers to fill costly vacancies. The cost of posting a vacancy to hire a casual worker in the informal sector is $\chi_I\bar{z}_I z_{I,t}$. Unemployed informal workers search for jobs. Through a matching function, a fraction of them end up being matched. The job break rate of the casual jobs is $\lambda_c$. The matching function is given by
\begin{equation}
    M_{j',t}=M_{0j'}(U_{j't}^{\eta_{j'}}+V_{j't}^{1-\eta_{j'}})^\frac{1}{\eta_{j'}}, 
    \label{eq:matching_fn}
\end{equation}
where $j'\in \{F,I\}$, and $M_{0j'}$ is the matching efficiency.\footnote{We assume that the matching function is CES, with $\frac{1}{1-\eta_j'}$ as the substitution elasticity where $\eta_j<0$. See \citep{stevens2007new}. This specification is useful as it keeps the probability of a job (or worker) matching bounded between $0$ and $1$.}  The probability that unemployed workers face being matched with a job is 
\begin{equation}
f_{j'}(\theta_{j',t})=\frac{M_{j',t}}{U_{j't}}=M_{0j'}(1+\theta_{j',t}^{\eta_{j'}})^\frac{1}{\eta_{j'}}.
    \label{eq:match_prob_worker}
\end{equation}
Similarly, the probability that vacant firms face of being matched with a worker is 
\begin{equation}
q_{j'}(\theta_{j',t})=\frac{M_{j',t}}{V_{j't}}=M_{0j'}(1+\theta_{j',t}^{-\eta_{j'}})^\frac{1}{\eta_{j'}}.
    \label{eq:match_prob_vacancy}
\end{equation}
Labor dynamics of formal sector workers and casual workers can now be defined.\footnote{While the measures of formal and informal labor are given by $\phi$ and $1-\phi$, respectively, each type of labor is normalized to one when describing the dynamics of the formal and informal labor markets in equations (\ref{eq:lab_dyn_for}) and (\ref{eq:lab_dyn_infor}). This representation is possible because of the market-segmentation assumption, whereby workers cannot switch between formal and informal employment.} This has two parts in a frictional labor market: workers who retain their jobs and workers who are newly employed from the unemployed pool. For the formal sector, the labor dynamics that a household faces are given by
\begin{equation}
L_{p,t}+L_{g,t}=(1-\lambda_p) L_{p,t-1}+(1-\lambda_g) L_{g,t-1}+\left(1-(1-\lambda_p) L_{p,t-1}-(1-\lambda_g) L_{g,t-1}\right)f_F(\theta_{F,t}).
    \label{eq:lab_dyn_for}
\end{equation}
Similarly, for casual labor in the informal sector, the dynamics are given by
\begin{equation}
L_{c,t}=(1-\lambda_c)L_{c,t-1}+(1-(1-\lambda_c)L_{c,t-1}-L_{s,t})f_I(\theta_{I,t}).
    \label{eq:lab_dyn_infor}
\end{equation}
The total number of casual laborers at time $t$ equals the number of casual workers who retain their jobs from the last period plus the number of newly employed casual workers matched from the unemployed pool of informal laborers. The level of unemployment of formal and informal workers is given by:
\begin{equation}
U_{F,t}
=
1
-
(1-\lambda_p)L_{p,t-1}
-
(1-\lambda_g)L_{g,t-1},
\end{equation}
\begin{equation}
U_{I,t}
=
1
-
(1-\lambda_c)L_{c,t-1}
-
L_{s,t}.
\end{equation}
\subsection{Households}\label{HHs}
 
 Following \citet{alberola2020does} and \citet{batini2011monetary}, an infinitely lived household has both formal and informal types. We assume that the formal ($F$) and informal ($I$) sectors have employment that is of two types each. 
Households derive utility from consuming the final private good ($C$) and a public good ($g$). The household's expected utility function follows \citet{michaillat2014theory}, and is given by  
\begin{equation}
\mathbb{E}_0 \sum_{t=0}^{\infty} \beta^t \left[ln\, C_t+\chi ln\, g_t\right]
    \label{eq:utility}
\end{equation}
where $\chi>0$ is the exogenous preference parameter for the public good, and $\beta$ is the discount factor. Since the labor market is segmented, households choose labor hours in private or public employment within the formal sector and between self-employed or casual employment categories within the informal sector. 
Households supply a fixed proportion, $\phi$, and $1-\phi$, of labor hours to both the formal and informal labor employment, respectively. Households also invest in the capital stock and one-period risk-free bonds. The household owns both the informal and formal firms, and their labor income is taxed at the constant rate, $\tau \in (0,1)$, on formal wage income. \\

The household budget constraint is

\begin{equation}
\begin{split}
    C_t+\phi I_t+\frac{B_t}{P_t}=\phi(1-\tau)\left(w_{p,t}L_{p,t}+w_{g,t}L_{g,t}\right)+(1-\phi)\left(w_{c,t}L_{c,t}+w_{s,t}L_{s,t}\right) \\ +R_{t-1}\frac{B_{t-1}}{P_t}+\phi r_t K_t +\phi \Pi_{F,t}+(1-\phi) \Pi_{I,t},
\end{split}
    \label{eq:hbc}
\end{equation}

\noindent where $I_t$ is investment in the capital stock, $B_t$ is the nominal bond holding of riskless one-period bonds, $P_t$ is the price of the final good, $R_t>1$ is the gross nominal return from holding bonds, $r_t$ is the return from capital, $\Pi_{F,t}$ is the profit from formal firms and $\Pi_{I,t}$ is the profit from informal firms. The aggregate capital stock grows according to 
\begin{equation}
K_{t+1}=I_{t}+(1-\delta)K_{t},
    \label{eq:capital_dyn}
\end{equation}
where $\delta \in (0,1)$ is the depreciation rate. 
Households maximize inter-temporal utility (\ref{eq:utility}) subject to equations (\ref{eq:hbc}), (\ref{eq:capital_dyn}), (\ref{eq:lab_dyn_for}) and (\ref{eq:lab_dyn_infor}) with respect to \{$C_t, b_t,K_{t+1},L_{p,t},L_{g,t},\\  L_{c,t}, L_{s,t}$\}, respectively. As shown in Appendix (\ref{Apnd_theory}), \textcolor{black}{the first-order condition (FOC) with respect to current consumption is:}
\begin{equation}
    \zeta_{C,t}=\frac{1}{C_t}.
    \label{eq:foc_hhs_1}
\end{equation}
\textcolor{black}{Using the FOC with respect to current consumption and the nominal bond holding, we get equation (\ref{eq:foc_hhs_2}):}
\begin{equation}
    \frac{1}{R_t}=\beta\mathbb{E}_t\left[\frac{C_{t}}{C_{t+1}}\frac{P_{t}}{P_{t+1}}\right].
    \label{eq:foc_hhs_2}
\end{equation}
Equation (\ref{eq:foc_hhs_3}) is the FOC with respect to $K_{t+1}$ (using equation (\ref{eq:foc_hhs_1})):
\begin{equation}
\beta\mathbb{E}_t\left[\frac{\zeta_{C,t+1}}{\zeta_{C,t}}(r_{t+1}+1-\delta)\right]=1.
    \label{eq:foc_hhs_3}
\end{equation}
Equations (\ref{eq:foc_hhs_2}) and (\ref{eq:foc_hhs_3}) lead to the standard household's Euler equations for consumption and bond holdings, respectively:
\begin{equation}   1=\beta\mathbb{E}_{t}\left[\dfrac{C_{t}}{C_{t+1}}(1-\delta+r_{t+1})\right]
\end{equation}
\begin{equation}
       \dfrac{1}{R_{t}}=\beta\mathbb{E}_{t}\left[\dfrac{C_{t}}{C_{t+1}}\dfrac{1}{1+\pi_{t+1}}\right]
\end{equation}
   
{Unemployed formal workers search for private and public formal jobs through a common formal matching market. The FOC with respect to formal labor supply in the private sector is given by equation (\ref{eq:l_p_household_opt}):
\begin{equation}
     \zeta_{F,t}=(1-\tau)w_{p,t}\zeta_{C,t}+\beta\mathbb{E}_t \left[(1-\lambda_p)\zeta_{F,t+1}(1-f_F(\theta_{F,t+1}))\right].
    \label{eq:l_p_household_opt}
\end{equation}
Equation (\ref{eq:l_p_household_opt}) says that optimizing households equate the flow return from a private formal job, $\zeta_{F,t}$,  to the utility value of the after-tax wage, $(1-\tau)w_{p,t}\zeta_{C,t}$, plus the discounted flow value of a job in the next period, given that the job is retained, net of the loss in flow value from any additional job creation ($f(\theta_{F,t+1})\zeta_{F,t+1}$), which does not happen if the job is retained.\footnote{If a formal worker loses a job the worker returns to a common formal search pool. Hence the value of retaining an existing formal job depends on how difficult it is to obtain another formal job. If $(f_F(\theta_{F,t+1}))$ falls, rematching becomes more difficult and $1-f_F(\theta_{F,t+1})$ rises, increasing the value of retaining a secure job. This means a larger wage premium is required.}\\

\textcolor{black}{The FOC with respect to the public sector's formal labor supply is given by equation (\ref{eq:l_g_household_opt}):}
\begin{equation}
     \zeta_{F,t}=(1-\tau)w_{g,t}\zeta_{C,t}+\beta\mathbb{E}_t \left[(1-\lambda_g)\zeta_{F,t+1}(1-f_F(\theta_{F,t+1}))\right].
    \label{eq:l_g_household_opt}
\end{equation}
As in the case of equation (\ref{eq:l_p_household_opt}), equation (\ref{eq:l_g_household_opt}) implies that optimizing households equate the flow return from a formal public job, to the utility value from an after-tax public wage, $(1-\tau)w_{g,t}\zeta_{C,t}$, plus, the discounted flow value of the job from the next period adjusting for the loss of flow value from any additional formal sector job creation ($f(\theta_{F,t+1})\zeta_{F,t+1}$) which does not happen if the job is retained in the next period.\\

Similar to the above FOCs, the FOC with respect to $L_{c,t}$ is given by   equation(\ref{eq:l_c_household_opt}), with similar intuition as above:
\begin{equation}
     \zeta_{I,t}=w_{c,t}\zeta_{C,t}+\beta\mathbb{E}_t \left[(1-\lambda_c)\zeta_{I,t+1}(1-f_I(\theta_{I,t+1}))\right].
    \label{eq:l_c_household_opt}
\end{equation}
Self-employed labor supply is given by the following FOC:
\begin{equation}
 \zeta_{I,t}=\frac{w_{s,t}}{f_I(\theta_{I,t})}\zeta_{C,t}.
  \label{eq:l_s_household_opt}
\end{equation}
There are no search and matching frictions in self-employment. The self-employed wage rate is competitively determined. On the margin, informal workers equate the flow return from being self-employed,  $\zeta_{I,t}$, with the utility value of the self-employed wage, $w_{s,t}$, adjusted for the probability that unemployed workers face of being matched with a job, $f_I(\theta_{I,t})$. The term $f_I(\theta_{I,t})$ in the term $\frac{w_{s,t}}{f_I(\theta_{I,t})}$ converts the payoff from one certain unit of self-employment into units of one expected casual match.

\subsection{Profits and Wages}\label{Profit_wage}
We now describe the formal and informal firm's profit maximization and wage determination problems. We provide details of the derivations in Appendix \ref{appendix_formal_firm} and \ref{appendix_informal_firm}. 

\subsubsection{Formal Firms}
The discounted sum of the infinite profit stream for formal firms (indexed by $i$) is given by
\begin{equation}
\begin{split}
\Lambda_{F,t}(i)=& \mathbb{E}_0\sum_{t=0}^\infty \beta^t \zeta_{C,t}\left[\frac{P_{F,t}(i)}{P_t}Y_{F,t}(i)-w_{p,t}L_{p,t}(i)-r_tK_t(i)-\right.\\ & \left. \chi_F \bar{z_F} z_{F,t} V_{p,t}(i)-\frac{\psi_F}{2} \left(\frac{P_{F,t}(i)}{P_{F,t-1}(i)}-1\right)^2\frac{1}{\zeta_{C,t}}\right].
\end{split}
    \label{eq:profit_formal}
    \end{equation}
The formal firm $i$ maximizes, profits, $\Lambda_{F,t}(i)$, with respect to $L_{p,t},  K_t(i),V(i)_{p,t}(i), {P_{F,t}(i)}$ subject to equations (\ref{eq:formal_prod_fn}), (\ref{eq:demand_eqs_formal}) and (\ref{eq:lab_dynamics_formal_firm}). The FOC for formal labor in the private formal sector firm is given by equation (\ref{eq:l_p_firm_opt}): 
\begin{equation}
    \mu_{F,t}(i)\left[\alpha_F\bar{z}_F z_{F,t} \left(\frac{K_t(i)}{L_{p,t}(i)}\right)^{1-\alpha_F}\right]=w_{p,t}+\mu_{p,t}-\beta (1-\lambda_p) \mathbb{E}_t\left[\frac{C_t}{C_{t+1}}\mu_{p,t+1}\right]
    \label{eq:l_p_firm_opt}
\end{equation}
The LHS of equation (\ref{eq:l_p_firm_opt}) is the marginal product of a formal worker to a formal firm $i$. The first term on the RHS of equation (\ref{eq:l_p_firm_opt}) is the formal wage ($w_{p,t}$); the second term on the RHS is the discounted \textit{net} shadow price of labor. At period $t$, the labor demand for firm $i$ is $L_{p,t}(i)$, of which $(1-\lambda_p)L_{p,t-1}$ employees are carried forward from the previous period. At period $t$, the additional labor intake by a firm is $L_{p,t}-(1-\lambda_p)L_{p,t-1}$. Hence, the flow shadow price of labor ($\mu_{p,t}$) for period $t$ is adjusted by the shadow price of labor, which is carried over to the next period.\\

The FOC with respect to physical capital for the formal intermediate good producing firm equates the marginal product of capital (LHS) to the rental rate (RHS):
\begin{equation}
   \mu_{F,t}(i)\left[(1-\alpha_F)z_{F,t}\bar{z}_F\left(\frac{L_{p,t}(i)}{K_t(i)}\right)^{\alpha_F}\right]=r_t
   \label{eq:k_f_firm_opt}
\end{equation}


\noindent The optimal vacancy posting for a formal intermediate good (the FOC with respect to $V_{p,t}(i)$) producing firm is given by equation (\ref{eq:formal_vacancy_firm_opt}):
\begin{equation}
    \mu_{p,t}(i)q_{F}(\theta_{F,t})=\chi_F\bar{z}_F z_{F,t}
    \label{eq:formal_vacancy_firm_opt}
\end{equation}
\noindent On the margin, a formal firm equates the marginal benefit of posting an additional vacancy (LHS) to the marginal cost (RHS).\\ 

\noindent The intermediate good-producing firms enjoy price-setting power as they face a monopolistically competitive product market. Taking the FOC with respect to $(P_{F,t}(i)$ gives the price-setting equation of the firm. This is in equation (\ref{eq:price_formal_firm_opt}) below:

\begin{align}
\frac{P_{F,t}(i)}{P_t}
={}&
\mu_{F,t}(i)\frac{\epsilon}{\epsilon-1}
+
\frac{1}{\gamma}\frac{\psi_F}{\epsilon-1}
\frac{C_t}{Y_t}
\frac{P_{F,t}}{P_t}
\left(\frac{P_{F,t}(i)}{P_{F,t}}\right)^\epsilon
\nonumber\\
&\quad\times
\Bigg[
\beta\mathbb{E}_t
\left[
\left(
\frac{P_{F,t+1}(i)}{P_{F,t}(i)}-1
\right)
\left(
\frac{P_{F,t+1}(i)}{P_{F,t}(i)}
\right)
\right]
\nonumber\\
&\qquad\qquad
-
\left(
\frac{P_{F,t}(i)}{P_{F,t-1}(i)}-1
\right)
\left(
\frac{P_{F,t}(i)}{P_{F,t-1}(i)}
\right)
\Bigg].
\label{eq:price_formal_firm_opt}
\end{align}

Equation (\ref{eq:price_formal_firm_opt}) shows that the relative price ($\frac{P_{F,t}(i)}{P_t}$) is a function of the shadow price of the formal good ($\mu_{F,t}(i)$) multiplied by the demand elasticity of the formal good ($\frac{\epsilon}{\epsilon-1}$) plus the cost associated with the change in price as monopolistically competitive firms face a Rotemberg price adjustment cost. The aggregate price index, $P_t$, is given by equation (\ref{eq:Agg_Price}).\\

\subsubsection{Informal Firms}

The discounted profit stream for an informal firm (indexed by $j$) is given by
\begin{equation}
\begin{split}
\Lambda_{I,t}(j)=& \mathbb{E}_0\sum_{t=0}^\infty \beta^t \zeta_{C,t}\left[\frac{P_{I,t}(j)}{P_t}Y_{I,t}(j)-w_{c,t}L_{c,t}(j)-w_{s,t}L_{s,t}(j)-\right.\\ & \left. \chi_I \bar{z_I} z_{I,t}V_{c,t}(j)-\frac{\psi_I}{2} \left(\frac{P_{I,t}(j)}{P_{I,t-1}(j)}-1\right)^2\frac{1}{\zeta_{C,t}}\right].
\end{split}
    \label{eq:profit_informal}
\end{equation}
The informal firm $j$ maximizes, profits, $\Lambda_{I,t}(j)$, with respect to $\{P_{I,t}(j), L_{c,t}(j), L_{s,t}(j), V_{c,t}(j)\}$ subject to equations (\ref{eq:informal_prod_fn}) and (\ref{eq:demand_eqs_informal}). The FOCs of the informal firms are given by \textcolor{black}{equations (\ref{eq:l_i_firm_opt}) to (\ref{eq:price_informal_firm_opt}).}\\

\noindent \textcolor{black}{The demand for casual labor is determined by the FOC with respect to $L_{c,t}(i)$ and is given by equation (\ref{eq:l_i_firm_opt}):}
\begin{equation}
    \mu_{I,t}(j)\left[\alpha_I\bar{z}_I z_{I,t} \left(\frac{L_{s,t}(j)}{L_{c,t}(j)}\right)^{1-\alpha_I}\right]=w_{c,t}+\mu_{c,t}-(1-\lambda_c)\beta \mathbb{E}_t\left[\frac{C_t}{C_{t+1}}\mu_{c,t+1}\right].
    \label{eq:l_i_firm_opt}
\end{equation}

The LHS of equation (\ref{eq:l_i_firm_opt}) is the marginal product of labor to informal firm $j$. The RHS of equation (\ref{eq:l_i_firm_opt}) is the casual wage rate, $w_{c,t}$, plus the net shadow price of casual labor. At period $t$, casual labor demand for firm $j$ is $L_{c,t}(j)$, among which $(1-\lambda_c)L_{c,t-1}$ casual employees are carried forward from the previous period. At period $t$, the additional casual labor intake by a firm is $L_{c,t}-(1-\lambda_c)L_{c,t-1}$. The flow shadow price of casual labor for period $t$ is net of the shadow price carried over from the previous period.\\


The demand for self-employed labor is determined by the FOC with respect to $L_{s,t}(i)$:

\begin{equation}
    \mu_{I,t}(j)\left[(1-\alpha_I)\bar{z}_I z_{I,t}\left(\frac{L_{c,t}(j)}{L_{s,t}(j)}\right)^{\alpha_I}\right]=w_{s,t}.
    \label{eq:l_s_firm_opt}
\end{equation}

Equation (\ref{eq:l_s_firm_opt}) shows that on the margin, the return from self-employed labor (LHS) is equal to the wage cost (RHS). Since the self-employed labor market does not have a search and matching friction, the net shadow price term does not appear in equation (\ref{eq:l_s_firm_opt}).
Taking the FOC with respect to $V_{c,t}$, the vacancy posting decision for casual labor by informal intermediate good-producing firms is given by equation (\ref{eq:vacancy_informal_firm_opt}):
\begin{equation}
    \mu_{c,t}(j)q_{I}(\theta_{I,t})=\chi_I\bar{z}_I z_{I,t}
    \label{eq:vacancy_informal_firm_opt}
\end{equation}

\noindent The FOC with respect to $P_{I,t}(i)$ is given by equation (\ref{eq:price_informal_firm_opt}). Analogous to the formal intermediary, this is the price-setting condition for the informal intermediate good firm.
\begin{equation}
\begin{split}
        \frac{P_{I,t}(j)}{P_t}= \mu_{I,t}(j)\frac{\epsilon}{\epsilon-1}&+\frac{1}{1-\gamma} \frac{\psi_I}{\epsilon-1}\frac{C_t}{Y_t}\frac{P_{I,t}}{P_t}\left(\frac{P_{I,t}(j)}{P_{I,t}}\right)^\epsilon \\ &\left[\beta\mathbb{E}_t\left[\left(\frac{P_{I,t+1}(j)}{P_{I,t}(j)}-1\right)\left(\frac{P_{I,t+1}(j)}{P_{I,t}(j)}\right)\right]-\left(\frac{P_{I,t}(j)}{P_{I,t-1}(j)}-1\right)\left(\frac{P_{I,t}(j)}{P_{I,t-1}(j)}\right)\right]
        \label{eq:price_informal_firm_opt}
\end{split}
\end{equation}
The relative price set by the informal firms $(\frac{P_{I,t}(j)}{P_t})$ is a function of the shadow price of the informal good ($\mu_{I,t}(j)$) times its demand elasticity ($\frac{\epsilon}{\epsilon-1}$) and the cost associated with the change in price as monopolistically competitive informal firms face Rotemberg price adjustment costs.


\subsection{Government Wage Determination}
The public sector wage ($w_{g,t}$), which is the outside option for private formal job-seekers, is determined exogenously by government policy. The government pays the wage of the public sector worker, $w_{g,t}$, while workers produce the public sector good, $g_t$. The public sector exogenous wage rule is 
\begin{equation}
w_{g,t}=\bar{w}_g z_{F,t}^{\alpha_{g}}.    
\end{equation}
The production function of the public good is
\begin{equation}
    g_t=\bar{z}_{g}z_{F,t}(\phi L_{g,t})^{\alpha_{g}}
\end{equation}
The labor dynamics faced by the government are 
\begin{equation}
L_{g,t}=(1-\lambda_g)L_{g,t-1}+q_F(\theta_{F,t})V_{g,t}.
    \label{eq:lab_dynamics_formal_firm}
\end{equation}

\noindent The government budget constraint equates total expenditures on public wages, vacancy costs, and interest payments on debt to total revenues (wage collections from private and public employment) and new bond issuance, and faces the budget constraint  in equation~\eqref{eq:gov_budget}
\begin{equation}
\underbrace{\phi L_{g,t} w_{g,t}+\phi\chi_g \bar{z}_g z_{F,t} V_{g,t}+\frac{R_{t-1}}{P_t}B_{t-1}}_{\text{Total Expenditure}}=\underbrace{ \tau \phi (w_{p,t} L_{p,t}+w_{g,t} L_{g,t})}_{\text{Tax Revenue}}+\underbrace{\frac{B_t}{P_t}}_{\text{New Bond Issuances}}
    \label{eq:gov_budget}
\end{equation}
The FOC of the government's optimization problem comes from equating the public wage to the marginal product of public labor, which is 
\begin{equation}
w_{g,t}
=
\alpha_g \bar z_g z_{F,t}
\left(\phi L_{g,t}\right)^{\alpha_g-1}.
\end{equation}
Using the wage rule
\[
w_{g,t}
=
\bar w_g z_{F,t}^{\alpha_g}
\]
then implies
\begin{equation}
\phi L_{g,t}
=
\left(
\frac{
\bar w_g z_{F,t}^{\alpha_g-1}
}{
\alpha_g \bar z_g
}
\right)^{\frac{1}{\alpha_g-1}}
\end{equation}


\subsection{Private Wage Determination}

 Wages of private formal sector jobs ($w_{p,t}$) and casual informal sector jobs ($w_{c,t}$) are determined by Nash bargaining between workers and firms. The bargaining power of the worker is denoted as $\varphi_{j'}$. The private sector wage, $w_{p,t}$, is determined from
\begin{equation}
w_{p,t}=\underaccent{w_{p,t}}{arg\,\,max} \left(\frac{\zeta_{F,t}}{\zeta_{C,t}}\right)^{\varphi_{F} }\mu_{p,t}^{1-\varphi_F}
    \label{eq:nash_barg_formal}
\end{equation}
    where $\zeta_{F,t}$ is the utility value of working in the formal sector by the household, $\zeta_{C,t}$ is the shadow price of consumption, and $\mu_{p,t}$ is the shadow price of hiring a formal worker faced by a private formal sector firm.\footnote{See Appendix \ref{Apnd_theory} for details.} Similarly, the casual informal wage is determined from
    \begin{equation}
    w_{c,t}=\underaccent{w_{c,t}}{arg\,\,max} \left(\frac{\zeta_{I,t}}{\zeta_{C,t}}\right)^{\varphi_{I} }\mu_{c,t}^{1-\varphi_I}
        \label{eq:nash_barg_informal}
    \end{equation}
where $\zeta_{I,t}$ is the shadow price of working in the informal sector faced by the household, and $\mu_{c,t}$ is the shadow price of hiring a casual informal worker faced by the informal sector firm. The standard Nash sharing rules from equation (\ref{eq:nash_barg_formal}) and equation (\ref{eq:nash_barg_informal}) are given by

\begin{equation}
(1-\varphi_F)\left(\frac{\zeta_{F,t}}{\zeta_{C,t}}\right)=\varphi_F(1-\tau) \mu_{p,t}
    \label{eq:nash_rule_for}
\end{equation}

and
\begin{equation}
(1-\varphi_I)\left(\frac{\zeta_{I,t}}{\zeta_{C,t}}\right)=\varphi_I \mu_{c,t}.
    \label{eq:nash_rule_infor}
\end{equation}
This leads to formal private sector wages being determined by:
  \begin{align}
w_{p,t}
={}&
\underbrace{
\varphi_F
\frac{\alpha_F}{1-\alpha_F}
r_t k_{F,t}
}_{\text{Term I = Current Payoff}}
\nonumber\\[6pt]
&+
\underbrace{
(1-\varphi_F)
\frac{(1-\lambda_p)(1-\lambda_g)}
{\lambda_p-\lambda_g}
\beta\mathbf{E}_t
\left[
\left(\frac{C_t}{C_{t+1}}\right)
\left(
w_{p,t+1}
-
\frac{1-\lambda_p}{1-\lambda_g}
w_g z_{F,t+1}^{\alpha_g}
\right)
f_F(\theta_{F,t+1})
\right]
}_{\text{Term II}}.
\label{eq:wage_deter_pvt}
\end{align}
The associated wage equivalence condition in the private formal sector is given by:
 \begin{align}
w_{p,t}
={}&
\underbrace{
w_g z_{F,t}^{\alpha_g}
}_{\text{Term I = Current Payoff}}
\nonumber\\[6pt]
&+
\underbrace{
(1-\lambda_g)\beta\mathbf{E}_t
\Bigg[
\frac{C_t}{C_{t+1}}
\left(
w_{p,t+1}
-
\frac{1-\lambda_p}{1-\lambda_g}
w_g z_{F,t+1}^{\alpha_g}
\right)
\left(1-f_F(\theta_{F,t+1})\right)
\Bigg]
}_{\text{Term II = Continuation Value}}
\label{eq:pvt_pub_equv1}
\end{align}
As can be seen from equation (\ref{eq:pvt_pub_equv1}), provided that the future job value is positive and $\lambda_p > \lambda_g$, the private formal job pays a compensating wage premium because it is less secure than the public formal job.\footnote{One way to think about this is that the private formal wage is the public wage plus compensation for greater job separation risk from private employment. The worker accepts a lower public sector wage because the public job provides a lower separation rate, or more employment security.} A higher public sector wage also increases the worker's formal outside option, which increases the private wage, $w_p$. Equilibrium casual wages are determined by: 
 \begin{align} w_{c,t}=\underbrace{\varphi_{I}\dfrac{\alpha_{I}}{1-\alpha_{I}}w_{s,t}L_{I,t}}_{\text{Term I}}+\underbrace{(1-\varphi_{I})(1-\lambda_{c})\beta\mathbf{E}_{t}\left[\dfrac{C_{t}}{C_{t+1}}w_{s,t+1}\right]}_{\text{Term II}}
      \label{eq:casual_wage_det1}
  \end{align}
The wage-equivalence condition for the informal sector is given by:  
    \begin{align}
w_{c,t}
={}&
\underbrace{
\frac{w_{s,t}}{f_I(\theta_{I,t})}
}_{\text{Term I = Current Payoff}}
\nonumber\\[6pt]
&-
\underbrace{
(1-\lambda_c)\beta\mathbf{E}_t
\left[
\frac{C_t}{C_{t+1}}
\frac{w_{s,t+1}}{f_I(\theta_{I,t+1})}
\left(1-f_I(\theta_{I,t+1})\right)
\right]
}_{\text{Term II = Continuation Value}}
\label{eq:self_wage_det1}
\end{align}

\noindent The casual job delivers value through a current wage and future attachment value. From the informal equivalence condition in equation~\eqref{eq:self_wage_det1}, one certain self-employment job compares with one probabilistically obtained casual job. A conversion $\frac{1}{f_I,t}$ is needed, as seen in Term I of equation~\eqref{eq:self_wage_det1}. If a casual job were to be obtained with certainty, then  ${f_{I_t}}={f_{I_{t+1}}} = 1$ and $w_{c,t} = w_{s,t}$. Likewise, if casual jobs lasted just one period, $\lambda_c = 1$, the continuation value disappears, and $$w_{c,t}= \frac{w_{s,t}}{f_{I_t}}.$$ In contrast, the formal equivalence condition in equation~\eqref{eq:pvt_pub_equv1} compares one existing private formal job with one existing public formal job. Both jobs are measured in the same units, and so no conversion of the public sector wage is needed. \\

Note that a contractionary monetary policy shock that reduces the stochastic discount factor, keeping future wages and formal tightness fixed, implies that the future difference in job security, $w_p - w_g$, is less valued today. In current utility terms, future job security matters less, and so the private sector wage moves closer to the public sector wage. A higher public sector wage also raises the formal sector outside option, all else equal. A higher public sector wage therefore cushions the decline in the private sector wage following a monetary tightening. See Appendix \ref{Apnd_theory} for further details.
     
\subsection{Monetary Policy}
The nominal interest rate, $R_{t}$, is set by monetary policy, which follows a Taylor Rule

\begin{equation}
R_{t}=R_{0}\Big(\dfrac{R_{t-1}}{R_{0}}\Big)^{\rho_{r}}(1+\pi_{t})^{\rho_{\pi}(1-\rho_{r})}\varrho_{t}.
    \label{eq:Taylor_rule}
\end{equation}
where $\pi_t$ is the inflation rate at time period t, $\rho_r \in [0, 1)$ is the interest-rate smoothing parameter, and $\rho_\pi> 1$ captures how monetary policy reacts to inflation. $R_0$ is the gross steady-state nominal interest rate. $\varrho_{t}$ is the stochastic shock component of monetary policy, which is independent of the technology shock. $ln(\varrho_{t})$ follows an AR(1) process given by
\begin{equation}
ln(\varrho_{t})=\rho_m ln(\varrho_{t-1})+\varepsilon_{m,t}   \label{eq:stochastic_shock}
\end{equation}
where $0<\rho_m<1$ is the persistence parameter and $\varepsilon_m$ is white noise. A positive innovation to $\varrho_{t}$ is contractionary. 


\subsection{Market Clearing}

After incorporating firms' per-period profits and the government's budget constraint into the household's budget constraint, we obtain the economy-wide resource constraint. The price of the formal sector intermediate good is assumed to be the numeraire. 

\begin{equation}
\begin{split}
Y_t=&\;C_t\Bigg[1+\phi\frac{\psi_F}{2}\left(\left(1+\pi_t\right)\left(\frac{TT_t}{TT_{t-1}}\right)^{-(1-\gamma)}-1\right)^2\\
&\qquad\quad +(1-\phi)\frac{\psi_I}{2}\left(\left(1+\pi_t\right)\left(\frac{TT_t}{TT_{t-1}}\right)^{\gamma}-1\right)^2\Bigg]
+\phi I_t\\
&+\phi\chi_F\Bar z_F z_{F,t}V_{p,t}
+\phi\chi_g\Bar z_g z_{F,t}V_{g,t}
+(1-\phi)\chi_I\Bar z_I z_{I,t}V_{c,t}.
\end{split}
\label{eq:economy_wide_constraint}
\end{equation}

\noindent Final goods production is used to consume (adjusted for Rotemberg pricing), invest, and to pay the fixed costs of posting vacancies, by both formal and informal firms.

\subsection{New Keynesian Phillips Curve} \label{NKPC}

In a symmetric equilibrium, all intermediate firms of a specific sector choose the equilibrium values of the endogenous variables identically. Thus, we can drop the firm-specific indices $i\in[0,\phi)$ and $j\in[\phi,1]$ for the formal and informal sectors, respectively. The price-setting problems of the two sectors give rise to separate sectoral New Keynesian Phillips Curves.
We define gross formal- and informal-sector inflation as
\[
\Pi_{F,t}\equiv \frac{P_{F,t}}{P_{F,t-1}}=1+\pi_{F,t},
\qquad
\Pi_{I,t}\equiv \frac{P_{I,t}}{P_{I,t-1}}=1+\pi_{I,t},
\]
and we define
\[
\mathcal G(\Pi_t)\equiv \Pi_t(\Pi_t-1).
\]

The details for the below expressions are provided in Appendix \ref{Apnd_nkpc-derivation}. The formal-sector NKPC is
\begin{equation}
\begin{split}
\mathcal G(\Pi_{F,t})
={}&
\beta\mathbf E_t\!\left[\mathcal G(\Pi_{F,t+1})\right] \\
&+
\frac{\gamma}{\psi_F}\frac{Y_t}{C_t}
\left[
\frac{
\epsilon r_t TT_t^{1-\gamma}
}{
A\gamma^\gamma(1-\gamma)^{1-\gamma}
(1-\alpha_F)\bar z_F z_{F,t}k_{f,t}^{-\alpha_F}
}
\phi^{-\frac{\epsilon}{\epsilon-1}}
-
\frac{\epsilon-1}{\phi}
\right].
\end{split}
\label{eq:NKPC_formal}
\end{equation}

\noindent The informal-sector NKPC is
\begin{equation}
\begin{split}
\mathcal G(\Pi_{I,t})
={}&
\beta\mathbf E_t\!\left[\mathcal G(\Pi_{I,t+1})\right] \\
&+
\frac{1-\gamma}{\psi_I}\frac{Y_t}{C_t}
\left[
\frac{
\epsilon w_{s,t}
}{
A\gamma^\gamma(1-\gamma)^{1-\gamma}
TT_t^\gamma
(1-\alpha_I)\bar z_I z_{I,t}L_{I,t}^{-\alpha_I}
}
(1-\phi)^{-\frac{\epsilon}{\epsilon-1}}
-
\frac{\epsilon-1}{1-\phi}
\right].
\end{split}
\label{eq:NKPC_informal}
\end{equation}

\noindent Equations (\ref{eq:NKPC_formal}) and (\ref{eq:NKPC_informal}) show how inflation dynamics are determined within the formal and informal sectors. In each sector, current inflation depends on expected future sectoral inflation and the corresponding sectoral marginal-costs, scaled by the aggregate output-consumption ratio, $\frac{Y_t}{C_t}$. The aggregate NKPC is obtained by weighting the formal-sector pricing equation by $\gamma$ and the informal-sector pricing equation by $1-\gamma$:
\begin{equation}
\boxed{
\mathcal{NKPC}_t
=
\gamma\,\mathcal{NKPC}_{F,t}
+
(1-\gamma)\,\mathcal{NKPC}_{I,t}
}
\label{eq:NKPC_aggregation}
\end{equation}

\noindent which gives the aggregate NKPC equation for the economy, equation~\eqref{eq:NKPC_aggregate_quant1}
\begin{align}
&\gamma(1+\pi_{F,t})\pi_{F,t}
+
(1-\gamma)(1+\pi_{I,t})\pi_{I,t}
\nonumber\\
&\qquad=
\beta\mathbf E_t
\Big[
\gamma(1+\pi_{F,t+1})\pi_{F,t+1}
+
(1-\gamma)(1+\pi_{I,t+1})\pi_{I,t+1}
\Big]
\nonumber\\
&\qquad\quad+
\frac{Y_t}{C_t}
\Bigg\{
\frac{\gamma^2}{\psi_F}
\left[
\frac{
\epsilon r_t TT_t^{1-\gamma}
}{
A\gamma^\gamma(1-\gamma)^{1-\gamma}
(1-\alpha_F)\bar z_F z_{F,t}k_{f,t}^{-\alpha_F}
}
\phi^{-\frac{\epsilon}{\epsilon-1}}
-
\frac{\epsilon-1}{\phi}
\right]
\nonumber\\
&\qquad\qquad\qquad+
\frac{(1-\gamma)^2}{\psi_I}
\left[
\frac{
\epsilon w_{s,t}
}{
A\gamma^\gamma(1-\gamma)^{1-\gamma}
TT_t^\gamma
(1-\alpha_I)\bar z_I z_{I,t}L_{I,t}^{-\alpha_I}
}
(1-\phi)^{-\frac{\epsilon}{\epsilon-1}}
-
\frac{\epsilon-1}{1-\phi}
\right]
\Bigg\},
\label{eq:NKPC_aggregate_quant1}
\end{align}
where we have used the fact that \(\mathcal G(\Pi_{F,t})=\mathcal G(1+\pi_{F,t})=(1+\pi_{F,t})\pi_{F,t}\) and \(\mathcal G(\Pi_{I,t})=\mathcal G(1+\pi_{I,t})=(1+\pi_{I,t})\pi_{I,t}\).
\\

How does the degree of formality, $\phi$, affect inflation dynamics? To address this, it is useful to consider the first-order approximation of the aggregate NKPC in equation~\eqref{eq:NKPC_aggregate_quant1} around a zero-inflation deterministic steady state. Details are provided in Appendix \ref{Apnd_nkpc-derivation}. The linearized aggregate NKPC, expressed  in terms of aggregate inflation, \(\pi_t\), is given by
\begin{equation}
\pi_t-\beta\mathbf{E}_t\pi_{t+1}
=
\Lambda_F(\phi)\widehat{\mu}_{F,t}
+
\Lambda_I(\phi)\widehat{\mu}_{I,t}
+
\Lambda_{TT}(\phi)\widehat{TT}_t,
\label{eq:NKPC_linearized}
\end{equation}
where a hat denotes the log deviation of a variable from its deterministic steady state. The formal and informal marginal-cost coefficients are
\begin{equation}
\Lambda_F(\phi)
=
\frac{\gamma^2(\epsilon-1)}{\psi_F\phi}
\frac{\bar Y(\phi)}{\bar C(\phi)},
\qquad
\Lambda_I(\phi)
=
\frac{(1-\gamma)^2(\epsilon-1)}
{\psi_I(1-\phi)}
\frac{\bar Y(\phi)}{\bar C(\phi)},
\label{eq:NKPC_loadings}
\end{equation}
while the coefficient in front of the terms of trade expression is
\begin{equation}
\Lambda_{TT}(\phi)
=
\gamma(1-\gamma)
\left[\kappa_F(\phi)-\kappa_I(\phi)\right],
\label{eq:NKPC_TT_loading}
\end{equation}
where
\[
\kappa_F(\phi)
=
\frac{\gamma(\epsilon-1)}{\psi_F\phi}
\frac{\bar Y(\phi)}{\bar C(\phi)},
\qquad
\kappa_I(\phi)
=
\frac{(1-\gamma)(\epsilon-1)}
{\psi_I(1-\phi)}
\frac{\bar Y(\phi)}{\bar C(\phi)}.
\]

To summarize the sensitivity of aggregate inflation to formal and informal marginal-cost pressures, define the aggregate marginal-cost slope coefficient
\begin{equation}
\kappa_A(\phi)
\equiv
\Lambda_F(\phi)+\Lambda_I(\phi).
\label{eq:kappa_A_def}
\end{equation}
Thus,
\begin{equation}
\kappa_A(\phi)
=
(\epsilon-1)
\frac{\bar Y(\phi)}{\bar C(\phi)}
\left[
\frac{\gamma^2}{\psi_F\phi}
+
\frac{(1-\gamma)^2}{\psi_I(1-\phi)}
\right].
\label{eq:kappa_A_general}
\end{equation}
Define
\begin{equation}
\bar Q(\phi)
\equiv
\frac{\bar Y(\phi)}{\bar C(\phi)},
\qquad
H(\phi)
\equiv
\frac{\gamma^2}{\psi_F\phi}
+
\frac{(1-\gamma)^2}{\psi_I(1-\phi)},
\label{eq:Q_H_def}
\end{equation}
so that
\[
\kappa_A(\phi)
=
(\epsilon-1)\bar Q(\phi)H(\phi).
\]
Further, define
\begin{equation}
g_Q(\phi)
\equiv
\frac{d}{d\phi}\log \bar Q(\phi)
=
\frac{d}{d\phi}
\log\left(
\frac{\bar Y(\phi)}{\bar C(\phi)}
\right).
\label{eq:gQ_def}
\end{equation}

\noindent The effect of formality on the aggregate NKPC therefore operates through
both its slope and its position. The slope is governed by $\kappa_A(\phi)$,
while the terms-of-trade component,
\[
B_{TT}(\phi,t)
\equiv
\Lambda_{TT}(\phi)\widehat{TT}_t,
\]
acts as a shift in the NKPC conditional on the marginal-cost pressures.
Thus, changes in $\phi$ can rotate the NKPC through $\kappa_A(\phi)$ and
shift it through the terms-of-trade channel. The steady-state
output-consumption ratio $\bar Y(\phi)/\bar C(\phi)$ affects both channels.
\\

The comparative statics of the slope follow from
\begin{equation}
\frac{1}{\kappa_A(\phi)}
\frac{d\kappa_A(\phi)}{d\phi}
=
g_Q(\phi)
+
\frac{H'(\phi)}{H(\phi)},
\label{eq:kappa_A_derivative}
\end{equation}
where
\begin{equation}
H'(\phi)
=
-\frac{\gamma^2}{\psi_F\phi^2}
+
\frac{(1-\gamma)^2}
{\psi_I(1-\phi)^2}.
\label{eq:Hprime}
\end{equation}
Hence, an increase in formality steepens the aggregate NKPC if
\[
g_Q(\phi)>-\frac{H'(\phi)}{H(\phi)},
\]
and flattens it when the reverse inequality holds. The corresponding
endogenous threshold, $\phi^\ast_{GE}$, satisfies
\begin{equation}
g_Q(\phi^\ast_{GE})
+
\frac{H'(\phi^\ast_{GE})}
     {H(\phi^\ast_{GE})}
=0.
\label{eq:phi_GE_threshold}
\end{equation}


\noindent The terms-of-trade channel is governed by
\[
\Lambda_{TT}(\phi)
=
\gamma(1-\gamma)
\left[\kappa_F(\phi)-\kappa_I(\phi)\right].
\]
Defining the terms-of-trade component as
$B_{TT}(\phi,t)\equiv
\Lambda_{TT}(\phi)\widehat{TT}_t(\phi)$,
its total response to a change in formality is
\begin{equation}
\frac{dB_{TT}(\phi,t)}{d\phi}
=
\Lambda_{TT}'(\phi)\widehat{TT}_t(\phi)
+
\Lambda_{TT}(\phi)
\frac{d\widehat{TT}_t(\phi)}{d\phi}.
\label{eq:BTT_derivative}
\end{equation}
The first term captures the change in the coefficient in front of the
terms of trade expression, while the second captures the change in
the equilibrium terms-of-trade deviation.  Thus, changes in formality can affect both the slope and the conditional position of the aggregate
NKPC. Further details are provided in
Appendix~\ref{Apnd_nkpc-derivation}.

\begin{proposition}[Formality and the aggregate NKPC]
\label{prop:formality_nkpc}

Suppose that $\bar Q(\phi)>0$ is differentiable and
that the equilibrium is twice differentiable in $\phi$.
The response of the aggregate marginal-cost slope
coefficient, $\kappa_A(\phi)$, to a change in the
degree of formality satisfies
\begin{equation}
\frac{1}{\kappa_A(\phi)}
\frac{d\kappa_A(\phi)}{d\phi}
=
g_Q(\phi)
+
\frac{H'(\phi)}{H(\phi)},
\label{eq:kappa_A_derivative_prop}
\end{equation}
where
\begin{equation}
H'(\phi)
=
-\frac{\gamma^2}{\psi_F\phi^2}
+
\frac{(1-\gamma)^2}
{\psi_I(1-\phi)^2}.
\label{eq:Hprime_prop}
\end{equation}
Consequently, greater formality steepens the aggregate
marginal-cost relationship if and only if
\begin{equation}
g_Q(\phi)>
-\frac{H'(\phi)}{H(\phi)},
\label{eq:kappa_steepen_condition}
\end{equation}
and flattens it when the reverse inequality holds.
The endogenous switching threshold $\phi^\ast_{GE}$
is implicitly characterized by
\begin{equation}
g_Q(\phi^\ast_{GE})
+
\frac{H'(\phi^\ast_{GE})}
     {H(\phi^\ast_{GE})}
=0.
\label{eq:phi_GE_threshold_prop}
\end{equation}

In addition, the terms-of-trade component changes
according to
\begin{equation}
\frac{dB_{TT}(\phi,t)}{d\phi}
=
\Lambda_{TT}'(\phi)\widehat{TT}_t(\phi)
+
\Lambda_{TT}(\phi)
\frac{d\widehat{TT}_t(\phi)}{d\phi}.
\label{eq:prop_BTT_total}
\end{equation}
Thus, changes in formality can alter both the
marginal-cost sensitivity and the conditional position
of the aggregate NKPC.
\end{proposition}

\begin{proof}
See Appendix~\ref{proof_propn1}.
\end{proof}

The proposition highlights that greater formality can affect the aggregate NKPC along two margins. First, it changes the marginal-cost sensitivity of inflation through the relative contributions of formal and informal price setters, together with the general-equilibrium effect operating through the steady-state output-consumption ratio. Holding sectoral expenditure weights fixed ($\gamma, 1-\gamma$), greater formality distributes formal-sector demand across a larger measure of firms, weakening their incentive to adjust prices relative to the associated adjustment costs (i.e., $\frac{\gamma}{\phi}$ falls). Conversely, the declining measure of informal firms concentrates informal-sector demand among fewer price setters, strengthening their pricing response (i.e., $\frac{1-\gamma}{1-\phi}$ rises). The aggregate effect depends on the relative strength of these opposing forces and the adjustment in the steady-state output-consumption ratio, so that greater formality may either flatten or steepen the aggregate NKPC. The adjustment-cost parameters temper these responses: a larger $\psi$ means less sensitivity.\\

Second, changes in formality affect the terms-of-trade
component through both the sensitivity of aggregate
inflation to relative-price movements and the equilibrium
adjustment of the terms of trade itself. While this
component vanishes at the deterministic steady state,
it can affect inflation dynamics following a monetary-policy
shock, when relative prices deviate from their steady-state
values. Thus, a change in $\phi$ can simultaneously rotate
the NKPC through its marginal-cost sensitivity and shift
its conditional position through the terms-of-trade
channel. The combined effect is relevant for the response
of inflation relative to output and, consequently, for
the effectiveness of monetary policy.
Figure~\ref{fig:nkpc_formality} illustrates these
two possibilities schematically.
\footnote{The NKPC is similar in form to that in  \citet{michaillat2014theory}. In particular, \citet{michaillat2014theory} obtains:
\[
\pi_t (\pi_t + 1)
= \beta \mathbf{E}_t \left[ \pi_{t+1} (\pi_{t+1} + 1) \right]+ \frac{1}{\phi} \frac{Y_t}{C_t}
\left[ \epsilon \Lambda_t - (\epsilon - 1) \right] 
\]
In the limiting case, where $\gamma = 0$, $\phi = 0$, and $TT_t = 1$, this transforms our stylized dualistic economy into an unsegmented, one-sector economy (in line with \cite{michaillat2014theory}). In this case, the first term inside the square brackets on the RHS of equation \eqref{eq:NKPC_informal} collapses to the Lagrange multiplier associated with the firms’ pricing problem (which is represented as $\Lambda_t$ in \cite{michaillat2014theory}) and the remaining terms become identical to those in Michaillat’s NKPC. Thus, our specification can be interpreted as an NKPC that nests \citet{michaillat2014theory} as a special case. However, the key departure from \citet{michaillat2014theory} is the informal sector. The role of the terms of trade ($TT_t =\frac{P_{It}}{P_{Ft}}$) in overall inflation is salient. Therefore, not only does the size of the informal sector ($1-\phi$) but also the terms of trade and interaction with the formal sector through the elasticity channel play an important role in determining inflation.}
 \\

Proposition~\ref{prop:formality_nkpc} has an implication for MPT: based on the degree of formality, the closer the actual degree of $\phi$ is to the marginal cost-minimizing level of $\phi$, the lower is the MPT, as the flattening and deepening effects of changes in $\phi$ cancel out. This may possibly account for why raising formality may not necessarily improve MPT.

\begin{figure}[!htbp]

\centering
\resizebox{\textwidth}{!}{%
\begin{tikzpicture}[
    >=Latex,
    axis/.style={
        black, line width=0.95pt,
        -{Latex[length=2.3mm]}
    },
    nkblue/.style={
        blue!80!black, line width=1.65pt
    },
    nkred/.style={
        red!85!black, line width=1.65pt
    },
    dotblue/.style={
        circle, fill=blue!80!black, inner sep=2pt
    },
    dotred/.style={
        circle, fill=red!85!black, inner sep=2pt
    },
    every node/.style={font=\small}
]


\node[font=\bfseries\large, align=center]
at (5.0,8.38) {(a) Steeper NKPC};

\node[font=\normalsize, align=center]
at (5.0,7.89) {Rotation with possible shift};

\node[font=\small, align=center]
at (5.0,7.38)
{$\phi^*_{GE}<\phi_b<\phi_1$};

\draw[axis] (2.2,2.57) -- (9.12,2.57);
\draw[axis] (2.2,2.57) -- (2.2,6.94);

\node[anchor=east, font=\normalsize]
at (2.05,6.94)
{$\pi_t-\beta E_t\pi_{t+1}$};

\node[anchor=north east, font=\normalsize]
at (9.15,2.30)
{$\mathcal{MC}_t$};

\draw[nkblue] (2.2,3.36) -- (8.86,4.78);
\draw[nkred]  (2.2,4.11) -- (8.86,6.30);

\node[dotblue] at (2.2,3.36) {};
\node[dotred] at (2.2,4.11) {};

\node[blue!80!black, anchor=south east]
at (8.9,4.85)
{$\mathrm{NKPC}\ (\phi_b)$};

\node[red!85!black, anchor=south east]
at (8.9,6.36)
{$\mathrm{NKPC}\ (\phi_1)$};

\node[
    align=right,
    anchor=east,
    font=\footnotesize,
    text=red!85!black
] at (1.95,4.38)
{Intercept $(\phi_1)$\\
$\Lambda_{TT}(\phi_1)
\widehat{TT}_t(\phi_1)$};

\node[
    align=right,
    anchor=east,
    font=\footnotesize,
    text=blue!80!black
] at (1.95,3.22)
{Intercept $(\phi_b)$\\
$\Lambda_{TT}(\phi_b)
\widehat{TT}_t(\phi_b)$};

\draw[
    black,
    {Latex[length=1.5mm]}-{Latex[length=1.5mm]}
]
(2.43,3.39) -- (2.43,4.08);

\node[
    font=\footnotesize,
    align=left,
    anchor=west
]
at (3.12,3.04)
{Higher intercept\\(illustrative)};

\draw[
    black,
    line width=0.8pt,
    -{Latex[length=1.9mm]}
]
(6.20,4.65) to[out=60,in=-80] (6.18,5.45);

\node[
    font=\footnotesize,
    align=left,
    anchor=west
]
at (5.18,6.18)
{Steeper slope\\
$\kappa_A(\phi_1)>\kappa_A(\phi_b)$};

\draw[nkblue] (0.40,1.46) -- (1.12,1.46);

\node[
    anchor=west,
    align=left,
    font=\scriptsize
]
at (1.32,1.44)
{Baseline NKPC $(\phi_b)$:\\
slope $=\kappa_A(\phi_b)$};

\draw[nkred] (0.40,0.50) -- (1.12,0.50);

\node[
    anchor=west,
    align=left,
    font=\scriptsize
]
at (1.32,0.48)
{Higher formality $(\phi_1>\phi_b)$:\\
$\kappa_A(\phi_1)>\kappa_A(\phi_b)$};


\node[font=\bfseries\large, align=center]
at (15.30,8.38) {(b) Flatter NKPC};

\node[font=\normalsize, align=center]
at (15.30,7.89) {Rotation with possible shift};

\node[font=\small, align=center]
at (15.30,7.38)
{$\phi_b<\phi_1<\phi^*_{GE}$};

\draw[axis] (12.45,2.57) -- (19.50,2.57);
\draw[axis] (12.45,2.57) -- (12.45,6.94);

\node[anchor=east, font=\normalsize]
at (12.30,6.94)
{$\pi_t-\beta E_t\pi_{t+1}$};

\node[anchor=north east, font=\normalsize]
at (19.55,2.30)
{$\mathcal{MC}_t$};

\draw[nkblue] (12.45,4.06) -- (19.18,6.12);
\draw[nkred]  (12.45,3.18) -- (19.18,4.10);

\node[dotblue] at (12.45,4.06) {};
\node[dotred] at (12.45,3.18) {};

\node[blue!80!black, anchor=south east]
at (19.18,6.18)
{$\mathrm{NKPC}\ (\phi_b)$};

\node[red!85!black, anchor=south east]
at (19.18,4.18)
{$\mathrm{NKPC}\ (\phi_1)$};

\node[
    align=right,
    anchor=east,
    font=\footnotesize,
    text=blue!80!black
]
at (12.20,4.36)
{Intercept $(\phi_b)$\\
$\Lambda_{TT}(\phi_b)
\widehat{TT}_t(\phi_b)$};

\node[
    align=right,
    anchor=east,
    font=\footnotesize,
    text=red!85!black
]
at (12.20,3.07)
{Intercept $(\phi_1)$\\
$\Lambda_{TT}(\phi_1)
\widehat{TT}_t(\phi_1)$};

\draw[
    black,
    {Latex[length=1.5mm]}-{Latex[length=1.5mm]}
]
(12.69,3.21) -- (12.69,4.03);

\node[
    font=\footnotesize,
    align=left,
    anchor=west
]
at (13.12,2.98)
{Lower intercept\\(illustrative)};

\draw[
    black,
    line width=0.8pt,
    -{Latex[length=1.9mm]}
]
(16.62,5.50) to[out=-70,in=90] (16.63,4.40);

\node[
    font=\footnotesize,
    align=left,
    anchor=west
]
at (16.92,5.15)
{Flatter slope\\
$\kappa_A(\phi_1)<\kappa_A(\phi_b)$};

\draw[nkblue] (11.64,1.46) -- (12.36,1.46);

\node[
    anchor=west,
    align=left,
    font=\scriptsize
]
at (12.56,1.44)
{Baseline NKPC $(\phi_b)$:\\
slope $=\kappa_A(\phi_b)$};

\draw[nkred] (11.64,0.50) -- (12.36,0.50);

\node[
    anchor=west,
    align=left,
    font=\scriptsize
]
at (12.56,0.48)
{Higher formality $(\phi_1>\phi_b)$:\\
$\kappa_A(\phi_1)<\kappa_A(\phi_b)$};

\end{tikzpicture}%
}

\vspace{0.15cm}

\caption{Illustrative changes in the aggregate
New Keynesian Phillips curve following
an increase in formality.}
\label{fig:nkpc_formality}

\vspace{0.12cm}

\noindent
\begin{minipage}{\textwidth}
\fontsize{8}{10}\selectfont
\setlength{\parindent}{0pt}
\setlength{\parskip}{0pt}

\noindent\textit{Notes:}
The baseline degree of formality is $\phi_b$, and the
counterfactual is $\phi_1>\phi_b$. The switching
threshold $\phi^*_{GE}$ is defined by the minimum
of the aggregate marginal-cost coefficient
$\kappa_A(\phi)$, provided a unique interior minimum
and single-crossing condition hold.
Panel (a) illustrates the steepening regime,
$\phi^*_{GE}<\phi_b<\phi_1$, whereas panel (b)
illustrates the flattening regime,
$\phi_b<\phi_1<\phi^*_{GE}$.
The horizontal axis represents a common
marginal-cost pressure rather than the output gap.
The vertical intercepts represent conditional
terms-of-trade contributions,
$\Lambda_{TT}(\phi)\widehat{TT}_t(\phi)$.
The illustrated intercept movements are schematic
and are not necessary consequences of changes
in the slope.

\end{minipage}

\end{figure}
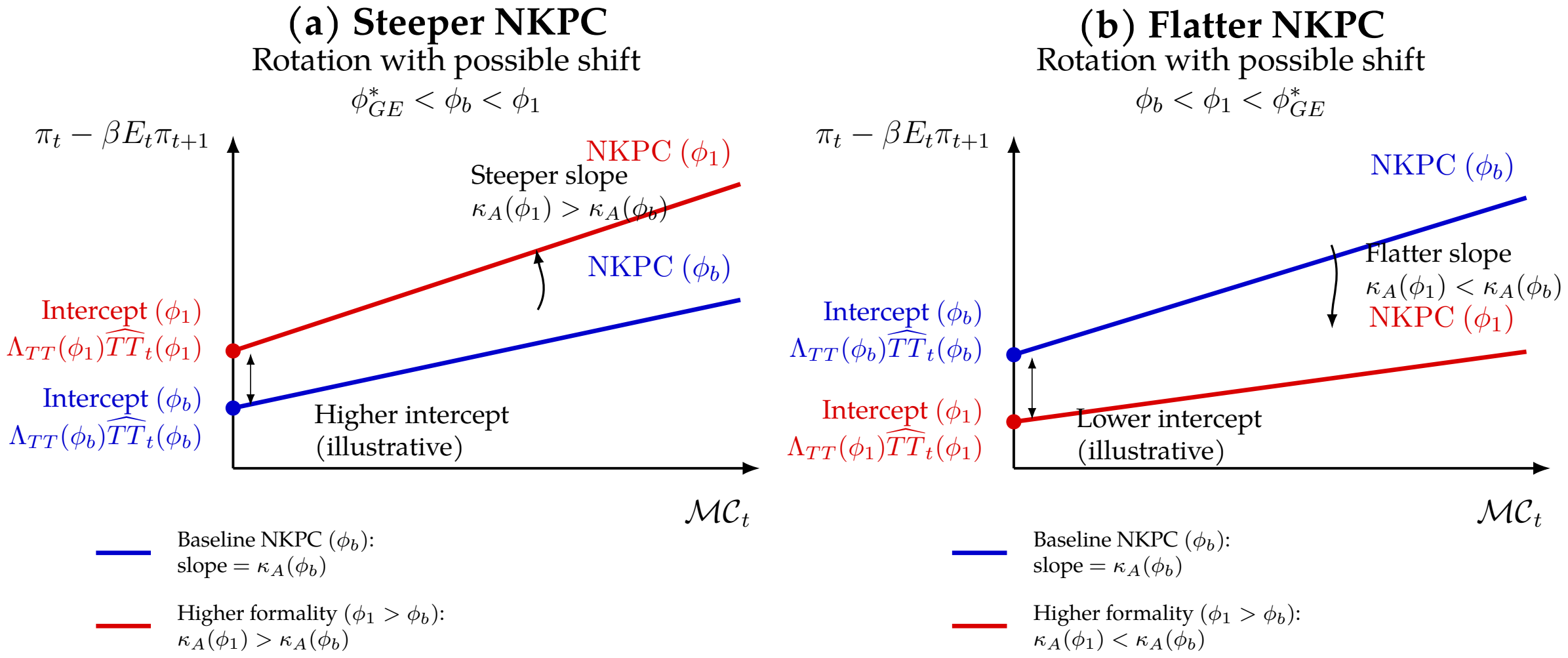





\section{The Quantitative Model}\label{QM}

 \subsection{Calibration}


We calibrate the model to India in two stages. In the first stage (the level stage), we match the deterministic steady-state ratios of the model with their empirical counterparts using Indian labor market data. In the second stage (the cyclical stage), we simulate the model and pass the simulated series through the asymmetric Christiano–Fitzgerald (CF) band-pass filter (over the 2–12-year business-cycle band as in Section~\ref{KLEMS_data}) and match the resulting correlations of the variable under consideration with the cyclical component of output. For that purpose we consider the correlations reported in Table \ref{tab:gavconst} of Section \ref{KLEMS_data}.
\\

Within each stage, free parameters are chosen to minimize a weighted distance between model and data moments. We implement this through MATLAB's  \textit{fminsearch}.\footnote{About fminsearch: the Nelder-Mead downhill-simplex algorithm \citep{nelder1965simplex}, a derivative-free direct-search method that uses only function evaluations and hence requires no analytical or numerical gradient. \textit{fminsearch} function of MATLAB implements this algorithm.  This suits our problem, in which the mapping from parameters to CF-filtered simulated moments is non-smooth and has no closed-form derivative because it passes through a stochastic simulation and a band-pass filter.} A set of data moments enters the objective with a positive weight and is actively targeted. The remaining moments receive zero weight, so their distance from the data is not minimized. They are reported for diagnostic purposes but left untargeted. Some parameters are estimated to match the targeted moments. 
\\

In the level stage, the parameters are the overall technology parameter $(A)$, the share of formal sector GVA $(\gamma)$, and the formal CES matching-elasticity parameters ($\eta_F$). The monetary-policy interest-rate smoothing and the three shock-persistence parameters ($\rho_F,\,\,\rho_I,\,\,\rho_m$) are estimated at the cyclical stage.\footnote{Initial value and bounds (in parenthesis) for $A$, $\gamma$ and $\eta_F$ are set at $1.85$ $(1.6 \text{ to } 2.2)$, $0.35$ $(0.15\text{ to }0.45)$, and $-1.78$ $(-1.99 \text{ to } -1.5)$, respectively. The same for $\rho_F$, $\rho_I$ and $\rho_m$ are set at  $0.75$ $(0.70 \text{ to } 0.90)$, $0.98$ $(0.85\text{ to }0.995)$, and $0.30$ $(0.25 \text{ to } 0.32)$, respectively. By changing initial values, we do not observe any significant change in the calibration outcome. Target weights are uniform for all the moments, and given as $1$.} We find that the targeted moments match closely on the level side (serial 1-3).\footnote{The validation targets of labor market shares are built from PLFS microdata. Working-status codes classify each worker as self-employed, regular salaried, casual, or unemployed, but not by enterprise type. We use the PLFS enterprise variable to split regular salaried employment into public and private. Because enterprise information is recorded only for non-agricultural workers. For our purposes, all four segments had to be drawn from a single, enterprise-level labor pool. They therefore differ from the broad KLEMS estimates because KLEMS need not be restricted to this enterprise-level sample.} The consumption–output ratio, the casual-to-salaried wage ratio, and the private-formal employment share are near their data values. On the cyclical side (serial 4-6), the model delivers the correct signs of the output correlations across segments fairly well but unevenly. For instance, the model predicts self employment to be much more correlated with output ($.985$) compared to the data ($.138$).\footnote{This happens because self employment is subject to free enty and exit, so any disturbance  that alters the terms of trade is transmitted directly to self employment. Since the return to self employment is driven primarily by the informal relative price, a contractionary monetary policy shock, say, lowers the return to self employment by reducing demand, and induces exit. As a result, self employment tracks movements in informal value added closely, generating a high correlation with GVA.} Among the non-targeted moments (serial 7-9), the model-generated moments are either in a close neighborhood or in the right direction.\\
\begin{table}[htbp!]
    \centering
    \footnotesize
      \resizebox{1.1\width}{!}{
\begingroup
\setlength{\tabcolsep}{8pt}
\renewcommand{\arraystretch}{1.17}
\begin{tabular}{r l c c}
\toprule
Sl. No. & Targeted Variables & Data & Model \\
\midrule
1 & Consumption--output ratio ($C/Y$) & 0.58 & 0.58 \\
2 & Casual--salaried wage ratio ($w_c/w_p$) & 0.52 & 0.52 \\
3 & Private formal employment share ($sh_{l_p}$) & 0.236 & 0.236 \\
4 & Corr. of salaried employment and GVA ($\rho_{l_f,y}$) & 0.755 & 0.521 \\
5 & Corr. of casual employment and GVA ($\rho_{l_c,y}$) & 0.92 & 0.735 \\
6 & Corr. of self-employment and GVA ($\rho_{l_s,y}$) & 0.138 & 0.985 \\
\midrule
\multicolumn{4}{l}{\textbf{Non-Targeted Variables}}\\
\midrule
7 & Unemployment rate ($u$) & 0.09 & 0.117 \\
8 & Public formal employment share ($sh_{l_g}$) & 0.088 & 0.109 \\
9 & Self-employment share ($sh_{l_s}$) & 0.413 & 0.610 \\
\bottomrule
\end{tabular}
\endgroup
}
    \caption{Matching Moments for Targeted and Non-Targeted Variables}
    \label{tab:param_target}
\end{table}

\begin{table}[htbp!]
\begin{threeparttable}
       \resizebox{0.7\width}{!}{
\begingroup
\setlength{\tabcolsep}{4pt}
\renewcommand{\arraystretch}{1.05}
\begin{tabular}{r l l l l}
\toprule
Sl. No. & Parameters & Descriptions & Values & Sources \\
\midrule
\multicolumn{5}{l}{\textbf{Block 1: General Parameters}} \\
1 & $\beta$ & Time discount rate & 0.915 & Matching average 10yr G-Sec yield (1981--82 to 2019--20) \\
2 & $\delta$ & Capital depreciation rate & 0.15 & Bielecki et al., 2022 \\
3 & $\phi$ & Size of formal sector & 0.35 & PLFS (urban, 2017--19) \\
4 & $\epsilon$ & Intermediate-good elasticity & 11 & Michaillat, 2014 \\
5 & $A$ & Scale of final-good production & 1.890 & Calibrated \\
6 & $\bar z_F$ & Technology, private sector & 2.1 & Arbitrary \\
7 & $\bar z_g$ & Technology, public sector & 0.5 & Arbitrary \\
8 & $\bar z_I$ & Technology, informal sector & 0.30 & Arbitrary \\
9 & $\omega$ & Formal-to-informal TFP pass-through & 0.5 & Arbitrary \\
\midrule
\multicolumn{5}{l}{\textbf{Block 2: Labour Market Parameters}} \\
10 & $\psi_F$ & Rotemberg price adjustment, formal & 600 & Burlon et al., 2019 \\
11 & $\lambda_p$ & Job-loss rate, private sector & 0.115 & Das et al., 2023 (annualized from quarterly 0.03) \\
12 & $\lambda_g$ & Job-loss rate, public sector & 0.09 & Arbitrary \\
13 & $\eta_F$ & CES matching elasticity, formal & $-1.90$ & Calibrated \\
14 & $M_{F0}$ & Matching efficiency, formal & 1 & Alberola and Urrutia, 2020 \\
15 & $\chi_F$ & Vacancy cost, private sector & 0.71 & Alberola and Urrutia, 2020 \\
16 & $\chi_g$ & Vacancy cost, public sector & 0.71 & Alberola and Urrutia, 2020 \\
17 & $\bar w_g$ & Rule parameter for public sector wage & 0.72 & Arbitrary \\
18 & $\alpha_F$ & Labour income share, private formal & 0.64 & Estimated from NAS \\
19 & $\lambda_c$ & Job-loss rate, casual labor & 0.186 & PLFS 2017--18/2018--19 (annualized from quarterly 0.05) \\
20 & $\psi_I$ & Rotemberg price adjustment, informal & 118 & Saxegaard et al., 2010 \\
21 & $\chi_I$ & Vacancy cost, casual labour & 0.601 & Bernstein et al., 2020 \\
22 & $\alpha_I$ & Casual labour income share, informal & 0.19 & Estimated from CPHS \\
23 & $\eta_I$ & CES matching elasticity, casual & $-0.52$ & Petrongolo and Pissarides, 2001 \\
24 & $\gamma$ & Formal share in final good & 0.30 & Calibrated \\
25 & $\alpha_g$ & Labour elasticity, public sector & 0.66 & Michaillat, 2014 \\
26 & $\varphi_I$ & Bargaining power, casual worker & 0.70 & Alberola and Urrutia, 2020; Shimer, 2005 \\
27 & $\varphi_F$ & Bargaining power, private worker & 0.40 & Flinn, 2006 \\
28 & $M_{I0}$ & Matching efficiency, casual & 1.0 & Alberola and Urrutia, 2020 \\
\midrule
\multicolumn{5}{l}{\textbf{Block 3: Monetary Policy Parameters}} \\
29 & $R_0$ & Taylor-rule intercept & $1/\beta$ & Steady state \\
30 & $\rho_\pi$ & Taylor-rule inflation response & 2.5 & Lyu et al., 2023 \\
31 & $\rho_r$ & Taylor-rule interest smoothing & 0.715 & Hofmann et al., 2024 \\
\midrule
\multicolumn{5}{l}{\textbf{Block 4: Stochastic Process Parameters}} \\
32 & $\rho_F$ & Formal TFP persistence & 0.90 & Calibrated \\
33 & $\rho_I$ & Informal TFP persistence & 0.85 & Calibrated \\
34 & $\rho_m$ & Monetary-policy persistence & 0.32 & Calibrated \\
\bottomrule
\end{tabular}
\endgroup
}
\end{threeparttable}
\caption{List of Parameters}
\label{tab:parameters}  
\end{table}

The full list of calibrated parameters is reported in
Table~\ref{tab:parameters}, which is organized into four blocks. The model is
calibrated at an \emph{annual} frequency. In the first block, the time-discount factor $\beta$ is set to $0.915$, chosen to match the average
yield on the 10-year Government of India security over the period 1981--82 to
2019—20.  The annual capital-depreciation rate is set to
$\delta=0.15$ following \citet{bielecki2022intergenerational}. The size of the
formal sector, $\phi=0.35$, is estimated from the \citet{plfs} for the urban,
pre-COVID period (2017--18 and 2018--19).\footnote{\textcolor{black}{Since the
\citet{plfs} provides information consistent with the official definition of
the informal sector, the share of the workforce in the informal sector can be
obtained directly. We use the average informal-sector employment proportion
for the pre-COVID period for urban areas.}} The elasticity of substitution
across intermediate varieties, $\epsilon$, is set to $11$ following
\citet{michaillat2014theory}, implying a steady-state gross markup of
$\epsilon/(\epsilon-1)\approx 1.10$. The final-good scale parameter $A$ in
equation~(\ref{eq:final_production_fn}) is calibrated to $1.890$. The three
sectoral technology levels, $\bar z_F=2.1$, $\bar z_g=0.5$ and $\bar z_I=0.30$,
are set to reasonable exogenous values, where the informal sector is historically least productive, followed by the public sector, and the private formal sector is the most productive sector. The formal-to-informal TFP pass-through is
set to $\omega=0.5$, a baseline value so that one-half of a formal technological innovation is transmitted contemporaneously to the informal sector. \\

In the second block, the parameters correspond to the labor-market block of
the model. The wage-income tax, $\tau=0.025$, proxies the share of direct
(labor) income taxes in GDP, approximately $2.5$\%. The Rotemberg
price-adjustment cost of the formal sector, $\psi_F=600$, follows
\citet{burlon2019macroeconomic}, while its informal counterpart, $\psi_I=118$,
follows \citet{saxegaard2010estimated}. Here the inherent assumption is the greater price
flexibility of the informal sector. The job-separation rate of the formal
private sector, $\lambda_p=0.115$, is obtained from \citet{das2023impact} as
the annualized equivalent of their quarterly transition probability of
$0.03$,\footnote{Exploiting the rolling-panel \textit{quarterly} structure of the \citet{plfs}, \citet{das2023impact} obtain the transition probability into
unemployment from salaried employment in urban India; we use the pre-COVID
average. Since our model is annual while the underlying estimates are quarterly, the quarterly separation probabilities are converted to annual rates under the standard constant-hazard assumption. The standard literature \citep{shimer2005cyclical} interprets a quarterly job separation probability $\lambda_j$ as a quarterly survival probability of a job as $(1-\lambda_j)$. Therefore, the probability of separating at least once over four quarters becomes $1-(1-\lambda_j)^4$. This gives $1-(1-0.03)^4\approx 0.115$ for the private-formal rate and $1-(1-0.05)^4\approx 0.186$ for the casual rate.} and exceeds the public-sector separation rate, $\lambda_g=0.09$,
consistent with the greater job security of public employment. The
casual-labor separation rate, $\lambda_c=0.186$, is estimated from the
\citet{plfs} for 2017--18 and 2018--19 as the annualized equivalent of a
quarterly estimate of $0.05$. The two CES matching elasticities, \(\eta_F\) and \(\eta_I\) are calibrated.  The
matching technology takes the bounded constant-elasticity form of
\citet{denhaan2000job}, which keeps the job-finding and vacancy-filling rates
inside the unit interval and is micro-founded in \citet{stevens2007new}. The
calibrated formal value is $\eta_F=-1.90$. The informal value is $\eta_I=-0.52$, which follows the matching-elasticity range surveyed by \citet{petrongolo2001looking} and aligns with \citet{denhaan2000job, stevens2007new}. The matching-efficiency parameters are normalised to $M_{F0}=M_{I0}=1$
following \citet{alberola2020does}. The  vacancy-posting costs are set to
$\chi_F=\chi_g=0.71$ and $\chi_I=0.601$, following \citet{alberola2020does} and
\citet{bernstein2020covid}, respectively. The public-sector wage rule is set so that labor compensation absorbs about 72\% of public-sector value added, in line with the 55–76\% wage-bill-to-expenditure range reported by \citet{clements2010evaluating} for public services in Middle Eastern and Central Asian countries in an \textit{IMF} technical note.\\

The public-sector labor elasticity, $\alpha_g=0.66$, follows \citet{michaillat2014theory}. The private-formal labor-income share, $\alpha_F=0.64$, is estimated from the National Accounts Statistics. The casual-labor income share, $\alpha_I$, is estimated from the \citet{cphs} data: the average quarterly earnings of all workers identified as ``casual workers'' is divided by the average quarterly earnings of all informal-sector workers. Since the informal sector uses little or no capital, its aggregate labor income is treated as a measure of the sector's GVA. The value obtained is $\alpha_I=0.19$. The formal share in the final good, $\gamma=0.30$, is calibrated as described above. Finally, the worker bargaining weights are $\varphi_F=0.40$, following \citet{flinn2006minimum}, and $\varphi_I=0.70$, in line with \citet{shimer2005cyclical} and \citet{alberola2020does}.\\

In the third block, the parameters correspond to the Taylor rule in
equation~(\ref{eq:Taylor_rule}). The steady-state intercept is $R_0=1/\beta$.
The inflation-response coefficient is set to $\rho_\pi=2.5$, in line with
\citet{lyu2023uk}, while the interest-rate-smoothing coefficient, $\rho_r=0.715$, is from \cite{hofmann2024targeted}. The fourth block reports the persistence parameters that govern the exogenous stochastic processes. The formal- and informal-sector TFP persistences, $\rho_F=0.90$ and $\rho_I=0.85$, and the monetary-policy persistence, $\rho_m=0.32$, are all calibrated to target the cyclical moments. The relative size of the monetary and TFP shocks is chosen to reproduce the procyclicality of formal employment. Then, they are scaled to match the historical inflation volatility of 2\% per annum. The calibrated standard deviations are 0.0133 (for $\sigma_{e_m} $) and 0.00021(for $\sigma_{e_f} $).


\subsection{Timing}
While the model is solved and calibrated at an annual frequency, we report quarterly impulse response functions to assess the aggregate business cycle effects of labor market outcomes. The quarterly impulse responses reported are obtained by quarterly interpolation of each annual response path.\footnote{The model is solved at an annual frequency, so the impulse responses are driven by the 72 bp annual innovation (given in Appendix G). The quarterly figures are these same annual paths resampled onto a quarterly grid by interpolation, which changes the time resolution of the response, not its magnitude. The 72 bp annual shock is equivalent to a 36 bp surprise at the quarterly frequency ($36\times\sqrt{4}=72$), which is displayed in Figure \ref{fig:mp_irf}.} No parameter is re-estimated and no moment is re-matched in this step. The annual responses are left unchanged at integer-year horizons and are connected at a finer temporal resolution, so that the sign, magnitude, and persistence of every response are those of the calibrated annual model.\footnote{ The algorithm used for the quarterly interpolation is a shape-preserving piecewise-cubic Hermite interpolation (in the MATLAB \textit{pchip} scheme).} Rate variables (inflation, the policy rate, the interest wedge) are expressed in basis points and the remaining variables in percentage deviations from steady state.

\section{The Impact of Monetary Policy Shocks }\label{MP_shock}

We outline the mechanism of adjustment back to the steady state after a monetary policy shock, which, as mentioned in Section \ref{CPHS_data}, we estimate using monthly data. To understand the monetary policy mechanism and inflation outcomes, we consider the impact of a one standard deviation contractionary monetary policy shock on the economy in a variety of environments, which may be relevant to EMDEs generally, and India specifically (varying degrees of formality, presence of public sector in the labor market).\footnote{We estimate $0.032$ as one standard deviation of the OIS surprise in Section \ref{CPHS_data}. OIS surprise is defined as the percentage change in the one-month OIS rate on the day of the policy announcement. Since the variable leg of OIS tracks the Mumbai overnight interbank rate, which in turn tracks the overnight policy Repo rate, the change in OIS on the day of announcement represents the difference between the announced policy rate and the expected policy rate. So the absolute surprise is $0.032$ times the expected policy repo rate. The average repo rate was $6.5\%$ over 2014-19. The surprise is $0.032\times 6.5\%\approx 0.21$ percentage points (i.e.\ about $21$ basis points at a monthly frequency). Since the IRFs are presented at a quarterly frequency, we convert this to a quarterly innovation under the assumption of uncorrelated monthly surprises, $\sqrt{3}\times 0.21\approx 0.36$ percentage points (i.e., $36$ basis points). Accordingly, we set the monetary-shock standard deviation for the impulse-response experiment to $36$ basis points. }


We first highlight the general equilibrium mechanism behind how monetary policy transmission occurs in the baseline model. These impulse response functions are given in Figures \ref{fig:mp_irf_1}, \ref{fig:mp_irf_2} and \ref{fig:mp_irf_3}. \\

A contractionary monetary surprise raises the policy rate, and, with sticky prices, the real rate rises with it. Households respond by cutting consumption today relative to the future, so consumption and the household’s stochastic discount factor (SDF) fall on impact. This movement in the SDF is central to the transmission: in a search-and-matching economy the discount factor is the pricing core for the surplus of a job match, so a lower SDF (equivalently, the higher real return) means firms and workers discount the future value of a match more. The labor market therefore moves through two reinforcing forces: the fall in current demand for each sector’s output, and the SDF-driven revaluation of the future surplus from employment. These two forces pull output down approximately by a quarter of a percent while inflation declines.
Because formal wages are rigid, the SDF-driven fall in the present value of a match shows up only as a gradual decline in formal vacancy posting and tightness, not in employment, which barely moves (note the \(10^{-5}\) and \(10^{-4}\) scales). The persistence in the formal block comes instead through capital: the capital stock and per-capita capital fall and recover sluggishly, pulling formal output into a shallow, hump-shaped decline. \\

The formal margin thus contributes little to the cyclical quantity adjustment and mainly supplies the slow-moving tail.
The adjustment is borne by the informal sector. Informal wages are flexible, so the drop in current demand and the lower SDF-discounted continuation value of a match feed directly into sharply lower casual and self-employment wages on impact; informal tightness and vacancies fall as the discount factor revalues informal matches downward. Casual and self-employment fall, and informal unemployment increases. Because informal matches are short and the market clears fast, these large responses return to steady state quickly. So overall and informal employment trace the same sharp-but-brief path, while capital and the terms of trade govern persistence. Aggregate output and employment therefore contract mainly through the informal margin, precisely the asymmetry we find in the data (Figure~\ref{fig:LLP}).\\

To summarize: A contractionary monetary policy shock leads to a decline in aggregate consumption, a decline in inflation after an initial increase, a decline in output, a decline in investment, a decline in the capital stock, and a decline in private formal employment. Unemployment rises in both formal and informal labor markets, while both casual and self-employment fall. The model-generated impulse response functions are broadly consistent with the impulse response functions in Figure \ref{fig:LLP}, where a monetary policy shock leads to lower inflation and lower output, \textit{via} lower employment in the informal labor market (with both self and casual employment declining) and lower tightness in the formal labor market.\\

 The aggregate output response in the model may appear small relative to a full-scale DSGE, but it is consistent with the empirical evidence presented in our paper. In the local-linear-projection IRFs of  Figure~\ref{fig:LLP}, a one-standard-deviation contractionary monetary surprise moves the dynamic factor of economic activity by only a few tenths of a percent (impact effect around $-0.15$ percent), and total self-and-casual (informal) employment by roughly one percent, while core inflation declines by about $-0.4$ percentage points.\footnote{The decomposition (lower-left panel) shows that aggregate disinflation is driven by the informal sector: with flexible wages, informal marginal cost falls sharply, which is reinforced by the fall in the stochastic discount factor. While we don't show the formal inflation IRF because of space constraints, formal inflation is nearly flat because of high price adjustment costs in the formal economy, and formal marginal cost responds less because of frictional wage determination. Both the real and the nominal responses to a monetary surprise operate through the informal labor market and are amplified by the household’s stochastic discount factor, while the formal sector transmits the shock slowly and primarily via capital.} The model’s output response is of the same order of magnitude as these empirical estimates— and lies within their (wide) confidence bands. The muted aggregate response on output is therefore a feature we document in the data.\\

 The sectoral pattern matches, not just the magnitude. The empirical IRFs show that the adjustment to a monetary surprise is concentrated on the informal margin: the self-and-casual employment response is economically meaningful and statistically significant, whereas the salaried (formal-sector) response is insignificant and volatile (Figure~\ref{fig:LLP}). The model reproduces this asymmetry. Formal employment is nearly unresponsive to monetary shock, while the informal margin (casual and self-employment) absorbs the cyclical adjustment. The small aggregate output movement reflects in both the data and the model, and the real response operates through the informal labor market rather than through a large swing in formal-sector activity.\footnote{Our framework is, by design, a labor-market model: real transmission runs through search-and-matching employment, which adjusts slowly, and the model deliberately abstracts from other forms of (financial) accelerator mechanisms — that generate large output fluctuations in richer DSGEs. The contribution of our model lies in the salient features and the dynamics of adjustment in formal and informal labor markets.}
\\

    


\begin{figure}[htbp!]
    \centering

    \subfloat[]{\includegraphics[scale=0.5]    {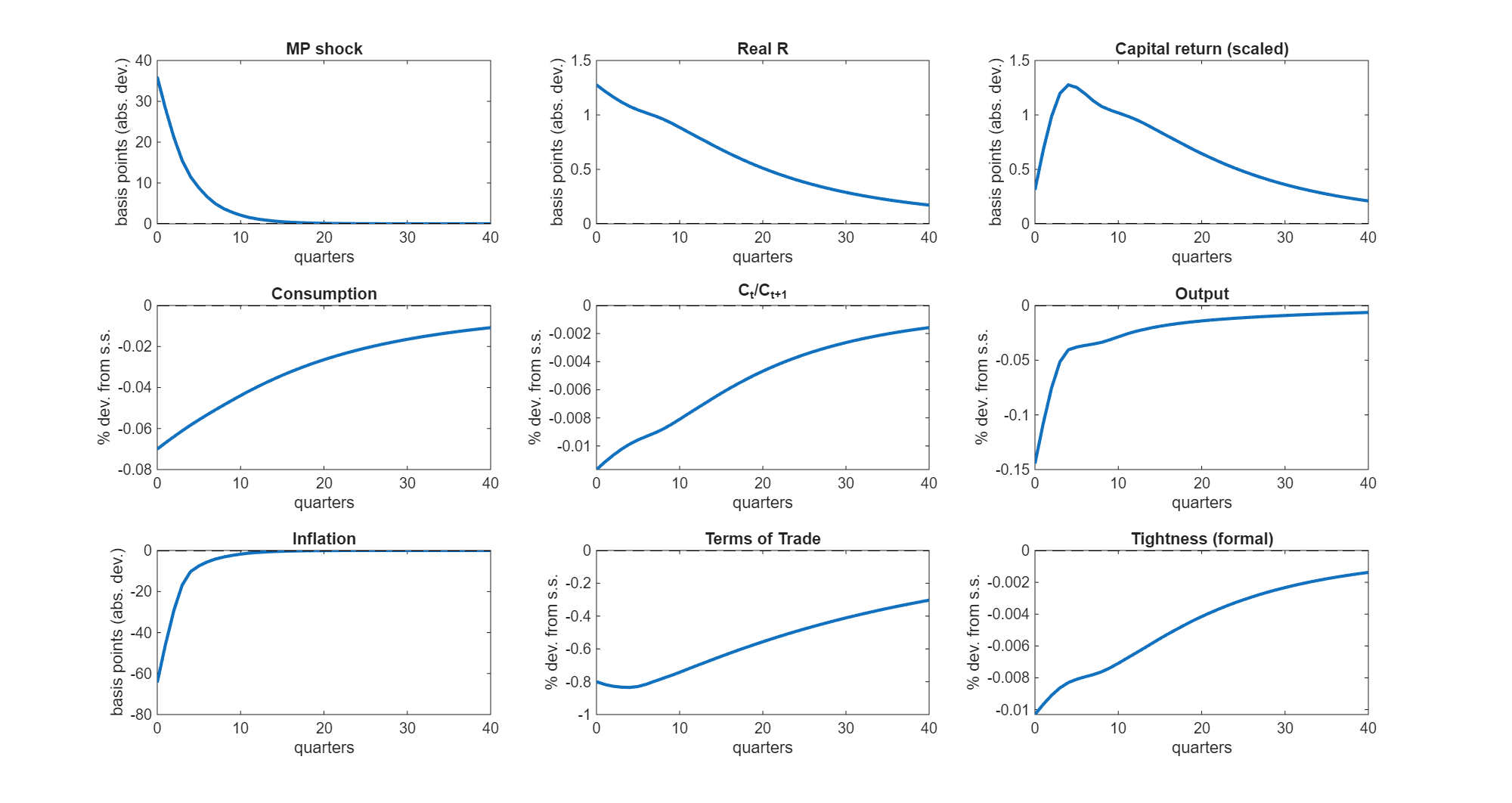}\label{fig:mp_irf_1}}
    \caption{Impulse Response of a Monetary Policy Shock (continued on next page)}
    \label{fig:mp_irf}
\end{figure}

\begin{figure}[htbp!]
    \ContinuedFloat
    \centering

    \setcounter{subfigure}{1}

    \subfloat[]{\includegraphics[scale=0.5]{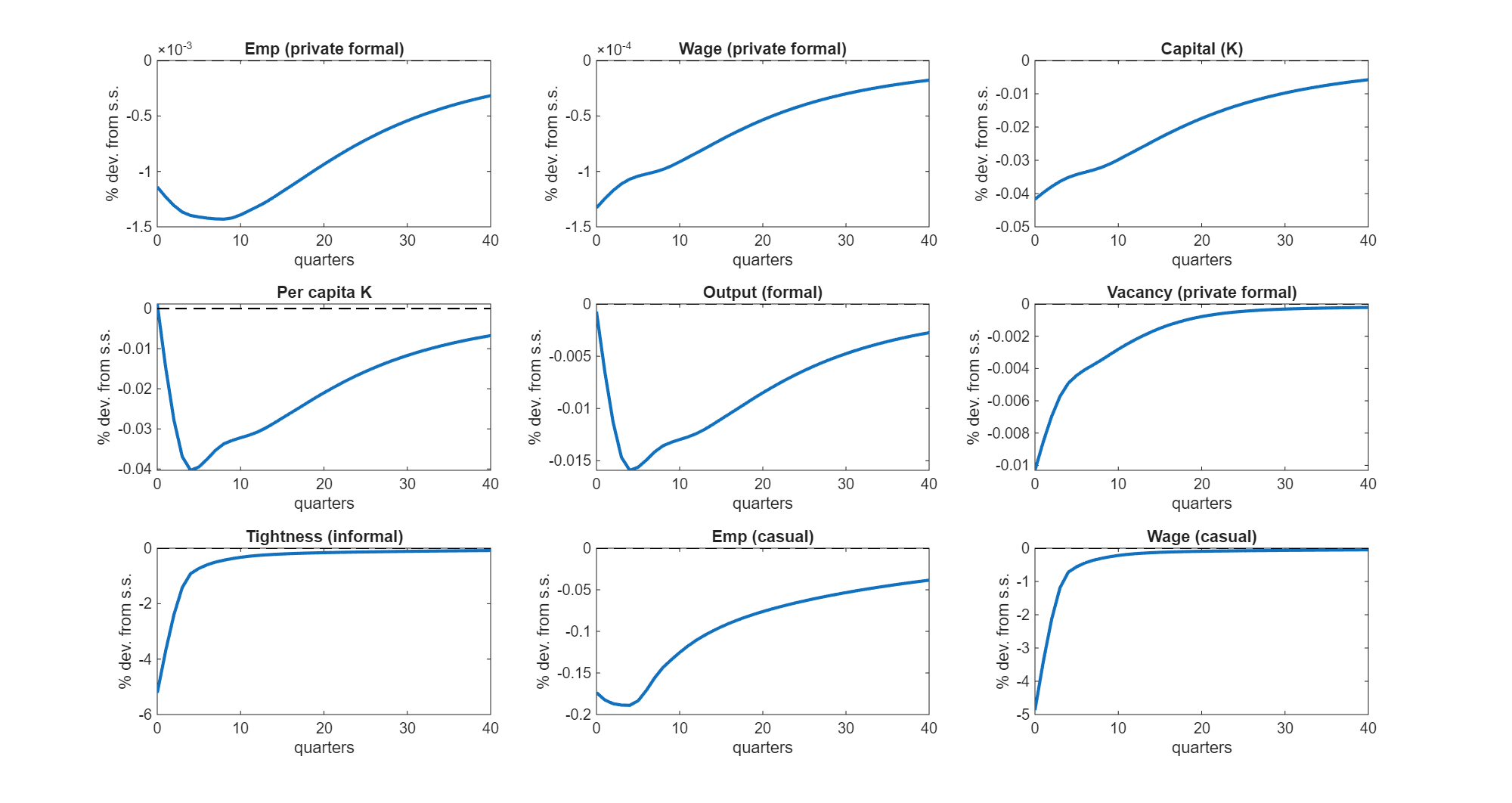}
    \label{fig:mp_irf_2}}\\
    \subfloat[]{\includegraphics[scale=0.5]{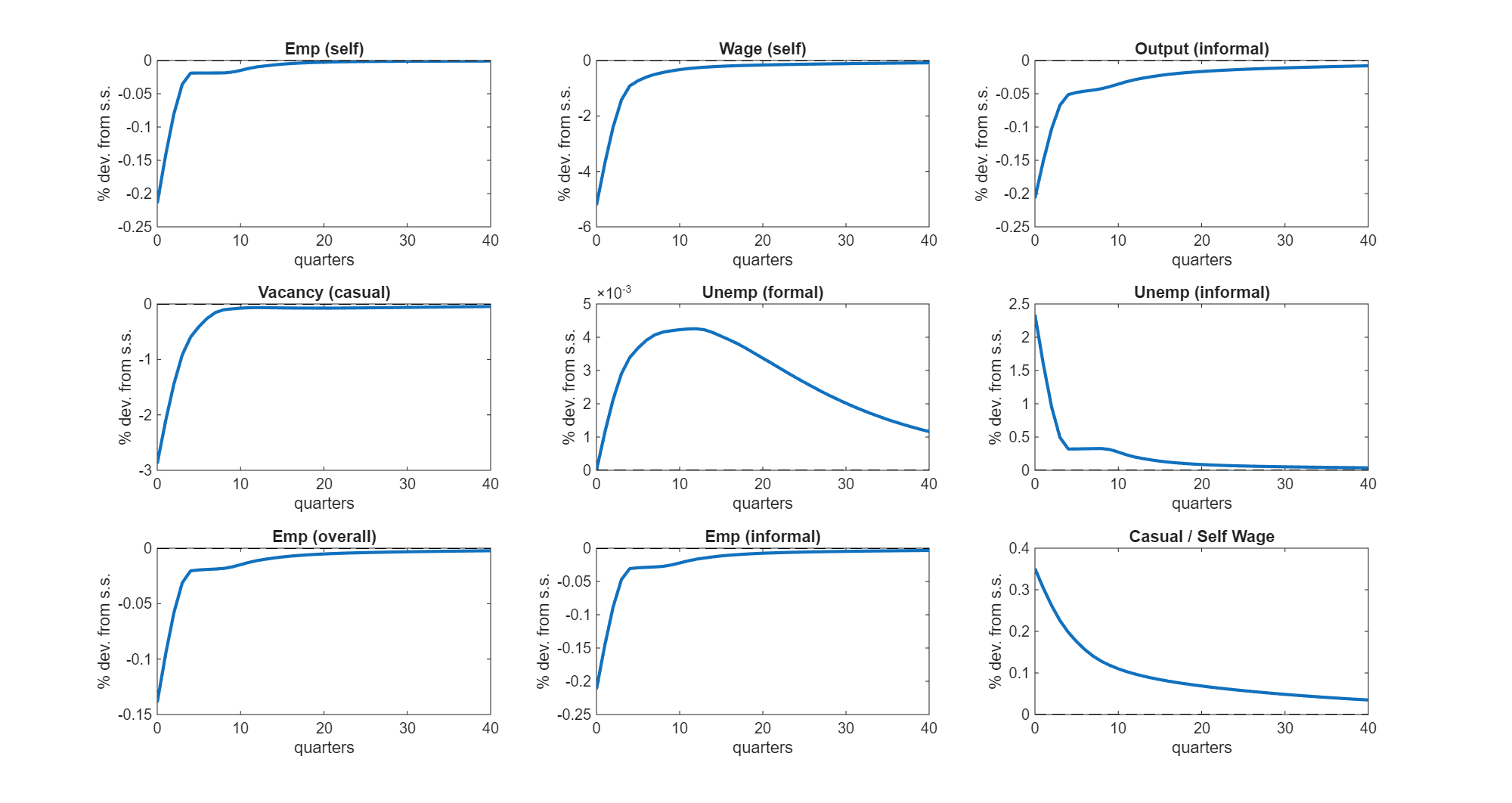}\label{fig:mp_irf_3}}

    \caption{Impulse Response of a Monetary Policy Shock}
\end{figure}

\section{Policy Experiments}


Many EMDEs are characterized by structural features such as varying degrees of formality/informality, routine revisions in the public sector wage, and varying degrees (or linkages) of informal product market participation in the production process. We study the impact of a contractionary monetary policy shock on inflation outcomes in three such environments. We compare the impact with the baseline for changes in formality, $\phi$, a change in the public sector, $w_g$, and a change in the formal input elasticity with respect to output, $\gamma$. The first experiment proxies for higher formality in the economy. The second experiment assesses the general equilibrium effects of periodic revisions in public sector wages enacted by many developing countries, including India. The third experiment is also a proxy for more formality in the economy. 

\subsection{Higher Formality}
\label{PolEff}

The monetary surprise is the same, but what is salient is that the inflation and terms-of-trade responses are virtually identical across the baseline and the higher $\phi$ economy (overlapping lines in the Inflation and Terms-of-Trade panels). This is a property of the two-sector Phillips block in Section~\ref{NKPC}. A higher formal share lowers the slope of the formal Phillips curve and raises that of the informal one, and the terms of trade enters the two sectoral curves (equations~\eqref{eq:NKPC_formal} and \eqref{eq:NKPC_informal}) with opposite signs; the $\phi$-driven reallocation therefore nets out of aggregate inflation.\\


In the more formalized economy consumption falls by less, the consumption-growth term $\frac{C_t}{C_{t+1]}}$ moves by less, and the real rate rises by less. A larger $\phi$ means a bigger share of the economy is in the formal sector, which is capital-using and has long-lived job matches (lower separation into the formal pool relative to informal). Because capital adjusts slowly, a larger formal sector means the real adjustment to the monetary shock gets spread out. This cushions aggregate income. A smaller, more gradual hit to aggregate income on impact means the household doesn’t need to cut current consumption as sharply relative to expected future consumption.  As the movement in the discount factor dampens, the intertemporal channel becomes weaker. As a result, capital, formal output, formal vacancies, formal-sector tightness, and private formal employment respond less, and formal unemployment rises by less.\\


The informal sector moves more quickly, driven by more flexible wages (in the self-employment sector) and faster labor-market turnover, depending on market conditions. It continues to absorb most of the high-frequency adjustment. As a result, casual and self-employment wages, informal tightness, vacancies, employment, and informal output trace a similar transitory path regardless of the degree of formalization. Aggregate output and employment therefore move, but to a lesser degree, due to the combination of the effects of both sectors. \\

\begin{figure}[htbp!]
    \centering 
    
    \subfloat[]{\includegraphics[scale=0.5]{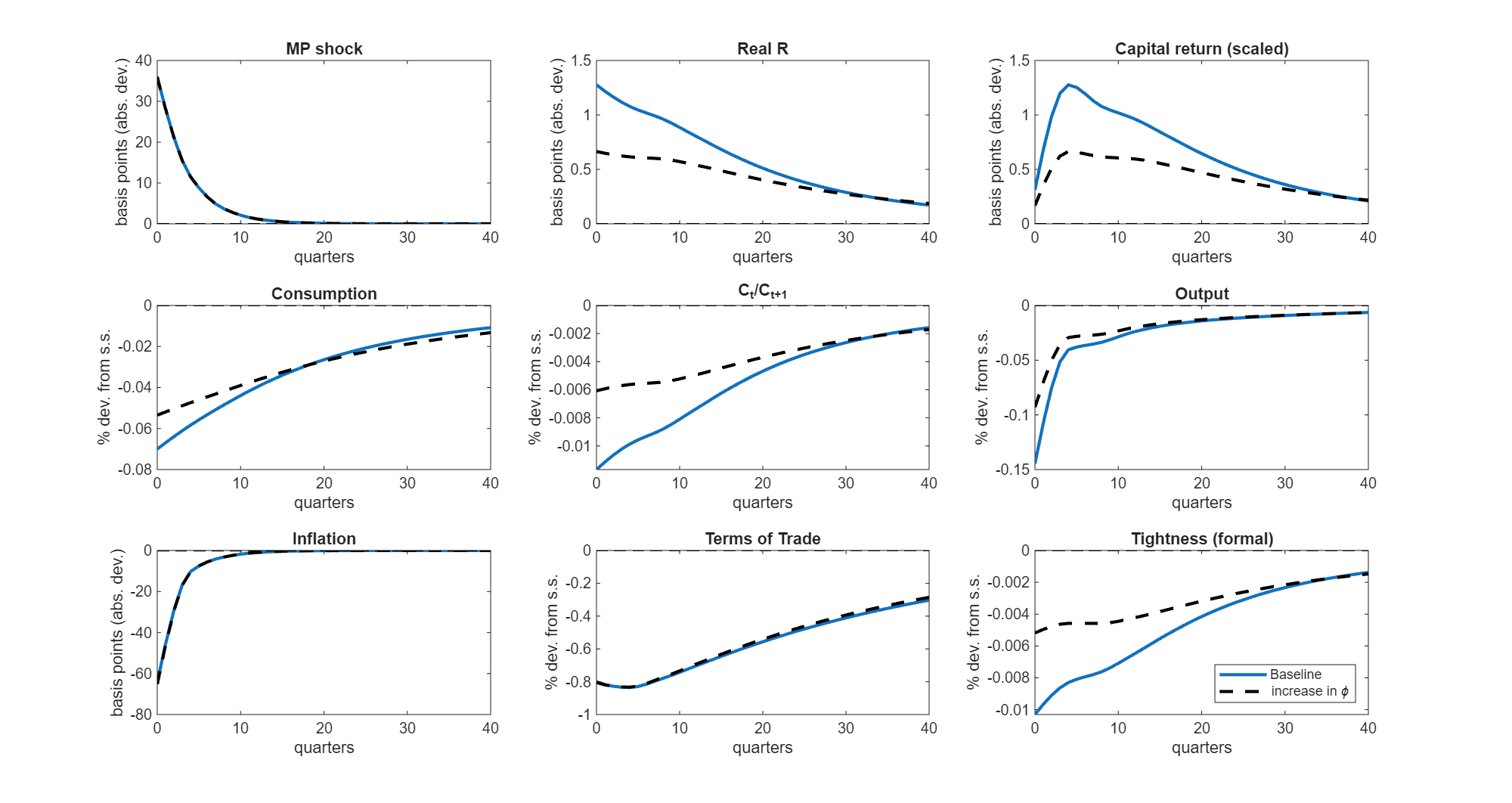}\label{fig:high_phi_1}}\\
    \subfloat[]{\includegraphics[scale=0.5]{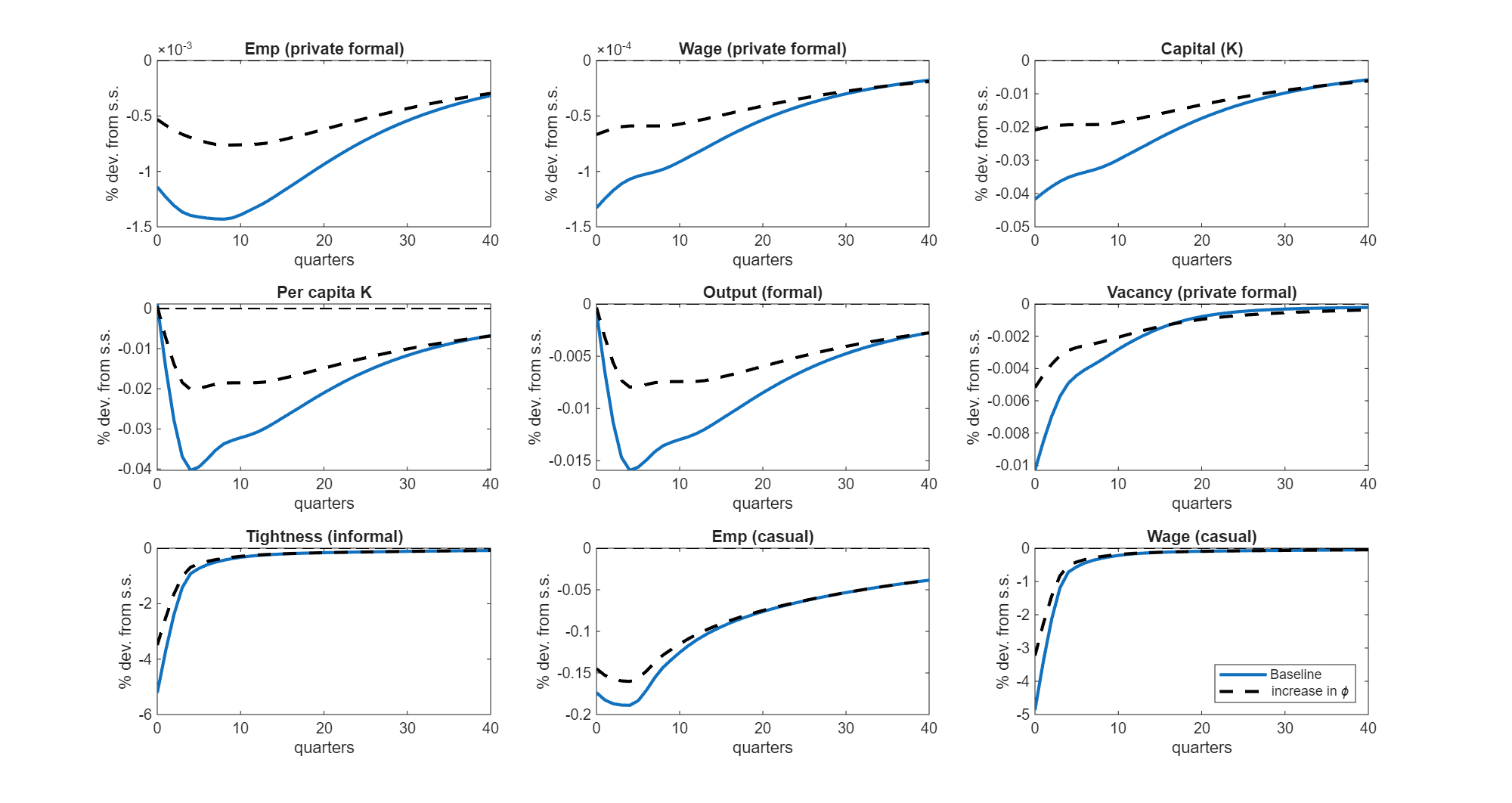}\label{fig:high_phi_2}}\\
    
    \caption{Monetary Policy Shock with Higher $\phi$ (continued on next page)}
    \label{fig:high_phi}
\end{figure}

\begin{figure}[htbp!]
    \ContinuedFloat
    \centering 

    \setcounter{subfigure}{2}

    \subfloat[]{\includegraphics[scale=0.5]{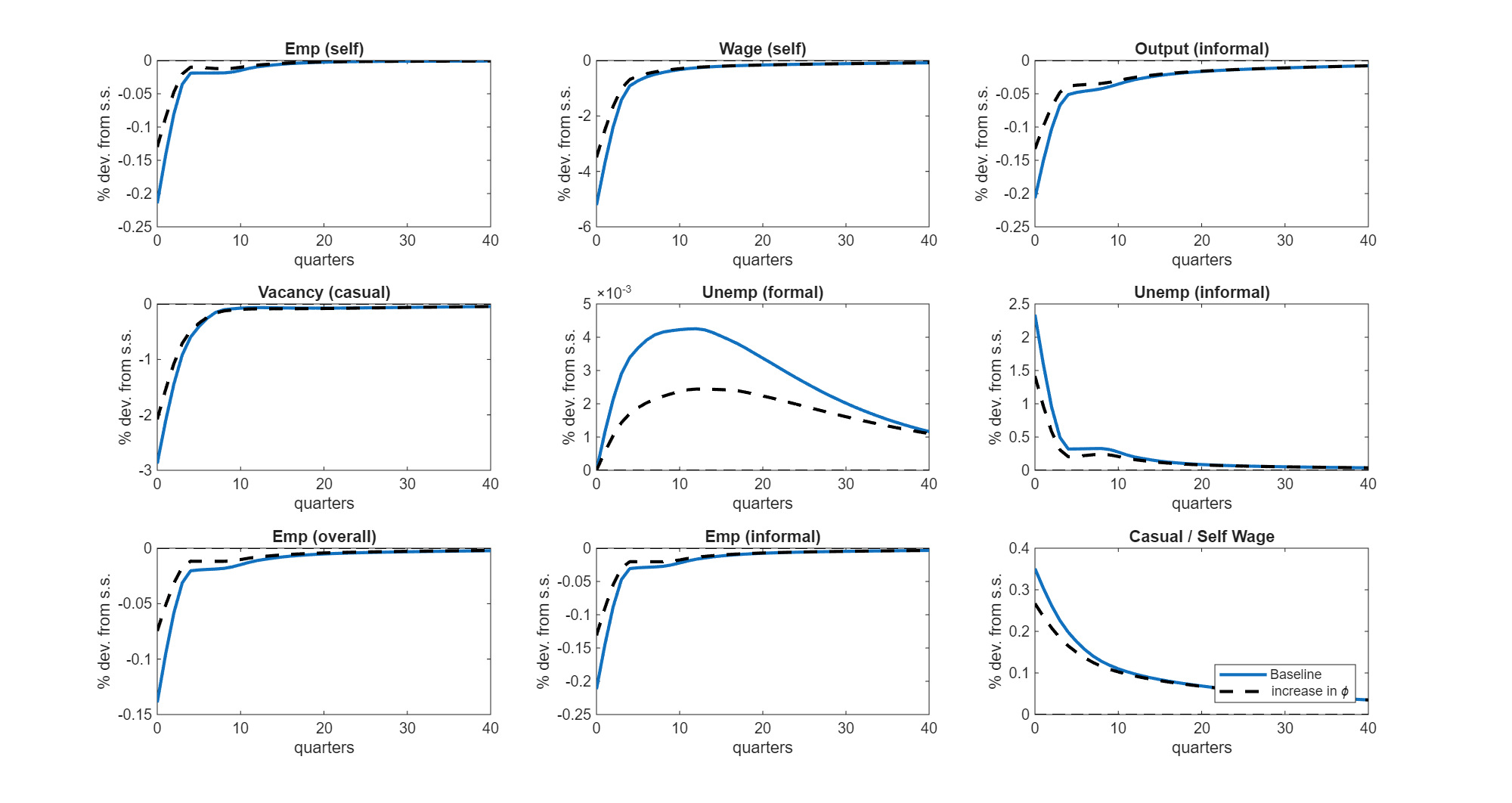}\label{fig:high_phi_3}}\\
    
    \caption{Monetary Policy Shock with Higher $\phi$}
\end{figure}

    







\subsection{Increase in the Public Sector Wage}
Emerging market and developing economy formal labor markets have a high public sector presence.  We now examine how a contractionary monetary policy shock interacts with an increase in the public sector wage by 23 \%, the most recent public sector pay increases instituted in 2015 in India, as part of the  Seventh Pay Commission (Figures \ref{fig:high_w_g_1}-\ref{fig:high_w_g_3}).\footnote{See \href{https://doe.gov.in/files/cenetral-pay_document/7cpc_report_eng.pdf}{Chapter 16} of \textit{Report on 7th CPC}.} \\

The exercise reveals an interesting takeaway. A higher public sector wage leads to an increase in $w_{g,t}$ (via an increase in $\bar{w}_g$). This raises the public sector outside option. A contractionary shock raises the real return and makes current consumption relatively expensive.  Both $C_t$ and the stochastic discount factor fall. A lower stochastic discount factor means that future wages, profits, job relationships, and capital returns are less valued in current utility terms. This weakens the continuation value of employment and capital accumulation. A higher return reduces desired investment. \\

Recall that $\lambda_p>\lambda_g$. This makes a private job less secure. A higher public sector wage raises the formal sector outside option, and therefore supports the private wage. However, a contractionary shock still lowers the stochastic discount factor, which puts downward pressure on the private sector wage, $w_{pt}$. The public wage provides a stronger "floor" in the net. Consumption falls less than aggregate output. 
The private formal wage, formal tightness, private formal employment, formal unemployment, capital, and formal output are strongly cushioned from the higher public wage.

Aggregate output combines formal and informal inputs. We have seen that formal output falls less in the transition to the steady state. Because the calibrated value of $\gamma$ is small ($0.30$), the informal input receives a larger weight, $1-\gamma$. Formal sector declines therefore need not translate into aggregate output falls. However, because labor markets are segmented, the higher public wage directly protects formal workers, but does not directly insure casual and self-employed workers. Informal employment (both self, casual, and total) declines by a similar magnitude compared to the baseline. 
\\

Inflation remains close to the baseline response since the public sector wage does not directly enter the aggregate NKPC in equation (\ref{eq:NKPC_aggregate_quant1}). It affects inflation indirectly through other variables ($TT_t, \frac{Y_t}{C_t}, L_{It}, w_{st}$). These effects don't reinforce each other in the NKPC. Their net effect is sufficiently small such that inflation remains close to the baseline response.

\begin{figure}[htbp!]
    \centering 
   
    \subfloat[]{\includegraphics[scale=0.5]{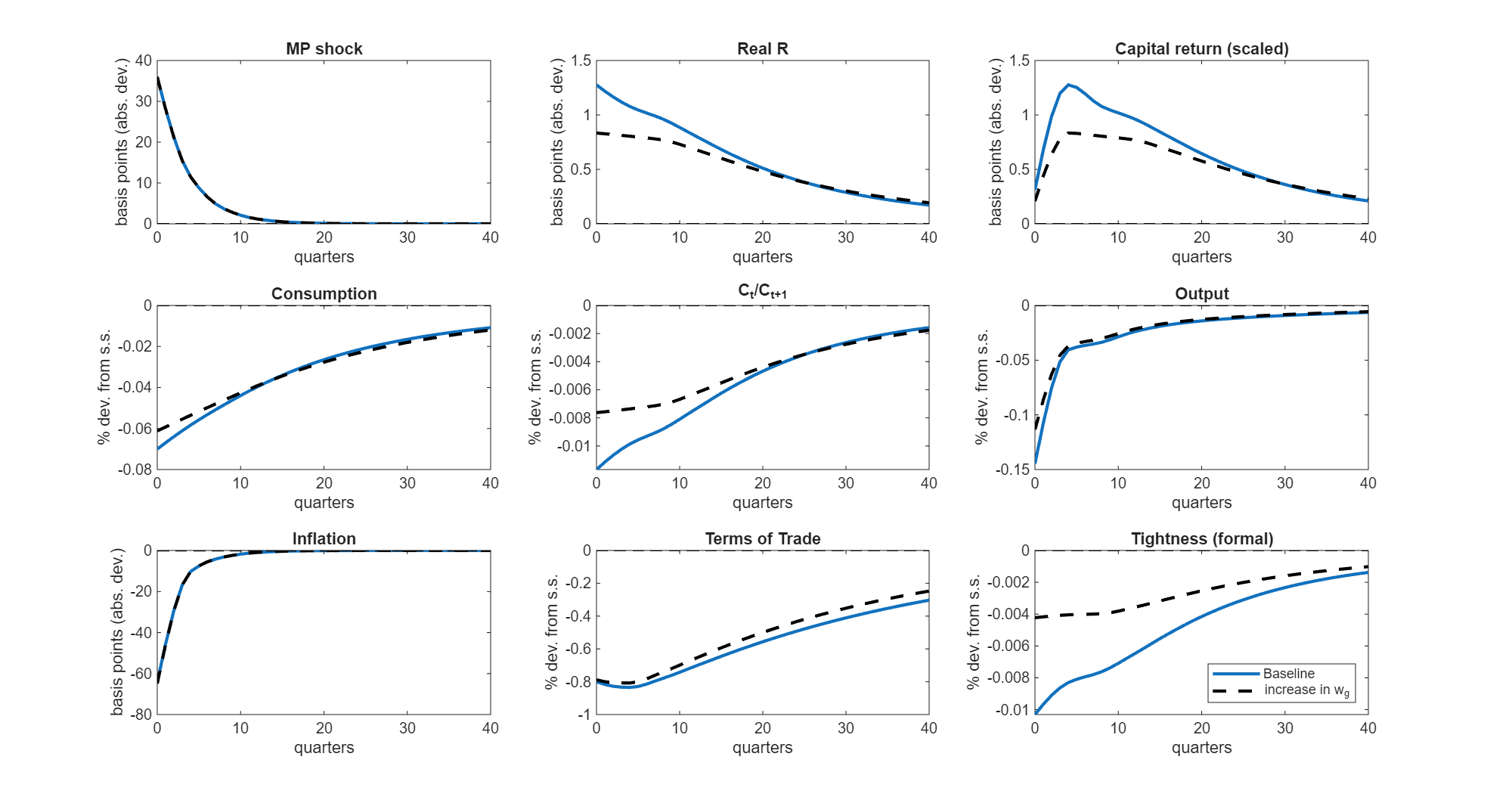}\label{fig:high_w_g_1}}\\
    \subfloat[]{\includegraphics[scale=0.5]{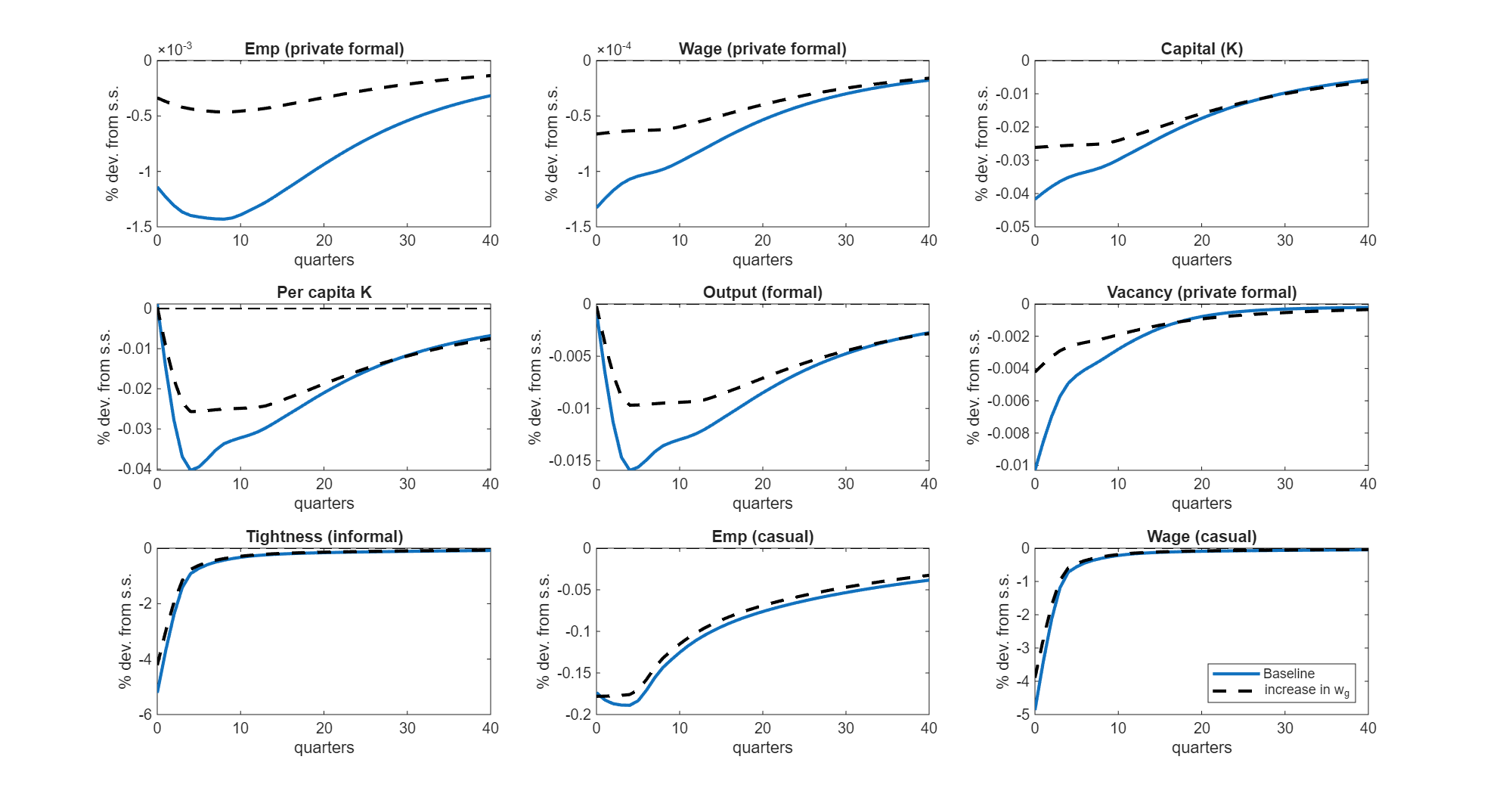}\label{fig:high_w_g_2}}\\

    \caption{Monetary Policy Shock with Higher Public Sector Wage (continued on next page)}
    \label{fig:high_w_g}
\end{figure}

\begin{figure}[htbp!]
    \ContinuedFloat
    \centering 

    \setcounter{subfigure}{2}

    \subfloat[]{\includegraphics[scale=0.5]{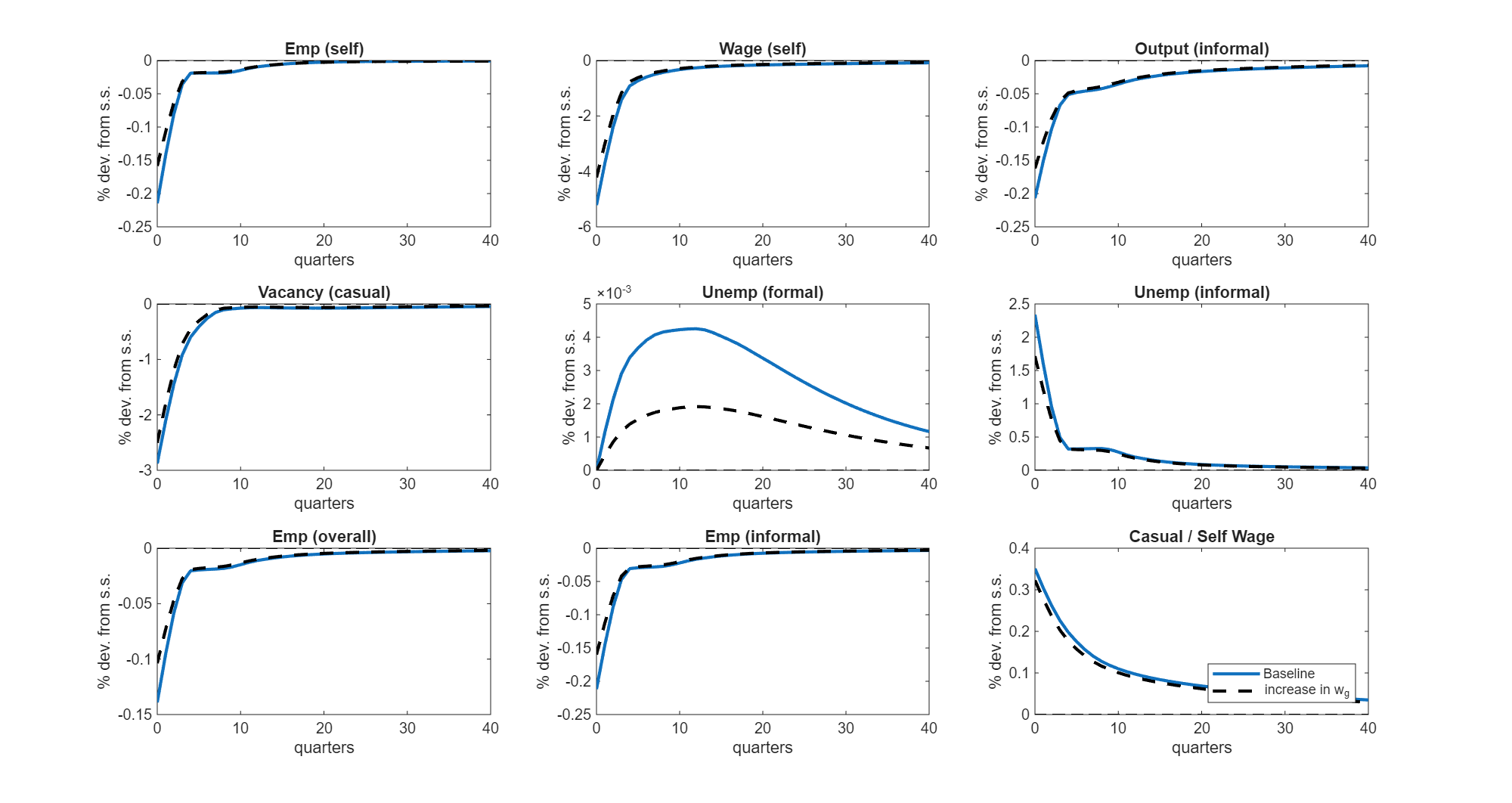}\label{fig:high_w_g_3}}\\

    \caption{Monetary Policy Shock with Higher Public Sector Wage}
\end{figure}

   






\subsection{Increase in the Formal Good Elasticity of Output}

Finally, to proxy for an increase in formality in production, in our model, a one \% increase in the use of the formal good as an input translates to a $\gamma$ percentage increase in final output - the formal good elasticity with respect to output. We estimate the parameter $\gamma$ in Table \ref{tab:parameters} of Section \ref{QM} to match the target variables in the data. Figures \ref{fig:high_gamma_1}, \ref{fig:high_gamma_2}, and \ref{fig:high_gamma_3} show the effect of a contractionary monetary policy shock on the economy when $\gamma$ is (arbitrarily) 25 \% greater than its baseline value in Table \ref{tab:parameters}. \\

    

   


\begin{figure}[htbp!]
    \centering
   
    \subfloat[]{\includegraphics[scale=0.5]{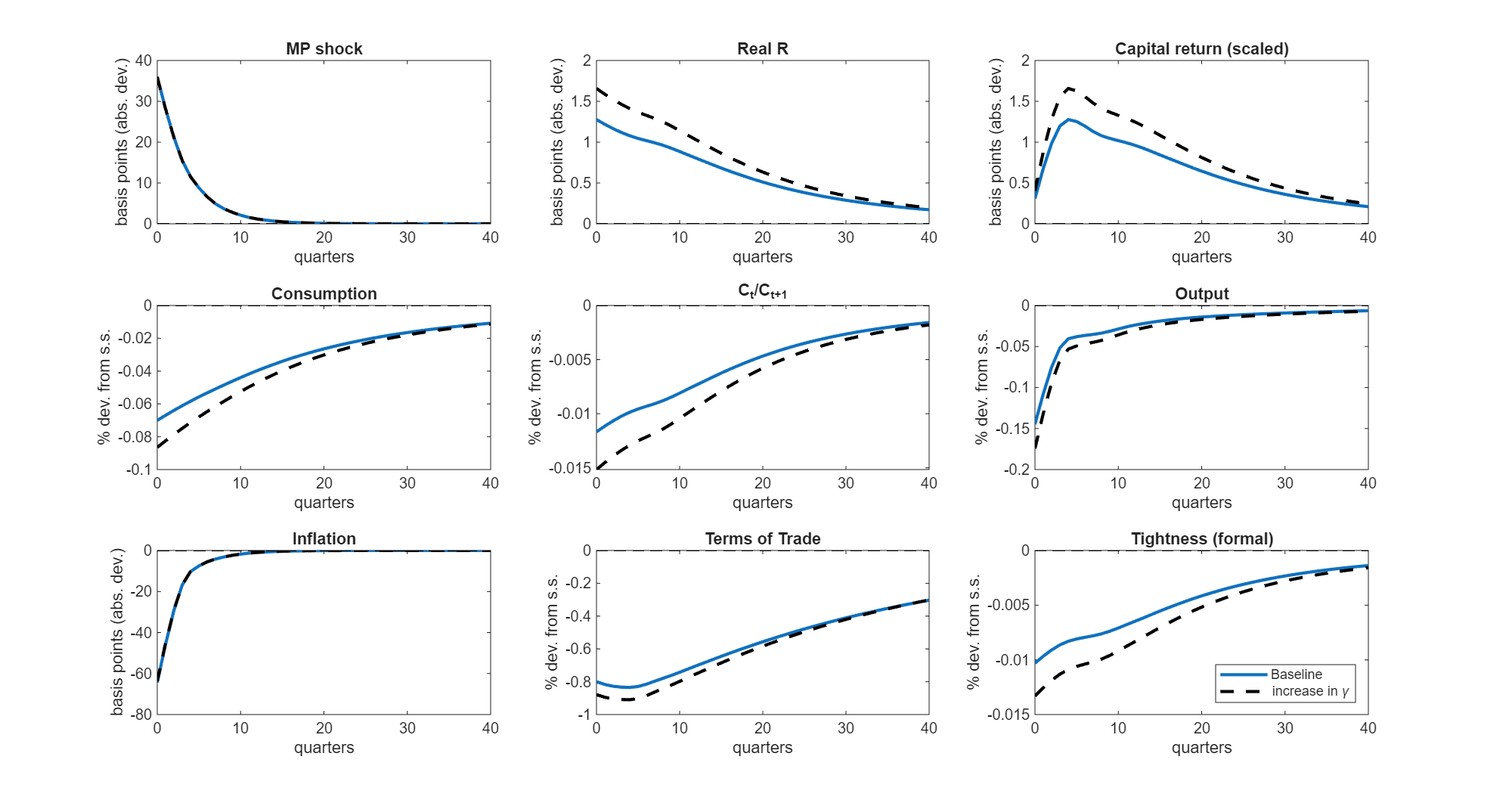}\label{fig:high_gamma_1}}\\
    \subfloat[]{\includegraphics[scale=0.5]{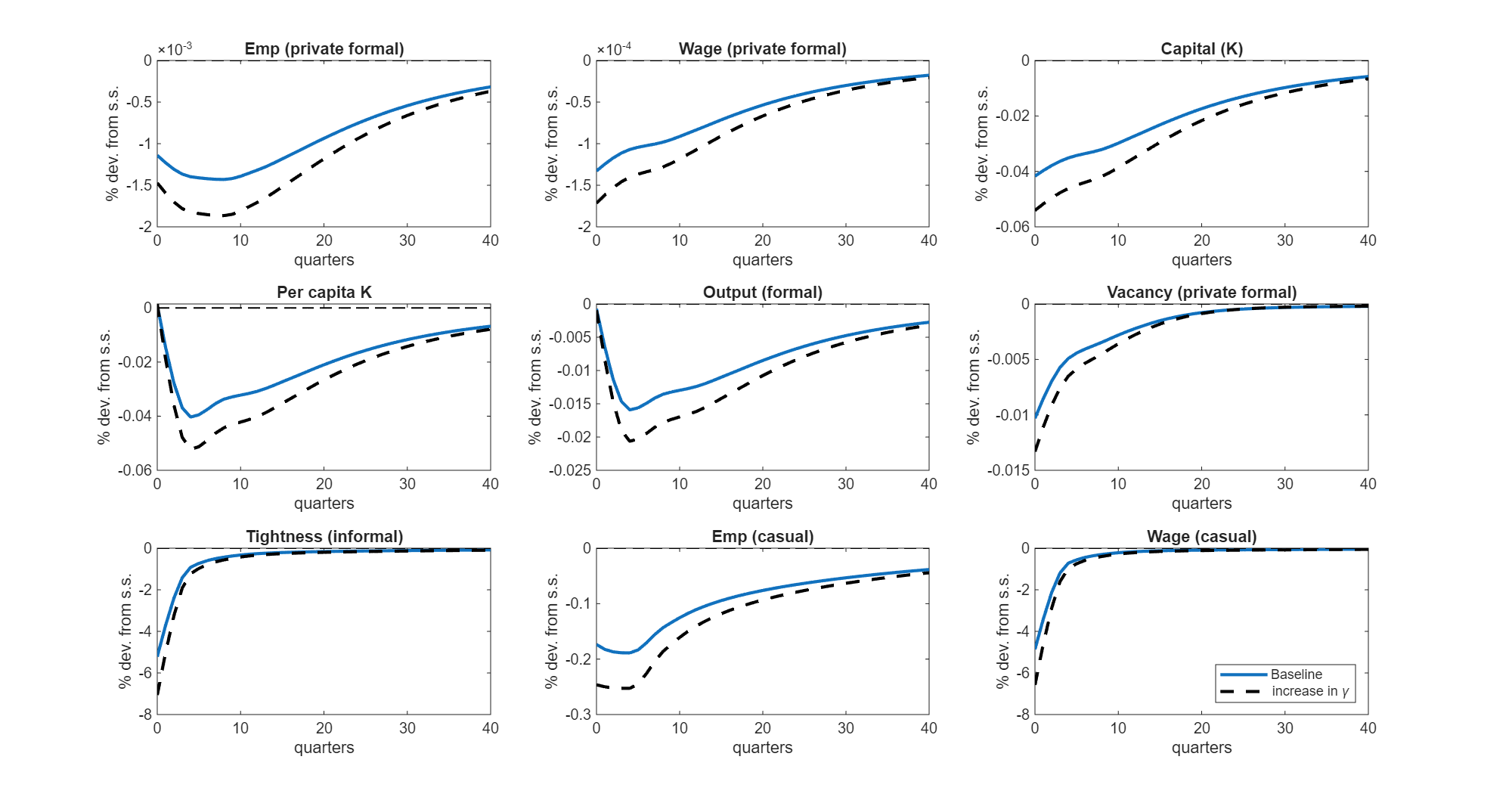}\label{fig:high_gamma_2}}\\

    \caption{Monetary Policy Shock with Higher $\gamma$ (continued on next page)}
    \label{fig:high_gamma}
\end{figure}

\begin{figure}[htbp!]
    \ContinuedFloat
    \centering

    \setcounter{subfigure}{2}

    \subfloat[]{\includegraphics[scale=0.5]{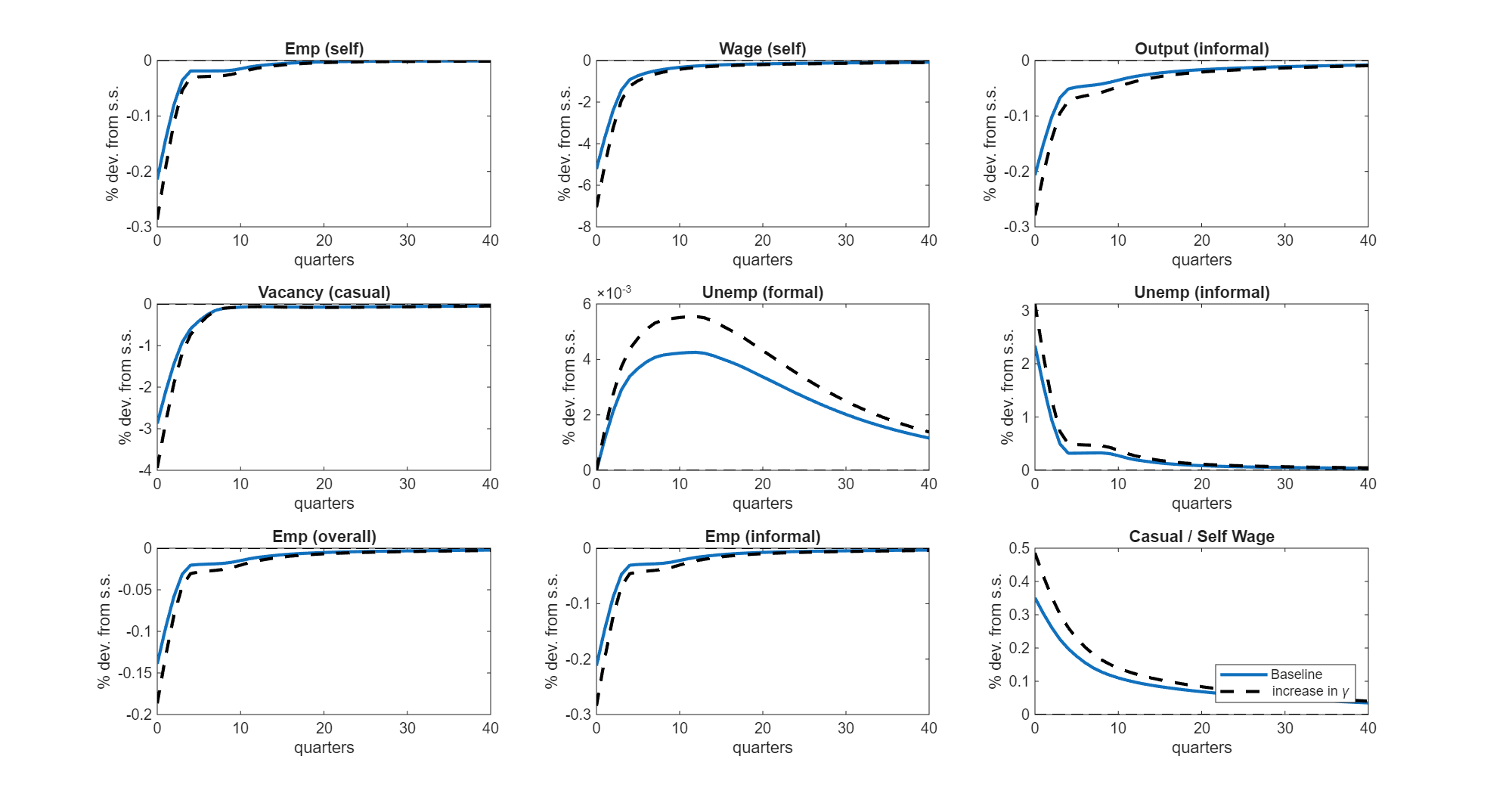}\label{fig:high_gamma_3}}\\

    \caption{Monetary Policy Shock with Higher $\gamma$}
\end{figure}

Unlike in the case of a higher $\phi$, a higher value of $\gamma$ engineers a larger fall in consumption and output by the monetary policy shock. The impact of a contractionary monetary policy shock is, however, more visible at the sectoral level. Not only in the formal sector, but the amplification of $\gamma$ also affects the informal sector impulses as well. Wages and labor market tightness of both sectors are contracting more deeply than at baseline. A higher $\gamma$ tilts final demand toward the formal good, which is capital-using and interest-sensitive, and therefore more volatile under an MP shock. By making the rate-sensitive formal good a bigger share of the economy, a higher $\gamma$ hands the monetary shock a larger lever, so the aggregate real contraction is stronger. That stronger aggregate contraction is then propagated to the rest of the economy through the dampened stochastic discount factor, which discounts the future value of a filled match more heavily, so firms reduce vacancies and tightness falls more in both sectors. Informal tightness, casual and self-employment, hence falls more. To summarise, $\gamma$ is an amplifier of the real transmission unlike $\bar{w}_g$, because it pulls aggregate demand more toward the rate-sensitive sector.

\section{Conclusion}

 EMDE labor markets are characterized by rich labor market heterogeneity.  A proper evaluation of the benefits of stabilization policy requires understanding how monetary transmission occurs through labor markets. We highlight two prevalent features of labor markets in the Indian context. First, the proportion of informal labor has not substantially shrunk over several decades despite the large-scale liberalization episodes experienced in India. Self- and casual employment constitute above 70 percent of aggregate employment.
 Second, EMDE formal labor markets, like in India, are characterized by large public employment shares. A realistic model of monetary policy transmission would need to incorporate both these features. \\

 Our paper contributes to a growing literature on informal labor markets and monetary policy. We provide new insights into the transmission of monetary policy in a large EMDE with heterogeneous labor markets characterized by public and private formal jobs, and self- and casual jobs. Each of these types of employment interacts in general equilibrium.  We identify a set of stylized facts on labor markets and characterize how different types of employment (formal, informal) vary across the Indian business cycle using annual data based on employment and unemployment survey rounds by \citet{nss}, \citet{plfs}, and the \citet{klems} dataset from 1980-81 to 2019-20. The generation of stylized facts on Indian labor market dynamics has recently been made possible with the \citet{klems} data. To the best of our knowledge, this is the first rigorous analysis using annual employment data (constructed using information from \citet{nss}, \citet{plfs}, and \citet{klems} datasets). We augment our empirical analysis with high-frequency monthly data from the \citet{cphs} dataset to generate IRFs using local projections that quantify the impact of monetary policy shocks on inflation, the unemployment rate, and output. Our research complements a growing literature on the impact of monetary policy under informality. \\

 We construct a medium-scale NK-DSGE model with dual labor markets that are segmented and characterized by search and matching frictions in both formal and informal labor markets. While our model is calibrated to India, the NK-DSGE setup is general enough to study monetary policy transmission in countries with heterogeneous labor markets.  Our theoretical contribution is an analytical characterization of how formality affects the aggregate NKPC's marginal-cost coefficients. We show that greater formality can affect the aggregate NKPC along two margins. First, it changes the marginal-cost sensitivity of inflation through the relative contributions of formal and informal price setters, together with the general-equilibrium effect operating through the steady-state output-consumption ratio. Holding sectoral expenditure weights fixed, greater formality distributes formal-sector demand across a larger measure of firms, weakening their incentive to adjust prices relative to the associated adjustment costs. Conversely, the declining measure of informal firms concentrates informal-sector demand among fewer price setters, strengthening their pricing response. The aggregate effect depends on the relative strength of these opposing forces and the adjustment in the steady-state output-consumption ratio, so that greater formality may either flatten or steepen the aggregate NKPC. \\
 
 We show that the model IRFs match the empirically generated IRFs reasonably well, suggesting that our model is a useful laboratory to think about monetary policy shocks and their inflationary consequences via heterogeneous labor markets.\\


Our model provides a realistic and tractable framework to think about policy counterfactuals and the impact of monetary policy shocks via heterogeneous labor markets. Allowing labor to be divided between public-formal, private-formal, casual, and self-employed provides a transmission mechanism whose aggregate impacts depend on the economy’s labor force composition. This provides a richer understanding of why monetary policy transmission might operate very differently based on the labor market composition across EMDEs like India. 





\newpage
\begin{onehalfspacing}
\pdfbookmark[1]{References}{references}
\printbibliography

@article{fernandez2015informal,
  title={Informal employment and business cycles in emerging economies: The case of Mexico},
  author={Fern{\'a}ndez, Andr{\'e}s and Meza, Felipe},
  journal={Review of Economic Dynamics},
  volume={18},
  number={2},
  pages={381--405},
  year={2015},
  publisher={Elsevier}
}

@article{alberola2020does,
  title={Does informality facilitate inflation stability?},
  author={Alberola, Enrique and Urrutia, Carlos},
  journal={Journal of Development Economics},
  volume={146},
  pages={102505},
  year={2020},
  publisher={Elsevier}
}

@article{burlon2019macroeconomic,
  title={Macroeconomic effects of an open-ended asset purchase programme},
  author={Burlon, Lorenzo and Notarpietro, Alessandro and Pisani, Massimiliano},
  journal={Journal of Policy Modeling},
  volume={41},
  number={6},
  pages={1144--1159},
  year={2019},
  publisher={Elsevier}
}

@article{flinn2006minimum,
  title={Minimum wage effects on labor market outcomes under search, matching, and endogenous contact rates},
  author={Flinn, Christopher J},
  journal={Econometrica},
  volume={74},
  number={4},
  pages={1013--1062},
  year={2006},
  publisher={Wiley Online Library}
}

@article{shimer2005cyclical,
  title={The cyclical behavior of equilibrium unemployment and vacancies},
  author={Shimer, Robert},
  journal={American economic review},
  volume={95},
  number={1},
  pages={25--49},
  year={2005},
  publisher={American Economic Association}
}

@article{bielecki2022intergenerational,
  title={Intergenerational redistributive effects of monetary policy},
  author={Bielecki, Marcin and Brzoza-Brzezina, Micha{\l} and Kolasa, Marcin},
  journal={Journal of the European Economic Association},
  volume={20},
  number={2},
  pages={549--580},
  year={2022},
  publisher={Oxford University Press}
}

@article{stevens2007new,
  title={New microfoundations for the aggregate matching function},
  author={Stevens, Margaret},
  journal={International Economic Review},
  volume={48},
  number={3},
  pages={847--868},
  year={2007},
  publisher={Wiley Online Library}
}

@article{nelder1965simplex,
  title={A simplex method for function minimization},
  author={Nelder, John A and Mead, Roger},
  journal={The computer journal},
  volume={7},
  number={4},
  pages={308--313},
  year={1965},
  publisher={The British Computer Society}
}

@article{michaillat2014theory,
  title={A theory of countercyclical government multiplier},
  author={Michaillat, Pascal},
  journal={American Economic Journal: Macroeconomics},
  volume={6},
  number={1},
  pages={190--217},
  year={2014},
  publisher={American Economic Association 2014 Broadway, Suite 305, Nashville, TN 37203-2425}
}

@article{auerbach2013output,
  title={Output spillovers from fiscal policy},
  author={Auerbach, Alan J and Gorodnichenko, Yuriy},
  journal={American Economic Review},
  volume={103},
  number={3},
  pages={141--146},
  year={2013},
  publisher={American Economic Association}
}

@article{coibion2019inflation,
  title={Is inflation just around the corner? The Phillips curve and global inflationary pressures},
  author={Coibion, Olivier and Gorodnichenko, Yuriy and Ulate, Mauricio},
  journal={AEA Papers and Proceedings},
  Volume={109},
  pages={465--469},
  year={2019},
 %journal={American Economic Association.x}
}

@article{das2020does,
  title={Does Inflation Targeting Help Information Transmission?},
  author={Das, Satadru and Surti, Jay and Tomar, Shekhar},
  journal={Indian School of Business WP Forthcoming},
  year={2020}
}

@article{bhadury2021constructing,
  title={Constructing a Coincident Economic Indicator for India: How Well Does It Track Gross Domestic Product?},
  author={Bhadury, Soumya and Ghosh, Saurabh and Kumar, Pankaj},
  journal={Asian Development Review},
  volume={38},
  number={02},
  pages={237--277},
  year={2021},
  publisher={World Scientific}
}

@article{jorda2016time,
  title={The time for austerity: estimating the average treatment effect of fiscal policy},
  author={Jord{\`a}, {\`O}scar and Taylor, Alan M},
  journal={The Economic Journal},
  volume={126},
  number={590},
  pages={219--255},
  year={2016},
  publisher={Oxford University Press Oxford, UK}
}

@article{ramey2018government,
  title={Government spending multipliers in good times and in bad: evidence from US historical data},
  author={Ramey, Valerie A and Zubairy, Sarah},
  journal={Journal of Political Economy},
  volume={126},
  number={2},
  pages={850--901},
  year={2018},
  publisher={University of Chicago Press Chicago, IL}
}

@article{jorda2005estimation,
  title={Estimation and inference of impulse responses by local projections},
  author={Jord{\`a}, {\`O}scar},
  journal={American Economic Review},
  volume={95},
  number={1},
  pages={161--182},
  year={2005},
  publisher={American Economic Association}
}

@article{ghate2018terms,
  title={Terms of trade shocks and monetary policy in India},
  author={Ghate, Chetan and Gupta, Sargam and Mallick, Debdulal},
  journal={Computational Economics},
  volume={51},
  number={1},
  pages={75--121},
  year={2018},
  publisher={Springer}
}

@article{banerjee2020monetary,
  title={A monetary business cycle model for India},
  author={Banerjee, Shesadri and Basu, Parantap and Ghate, Chetan},
  journal={Economic Inquiry},
  volume={58},
  number={3},
  pages={1362--1386},
  year={2020},
  publisher={Wiley Online Library}
}

@incollection{gabriel2016estimated,
    author = {Gabriel, Vasco and Levine, Paul and Yang, Bo},
    isbn = {9780199734580},
    title = "{An Estimated DSGE Model of the Indian Economy}",
    booktitle = "{Monetary Policy in India: A Modern Macroeconomic Perspective}",
    publisher = {Springer Verlag},
    year = {2016},
note={(Eds. Chetan Ghate and Kenneth M Kletzer)}
  
}

@incollection{gabriel2012estimated,
    author = {Gabriel, Vasco and Levine, Paul and Pearlman, Joseph and Yang, Bo},
    isbn = {9780199734580},
    title = "{An Estimated DSGE Model of the Indian Economy}",
    booktitle = "{The Oxford Handbook of the Indian Economy}",
publisher = {Oxford University Press: New York},
    year = {2012},
    month = {03},
    doi = {10.1093/oxfordhb/9780199734580.013.0029},
    url = {https://doi.org/10.1093/oxfordhb/9780199734580.013.0029},
    eprint = {https://academic.oup.com/book/0/chapter/212348541/chapter-ag-pdf/44594097/book\_28127\_section\_212348541.ag.pdf},
note={(Eds. Chetan Ghate)}    
}

@article{srivastava2019emerging,
  title={Emerging dynamics of labour market inequality in India: Migration, informality, segmentation and social discrimination},
  author={Srivastava, Ravi},
  journal={The Indian Journal of Labour Economics},
  volume={62},
   number={2},
  pages={147--171},
  year={2019},
  publisher={Springer}
}

@article{das2023impact,
  title={Impact of \uppercase{COVID-19} shock on a segmented labour market: Analysis using a unique panel dataset},
  author={Das, Satadru and Ghosh, Saurabh and Mazumder, Debojyoti and Tushavera, Jitendra},
journal={MPRA Working Paper},
  year={2023}
}

@book{castillo2010monetary,
  title={Monetary policy in the presence of informal labour markets},
  author={Castillo, Paul and Montoro, Carlos and others},
  volume={9},
  year={2010},
  publisher={Banco Central de Reserva del Per{\'u}}
}

@article{lyu2023uk,
  title={UK monetary policy in an estimated DSGE model with financial frictions},
  author={Lyu, Juyi and Le, Vo Phuong Mai and Meenagh, David and Minford, Patrick},
  journal={Journal of International Money and Finance},
  volume={130},
  pages={102750},
  year={2023},
  publisher={Elsevier}
}

@techreport{bernstein2020covid,
  title={COVID-19: A View from the Labor Market},
  author={Bernstein, Joshua and Richter, Alexander W. and Throckmorton, Nathaniel A.},
  year={2020},
  type={Working Paper},
  number={2010},
  institution={Federal Reserve Bank of Dallas},
  url={https://dallasfed.org}
}

@article{petrongolo2001looking,
  author  = {Petrongolo, Barbara and Pissarides, Christopher A.},
  title   = {Looking into the Black Box: A Survey of the Matching Function},
  journal = {Journal of Economic Literature},
  year    = {2001},
  volume  = {39},
  number  = {2},
  pages   = {390--431}
}

@techreport{clements2010evaluating,
  author      = {Clements, Benedict and Gupta, Sanjeev and
                 Karpowicz, Izabela and Tareq, Shamsuddin},
  title       = {Evaluating Government Employment and Compensation},
  institution = {International Monetary Fund},
  type        = {Fiscal Affairs Department Technical Notes and Manuals},
  number      = {TNM/10/15},
  year        = {2010},
  address     = {Washington, DC},
  url         = {https://www.imf.org/external/pubs/ft/tnm/2010/tnm1015.pdf}
}

@book{hofmann2024targeted,
  title={Targeted Taylor rules: some evidence and theory},
  author={Hofmann, Boris and Manea, Cristina and Mojon, Benoit},
  year={2024},
  publisher={Bank for International Settlements, Monetary and Economic Department}
}

@article{denhaan2000job,
  author  = {den Haan, Wouter J. and Ramey, Garey and Watson, Joel},
  title   = {Job Destruction and the Propagation of Shocks},
  journal = {American Economic Review},
  year    = {2000},
  volume  = {90},
  number  = {3},
  pages   = {482--498}
}

@book{saxegaard2010estimated,
  title={An estimated model with macrofinancial linkages for India},
  author={Saxegaard, Magnus and Anand, Rahul and Peiris, Shanaka J},
  year={2010},
  publisher={International Monetary Fund}
}

@article{gutierrez2019transitions,
  title={Transitions between informal and formal employment: results from a worker survey in Bangladesh},
  author={Gutierrez, Italo A and Kumar, Krishna B and Mahmud, Minhaj and Munshi, Farzana and Nataraj, Shanthi},
  journal={IZA Journal of Development and Migration},
  volume={9},
  number={1},
  pages={1--27},
  year={2019},
  publisher={Springer}
}

@article{lakdawala2025measuring,
  title     = {Measuring Monetary Policy Shocks in Emerging Economies: Evidence from India},
  author    = {Lakdawala, Aeimit and Sengupta, Rajeswari},
  journal   = {Journal of Money, Credit and Banking},
  year      = {2025},
  volume    = {57},
  number    = {2-3},
  pages     = {407--437},
  doi       = {10.1111/jmcb.13144}
}

@article{kuttner2001monetary,
  title={Monetary policy surprises and interest rates: Evidence from the Fed funds futures market},
  author={Kuttner, Kenneth N},
  journal={Journal of Monetary Economics},
  volume={47},
  number={3},
  pages={523--544},
  year={2001},
  publisher={Elsevier}
}

@article{esteban2021labor,
  title={Labor market policies in a dual economy},
  author={Esteban-Pretel, Julen and Kitao, Sagiri},
  journal={Labour Economics},
  volume={68},
  pages={101956},
  year={2021},
  publisher={Elsevier}
}

@article{morrison2025does,
  title={Does Monetary Policy Work Through the Labor Market?},
  author={Morrison, Wendy},
  journal={Journal of Political Economy Macroeconomics},
  volume={3},
  number={3},
  pages={418--455},
  year={2025},
  publisher={The University of Chicago Press Chicago, IL}
}

@article{kaplan2018monetary,
  title={Monetary policy according to HANK},
  author={Kaplan, Greg and Moll, Benjamin and Violante, Giovanni L},
  journal={American Economic Review},
  volume={108},
  number={3},
  pages={697--743},
  year={2018},
  publisher={American Economic Association 2014 Broadway, Suite 305, Nashville, TN 37203}
}

@techreport{auclert2020micro,
  title={Micro Jumps, Macro Humps: Monetary Policy and Business Cycles in an Estimated {HANK} Model},
  author={Auclert, Adrien and Rognlie, Matthew and Straub, Ludwig},
  year={2020},
  type={Working Paper},
  number={26647},
  institution={National Bureau of Economic Research},
  doi={10.3386/w26647}
}

@article{bahl2025redistributive,
  author    = {Bahl, Ojasvita and Ghate, Chetan and Mallick, Debdulal},
  title     = {Redistributive Policy Shocks and Monetary Policy with Heterogeneous Agents},
  journal   = {Journal of Money, Credit and Banking},
  year      = {2025},
  volume    = {doi:10.1111/jmcb.70025},
  number    = {},
  pages     = {},
  doi       = {10.1111/jmcb.70025},
  publisher = {Wiley-Blackwell}
}

@article{dixcarneiro2026trade,
  title   = {Trade and Domestic Distortions: The Case of Informality},
  author  = {Dix-Carneiro, Rafael and Goldberg, Pinelopi Koujianou and Meghir, Costas and Ulyssea, Gabriel},
  journal = {Econometrica},
  volume  = {94},
  number  = {2},
  pages   = {573--618},
  year    = {2026},
  month   = {March},
  publisher = {Wiley Periodicals LLC}
}

@unpublished{martinezcenteno2024monetary,
  title        = {Monetary Policy Transmission in Economies with Informal Labor Markets},
  author       = {Martinez-Centeno, Isaac Z.},
  note         = {Mimeo, London School of Economics and Political Science},
  year         = {2024},
  month        = {October},
  day          = {17}
}

@article{batini2011monetary,
  title={Monetary and fiscal policy in the presence of informal labour markets},
  author={Batini, Nicoletta and Levine, Paul and Lotti, Emanuela and Yang, Bo},
  journal={University of Surrey},
  volume={42},
  year={2011}
}

@article{castillo2012inflation,
  title={Inflation dynamics in the presence of informal labour markets},
  author={Castillo, Paul and Montoro, Carlos},
  year={2012}
}

@misc{plfs,
  author      = {{Ministry of Statistics and Programme Implementation (MOSPI)}},
  shortauthor = {{PLFS}},
  year        = {2017--2025},
  title       = {Periodic Labour Force Survey (PLFS)},
  publisher   = {Government of India},
  url         = {https://microdata.gov.in/NADA/index.php/catalog/PLFS/?page=1&sort_order=desc&ps=15&repo=PLFS},
  options     = {url=true}
}

@misc{plfs25,
  author      = {{Ministry of Statistics and Programme Implementation (MOSPI)}},
  shortauthor = {{PLFS}},
  year        = {2025},
  title       = {Periodic Labour Force Survey (PLFS)},
  publisher   = {Government of India},
  url         = {https://microdata.gov.in/NADA/index.php/catalog/292},
  options     = {url=true}
}

@misc{nss,
  author      = {{National Sample Survey Office (NSSO)}},
  shortauthor = {{NSS}},
  year        = {1983--2012},
  title       = {Employment and Unemployment Surveys},
  publisher   = {Government of India},
  url         = {https://www.mospi.gov.in/national-sample-survey-office},
  options     = {url=true}
}

@misc{klems,
  author      = {{Reserve Bank of India and India KLEMS Project}},
  shortauthor = {{India KLEMS}},
  year        = {2023},
  title       = {India KLEMS Database},
  publisher   = {Reserve Bank of India},
  url         = {https://rbi.org.in/Scripts/KLEMS.aspx},
  options     = {url=true}
}

@misc{cphs,
  author      = {{Centre for Monitoring Indian Economy (CMIE)}},
  shortauthor = {{CPHS}},
  year        = {2014--2023},
  title       = {Consumer Pyramids Household Survey (CPHS)},
  publisher   = {CMIE},
  url         = {https://consumerpyramidsdx.cmie.com//},
  options     = {url=true}
}

@article{wasmerweil2004,
  author  = {Wasmer, Etienne and Weil, Philippe},
  title   = {The Macroeconomics of Labor and Credit Market Imperfections},
  journal = {American Economic Review},
  year    = {2004},
  volume  = {94},
  number  = {4},
  pages   = {944--963},
  doi     = {10.1257/0002828042002525}
}

@article{petroskynadeauwasmer2013,
  author  = {Petrosky-Nadeau, Nicolas and Wasmer, Etienne},
  title   = {The Cyclical Volatility of Labor Markets under Frictional Financial Markets},
  journal = {American Economic Journal: Macroeconomics},
  year    = {2013},
  volume  = {5},
  number  = {1},
  pages   = {193--221},
  doi     = {10.1257/mac.5.1.193}
}

@article{cahucmarquewasmer2008,
  author  = {Cahuc, Pierre and Marque, Fran{\c{c}}ois and Wasmer, Etienne},
  title   = {A Theory of Wages and Labor Demand with Intra-Firm Bargaining and Matching Frictions},
  journal = {International Economic Review},
  year    = {2008},
  volume  = {49},
  number  = {3},
  pages   = {943--972},
  doi     = {10.1111/j.1468-2354.2008.00502.x}
}

@techreport{das2025monetary,
  title       = {Monetary Policy and Informal Labor Markets},
  author      = {Das, Satadru and Ghate, Chetan and
                 Halder, Subhadeep and Mazumder, Debojyoti and
                 Sengupta, Sreerupa and Singh, Satyarth},
  institution = {Centre for Applied Macroeconomic Analysis,
                 Australian National University},
  type        = {CAMA Working Paper},
  number      = {47/2025},
  year        = {2025},
  month       = aug,
  url         = {https://crawford.anu.edu.au/cama/content-centre/research/monetary-policy-and-informal-labor-markets},
  note        = {Updated December 2026}
}
\end{onehalfspacing}



\pagebreak
\appendix

\begin{center}
\vspace{-1.8cm}{\LARGE \textbf{Monetary Policy and Informal Labor Markets}}\medskip \\
	\Large \textbf{Online Appendix} \bigskip 

    \counterwithin{figure}{section}
\end{center}

\pagebreak
\appendix
  \renewcommand{\thepage}{A-\arabic{page}} 
\renewcommand{\thefigure}{A\arabic{figure}} 
\renewcommand{\thetable}{A\arabic{table}} 
\renewcommand{\theequation}{A\arabic{equation}} 
\setcounter{page}{1} 
\setcounter{figure}{0} 
\setcounter{table}{0}  
\setcounter{equation}{0} 

\section{Appendix: Data Sources } \label{Apnd_dataset}


\textbf{Gross Domestic Product}: This study uses annual GDP data at constant prices for the total economy. The data is obtained from various rounds of NAS, which are then spliced to convert the series to 2011-12 base prices. For tracking economic output (GDP) for the total economy on a monthly basis, a coincident economic indicator (CEII-9) representing all major sectors of the economy is used in the study.\footnote{CEII 9 provides an estimate of monthly GDP growth and is based on 9 high-frequency indicators. The high-frequency indicators incorporate domestic economic activity, trade, and services indicators. These indicators display high correlation with GDP and track GDP turning points well. The high-frequency indicators used to construct the monthly coincident economic indicator include IIP core, IIP consumer goods, auto sales, exports, non-oil and non-goods imports, foreign tourist arrivals, rail freight, air cargo, and government revenue receipts.  The method for constructing CEII-9 is adopted from  \citet{bhadury2021constructing}, and the high-frequency indicators are obtained from the CEIC database.}\\

\textbf{Gross Value Added}: This study also uses annual GVA data for the total economy and the modern sector. The National Accounts Statistics (NAS) published by NSO is the basic source of data for the annual GVA series. The total economy GVA includes value added for all sectors of the economy, namely agriculture, mining, manufacturing, construction, and services. The modern sector GVA data corresponds to the gross value added of manufacturing and the service sector. The constant GVA series with base 2011-12 is used in the analysis. \\

\textbf{Employment Data}: We use \citet{plfs} and \citet{nss} Employment Unemployment survey rounds.  For the annual employment series, the study uses data from the Employment Unemployment Survey rounds of the \citet{nss} 38th round (1983) to the 68th round (2011-12) and the Periodic Labor Force Survey rounds (2017-18, 2018-19, 2019-20).  The annual series of employment is constructed for the period 1980-81 to 2019-20 using the following steps: \\

Step 1: Worker participation rates (WPR) based on usual principal and subsidiary status are obtained from seven benchmark \citet{nss} rounds- 38th (1983-84), 43rd (1987-88), 50th (1993-94), 55th (1999-2000), 61st (2007-08), 66th (2009-10), and 68th (2011-12) rounds and three \citet{plfs} rounds (2017-18, 2018-19, 2019-20).  \\

Step 2: The WPRs are applied to the census population to derive the total number of persons employed for benchmark years. The data for the non-benchmark years are interpolated to create the time series of employment for 1980-81 to 2019-20. \\

Step 3: The total number of persons employed is further distributed to formal and informal workers. Formal workers include regular salaried workers, and informal workers include casual and self-employed workers. Following \citet{plfs} classifications, regular workers are defined as workers who are working in other farm or non-farm enterprises as regular wage employees and correspond to \citet{plfs} activity status code 31. Casual workers are defined as workers who are engaged as casual wage laborers in public work and in other types of work and get a wage payment according to terms of daily or periodic work contracts (activity status codes 41 and 51). The self-employed workers are defined as workers who are engaged in household enterprise as own account workers, employers, and helpers (activity status codes 11, 12, and 21). \\

\textbf{CMIE and Naukri Job Index Database}: 
CMIE stands for the Center for Monitoring the Indian Economy. For quarterly and monthly employment series, data is obtained from the Consumer Pyramid Household Survey ( \citet{cphs}) of the CMIE database. The \citet{cphs} is conducted in three waves every year, with a single wave done every four months. The survey households are given a recall period of four months, which helps to derive the monthly estimates. \citet{cphs} reports employing workers in four categories: business, salaried employees, small traders, daily wage laborers, and farmers. While wage employment is classified as casual, self-employment is a sum of different types of business enterprise owners in the informal sector. We sum the daily wage laborers, small traders, and business owners to get the total "self and casual employment", which will be a proxy for the informal sector employment, while salaried workers are considered as formal employment. However, the \citet{cphs} dataset is only available from 2016 onward. This leaves a limited number of observations for the period we analyze and makes robust inference difficult. Additional information on employment is also collected from the Naukri JobSpeak Index. \\
 
The data sources for the CMIE data and the Naukri JobSpeak Index are given as follows. The CMIE employment series captures the estimated value of the total number of workers employed under various categories of employment, such as salaried employees, small traders, wage laborers, farmers, and business. The frequency of the data used in the study is March 2016 to December 2022 (Quarterly) and January 2016 to February 2023 (Monthly). \\

The Naukri JobSpeak, published by Info Edge (India) Ltd., is a monthly Index representing the state of the Indian job market and hiring activity based on new job listings and job-related searches by recruiters on the resume database on Naukri.com. The JobSpeak Index captures hiring activity across multiple dimensions, including industries, cities, functional areas, and experience bands. The index is a reliable indicator of white-collar hiring in India.  It is aggregated based on the hiring activity of over 100,000 clients with over 70 Lakh new job mandates yearly. The report does not cover gig employment, hyperlocal hiring, or campus placement. The frequency of the data used is from July 2008 to December 2022. \\

\textbf{Indicator of Labor Market Tightness}: The indicator of labor market tightness is constructed using two indicators: the Naukri JobSpeak Index and the formal sector composite purchasing manager's index (PMI) of employment. The Naukri JobSpeak Index is a measure of the number of vacancies advertised on the online employment platform Naukri.com. The index has been log-transformed and de-trended using a CF filter to obtain a cyclical component. The PMI employment measures the dynamics of hiring in formal sector firms. This variable, too, is log-transformed and filtered in the same way. Finally, the formal sector tightness index is obtained as the first principal component of the two variables. The index is positively correlated with both the JobSpeak Index and PMI employment, and therefore, an increase in the index implies tightening of labor market conditions and vice versa. The \citet{cphs} data on total employment is obtained at a monthly frequency from the CMIE website. CMIE reports estimates of total employment in non-farm casual and self-employed categories. This matches our definition of the informal sector. However, the CMIE employment data start from January 2016, which reduces the number of observations to 48, and the period includes only one complete policy cycle. When local linear projection is applied to this limited period dataset, the IRFs are volatile and mostly statistically insignificant due to limited observations. To overcome this issue, we use the household-level dataset published by CMIE to augment the number of observations. The CMIE also publishes a household-level dataset where they categorize each household as casual or self-employed based on the job status of the primary earner. This dataset is available at a monthly frequency from January 2014. The number of households in each category of employment is highly correlated with the number of individual workers in each category, with a coefficient of 0.9. We use this correlation to extrapolate individual-level employment data from 2014 to 2016. This increases the number of observations substantially and helps make the estimates more robust. The employment data is also log-transformed and filtered using a Christiano-Fitzgerald filter to obtain cycles.\\

\textbf{Price Indicator}: As an indicator of price, the Consumer Price Index (CPI) data for 2012-2019 is obtained from the Ministry of Statistics and Program Implementation (MoSPI), Government of India. We use CPI core as a measure of price, which is obtained by taking out the food and fuel component from the CPI basket .\\

\textbf{Monetary policy Indicator }:
The policy Repo rate is used as the primary monetary policy indicator, and the data is obtained from the Reserve Bank of India (RBI). To construct monetary policy surprises, we take the one-day change in one-month overnight indexed swap (OIS) rates on the day of the policy announcement from the day before. The OIS tracks the daily Mumbai Interbank Overnight Rate (MIBOR), which is the rate at which banks borrow from each other at the overnight loan market. The data for the OIS is obtained from Bloomberg.  

\newpage

\newpage

\section{Additional Stylized Facts: Total GVA}
\label{app:total_gva}

For completeness, we also report the business-cycle moments
and employment dynamics using total GVA.
Table~\ref{tab:gvaemp} summarizes the cyclical properties of
regular, casual, and self-employment, while
Figure~\ref{fig:gva_emp} plots their cyclical components
against total GVA.


\begin{table}[htbp!]
\centering

\begin{tabular}{@{}llllll@{}}
\toprule

\multicolumn{1}{|l|}{}
&
\multicolumn{1}{l|}{$\sigma_x$}
&
\multicolumn{1}{l|}{
$\dfrac{\sigma_x}{\sigma_{GVA}}$}
&
\multicolumn{1}{l|}{$\rho_{x,GVA}$}
&
\multicolumn{1}{l|}{$Cov(x,GVA)$}
&
\multicolumn{1}{l|}{$\rho_{x_{t,t-1}}$}
\\
\midrule

\multicolumn{1}{|l|}{\textbf{Real GVA}}
&
\multicolumn{1}{l|}{0.13}
&
\multicolumn{1}{l|}{1}
&
\multicolumn{1}{l|}{1}
&
\multicolumn{1}{l|}{0.02}
&
\multicolumn{1}{l|}{0.71}
\\
\midrule

\multicolumn{1}{|l|}{
\textbf{\begin{tabular}[c]{@{}l@{}}
Regular\\Employment
\end{tabular}}}
&
\multicolumn{1}{l|}{0.03}
&
\multicolumn{1}{l|}{0.22}
&
\multicolumn{1}{l|}{0.77}
&
\multicolumn{1}{l|}{0.002}
&
\multicolumn{1}{l|}{0.57}
\\
\midrule

\multicolumn{1}{|l|}{
\textbf{\begin{tabular}[c]{@{}l@{}}
Casual\\Employment
\end{tabular}}}
&
\multicolumn{1}{l|}{0.02}
&
\multicolumn{1}{l|}{0.13}
&
\multicolumn{1}{l|}{-0.79}
&
\multicolumn{1}{l|}{-0.002}
&
\multicolumn{1}{l|}{0.57}
\\
\midrule

\multicolumn{1}{|l|}{
\textbf{\begin{tabular}[c]{@{}l@{}}
Self\\Employment
\end{tabular}}}
&
\multicolumn{1}{l|}{0.01}
&
\multicolumn{1}{l|}{0.09}
&
\multicolumn{1}{l|}{-0.21*}
&
\multicolumn{1}{l|}{-0.0003}
&
\multicolumn{1}{l|}{-0.02*}
\\
\midrule

&
\multicolumn{5}{l}{
\footnotesize * indicates insignificance
}
\\
\bottomrule

\end{tabular}

\caption{Total GVA and Employment Cycles}

\caption*{
\footnotesize
Sources: \citet{klems}, \citet{nss},
\citet{plfs} dataset, and Authors' calculations.
}

\label{tab:gvaemp}

\end{table}


In Table~\ref{tab:gvaemp}, $\sigma_x$ represents the
standard deviation of a variable $x$;
$\frac{\sigma_x}{\sigma_{GVA}}$ represents the
relative volatility of variable $x$ with respect to GVA;
$\rho_{x,GVA}$ measures the correlation between
$x$ and GVA;
$Cov(x,GVA)$ denotes the covariance between a
variable and total GVA; and
$\rho_{x_{t,t-1}}$ denotes the first-order
autocorrelation.We see that regular employment is strongly correlated
with total GVA (correlation = 0.77) in the Indian economy.
The covariance of regular employment and total GVA is
$0.002$, suggesting that it is pro-cyclical.
Casual labor, in contrast, is counter-cyclical,
with a covariance of -0.002, suggesting that
downturns in the Indian business cycle are associated
with an increase in casual employment, and
\textit{vice versa}, historically.\\

We observe that all forms of employment are less
volatile than total output. However, the relative
volatility of regular employment is higher than
the relative volatility of casual and self-employment.
Self-employment shows a statistically non-significant
a-cyclical relationship with output.\\


\begin{figure}[htbp!]
    \centering

    \includegraphics[scale=0.69]
    {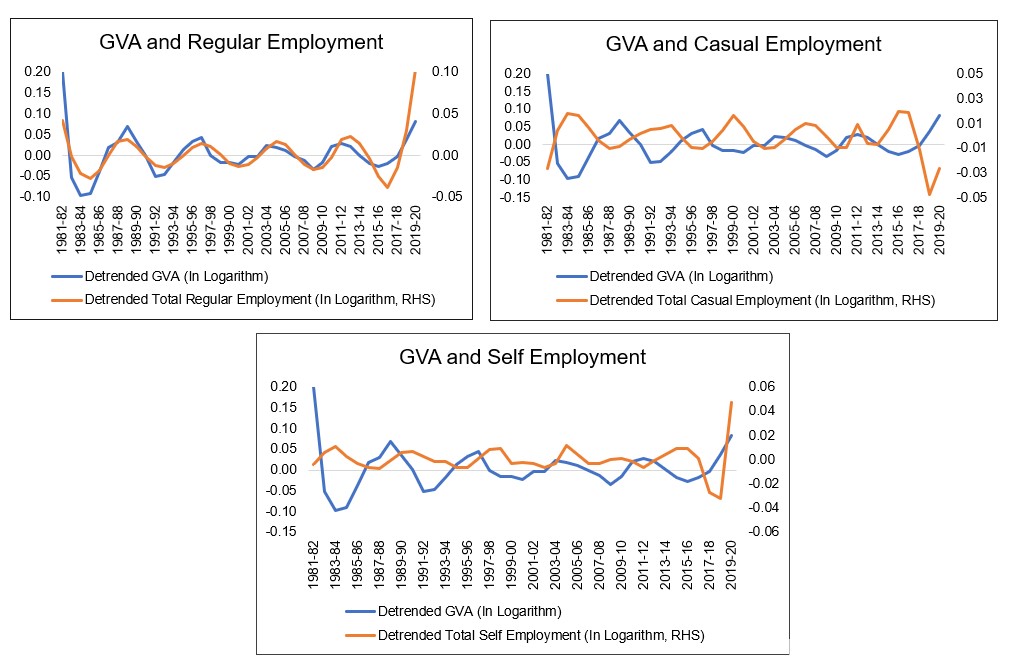}

    \caption{
    Total GVA and Employment Dynamics: 1980--2020
    }

    \label{fig:gva_emp}

    \footnotesize
    Sources: \citet{klems}, \citet{nss},
    \citet{plfs} dataset; and Authors' calculations.

\end{figure}


Figure~\ref{fig:gva_emp} plots the cyclical component
of regular employment (formal), casual employment
(informal), and self-employment (informal) against
total output (measured using GVA).\\

Table~\ref{tab:gvaemp} and Figure~\ref{fig:gva_emp}
show that during a business cycle upturn, an increase
in output increases the demand for regular employment,
whereas during an economic downturn, due to fewer
employment opportunities and the relatively higher
wages of formal workers, regular employment decreases. Casual employment and GVA cycles are counter-cyclical. During a business cycle downturn, there is an increase
in the employment of casual workers as firms switch
demand from workers in regular employment to casual
employment. During a business cycle upturn, due to increased demand, firms tend to hire more regular workers with higher
skills, and hence the demand for casual workers decreases, and the demand for regular workers increases.

\newpage

\section{Appendix: Transition Probability } \label{Apnd_figures}
\begin{figure}[htbp!]
    \centering
    \includegraphics[width=0.8\linewidth]{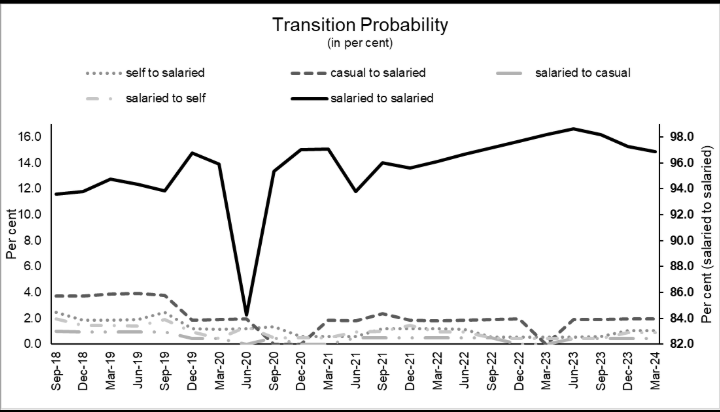}
    \caption{Transition probability of different employment types}
    \label{fig:transition}
    \footnotesize Source: \citet{plfs} Quarterly Bulletins (Urban Panel), Author's Calculations.
\end{figure}

\pagebreak

\section{Technical Appendix} \label{Apnd_theory}
\subsection{Household optimization}


Households maximize inter-temporal utility (\ref{eq:utility}) subject to equations (\ref{eq:hbc}), (\ref{eq:capital_dyn}), (\ref{eq:lab_dyn_for}) and (\ref{eq:lab_dyn_infor}) with respect to \{$C_t, b_t,K_{t+1},L_{p,t},L_{g,t},L_{c,t}, L_{s,t}$\}. $I_t$ is replaced using equation (\ref{eq:capital_dyn}) into equation (\ref{eq:hbc}). For the household budget constraint equation (\ref{eq:hbc}), the relevant Lagrange multiplier is $\zeta_{C,t}$. The Lagrange multipliers for labor dynamics constraints, that is, equation (\ref{eq:lab_dyn_for}) and equation (\ref{eq:lab_dyn_infor}), are $\zeta_{F,t}$ and $\zeta_{I,t}$, respectively.
The relevant Lagrange function is
{\color{black}
\begin{equation}
\begin{split}
\mathcal{L}_C
&=\mathbb{E}_0\sum_{t=0}^\infty \beta^t \Big[
\ln C_t + \chi \ln g_t \\
&\quad + \zeta_{C,t} \Big(
\phi(1-\tau)(w_{p,t}L_{p,t}+w_{g,t}L_{g,t})
+ (1-\phi)(w_{c,t}L_{c,t}+w_{s,t}L_{s,t}) \\
&\qquad + R_{t-1}\frac{b_{t-1}}{P_t} + \phi r_t K_t
+ \phi \Pi_{F,t} + (1-\phi)\Pi_{I,t}
- C_t - \phi(K_{t+1}-(1-\delta)K_t) - \frac{B_t}{P_t}
\Big) \\
&\quad + \phi\, \zeta_{F,t} \Big(
(1-\lambda_p)L_{p,t-1} + (1-\lambda_g)L_{g,t-1} \\
&\qquad + (1-(1-\lambda_p)L_{p,t-1}-(1-\lambda_g)L_{g,t-1})f_F(\theta_{F,t})
- L_{p,t} - L_{g,t}
\Big) \\
&\quad + (1-\phi)\, \zeta_{I,t} \Big(
(1-\lambda_c)L_{c,t-1}
+ (1-(1-\lambda_c)L_{c,t-1}-L_{s,t})f_I(\theta_{I,t})
- L_{c,t}
\Big)
\Big]
\end{split}
\label{eq:Lag_hhs}
\end{equation}
}

\noindent The  first-order conditions are given by: 
\\
\\
For $\{C_t\}$: $\zeta_{C,t}=\frac{1}{C_t}$.
\\
\\
For $\{b_{t}\}$ using the FOC for $\{C_t\}$: $R_t=\frac{1}{\beta}\mathbb{E}_t\left[\frac{C_{t+1}}{C_{t}}\frac{P_{t+1}}{P_t}\right]$.  (Euler equation)
\\
\\
For \{$K_{t+1}$\}: $\beta\mathbb{E}_t\left[\frac{\zeta_{C,t+1}}{\zeta_{C,t}}(r_{t+1}+1-\delta)\right]=1 $
\\
\\
For $\{L_{p,t}\}$: $\zeta_{F,t}=(1-\tau)w_{p,t}\zeta_{C,t}+\beta\mathbb{E}_t \left[(1-\lambda_p)\zeta_{F,t+1}(1-f_F(\theta_{F,t+1}))\right]$
\\
\\
For $\{L_{g,t}\}$: $\zeta_{F,t}=(1-\tau)w_{g,t}\zeta_{C,t}+\beta\mathbb{E}_t \left[(1-\lambda_g)\zeta_{F,t+1}(1-f_F(\theta_{F,t+1}))\right]$
\\
\\
For $\{L_{c,t}\}$: $\zeta_{I,t}=w_{c,t}\zeta_{C,t}+\beta\mathbb{E}_t \left[(1-\lambda_c)\zeta_{I,t+1}(1-f_I(\theta_{I,t+1}))\right]$
\\
\\
For $\{L_{s,t}\}$: $\zeta_{I,t}=\frac{w_{s,t}}{f_I(\theta_{I,t})}\zeta_{C,t}$
\\
\\

\subsection{Intermediate Goods}

The intermediate goods sector is monopolistically competitive. Therefore, these firms have price-setting power. However, firms are subject to quadratic Rotemberg price adjustment costs ($\psi_{j'}$). Additionally, firms face vacancy posting costs ($\chi_{j'}\bar{z_{j'}z_{j'}}$) for hiring a worker from a frictional labor market. After posting vacancies, firms obey the labor dynamics. The labor dynamics that the formal sector firms face are given by 
\begin{equation}
L_{p,t}(i)=(1-\lambda_p)L_{p,t-1}(i)+q_F(\theta_{F,t})V_{p,t}(i).
    \label{eq:lab_dynamics_formal_firm_app}
\end{equation}
The informal sector firms face the following labor dynamics to hire a casual worker:
\begin{equation}
L_{c,t}(j)=(1-\lambda_c)L_{c,t-1}(j)+q_I(\theta_{I,t})V_{c,t}(j).
    \label{eq:lab_dynamics_informal_firm}
\end{equation}

\noindent The formal firm $i$ maximizes $\Lambda_{F,t}(i)$ (given in Equation \ref{eq:profit_formal}) with respect to $\{P_{F,t}(i), L_{p,t}(i), K_t(i),V_{p,t}(i)\}$ subject to equations (\ref{eq:formal_prod_fn}), (\ref{eq:demand_eqs_formal}) and (\ref{eq:lab_dynamics_formal_firm}). One can equate equations (\ref{eq:formal_prod_fn}) and (\ref{eq:demand_eqs_formal}) by $Y_{F,t}$. So, the firm optimizes subject to two constraints: demand equals supply and labor dynamics. The Lagrange multipliers are denoted as $\mu_{F,t}(i)$ and $\mu_{p,t}(i)$ for the demand-equals-supply constraint and for labor dynamics, respectively. \\

\noindent The Lagrange equation for the formal sector after replacing 
$Y_{F,t}(i)=\frac{P_t}{P_{F,t}}\left(\frac{P_{F,t}(i)}{P_{F,t}}\right)^{-\epsilon}\gamma Y_t$ from equation (\ref{eq:demand_eqs_formal}) is 
{\color{black}
\begin{equation}
\begin{split}
\mathcal{L}_F(i)=\mathbb{E}_0\sum_{t=0}^\infty \beta^t\Bigg\{&\zeta_{C,t}\Bigg[
\frac{P_{F,t}(i)}{P_t}\left(\frac{P_t}{P_{F,t}}\left(\frac{P_{F,t}(i)}{P_{F,t}}\right)^{-\epsilon}\gamma Y_t\right)-w_{p,t}L_{p,t}(i)-r_tK_t(i)
-\chi_F\bar z_F z_{F,t}V_{p,t}(i)\\
&\qquad\qquad-\frac{\psi_F}{2}\left(\frac{P_{F,t}(i)}{P_{F,t-1}(i)}-1\right)^2\frac{1}{\zeta_{C,t}}\Bigg]\\
&+\zeta_{C,t}\mu_{F,t}(i)\left[\bar z_F z_{F,t}L_{p,t}(i)^{\alpha_F}K_t(i)^{1-\alpha_F}-\left(\frac{P_t}{P_{F,t}}\left(\frac{P_{F,t}(i)}{P_{F,t}}\right)^{-\epsilon}\gamma Y_t\right)\right]\\
&+\zeta_{C,t}\mu_{p,t}(i)\left[(1-\lambda_p)L_{p,t-1}(i)+q_F(\theta_{F,t})V_{p,t}(i)-L_{p,t}(i)\right]\Bigg\}.
\end{split}
\label{eq:Lag_for_firms}
\end{equation}
}

\noindent The informal firm $j$ maximizes $\Lambda_{I,t}(j)$ (given in Equation \ref{eq:profit_informal}) with respect to $\{P_{I,t}(j), L_{c,t}(j), L_{s,t}(j), V_{c,t}(j)\}$ subject to equations (\ref{eq:informal_prod_fn}) and (\ref{eq:demand_eqs_informal}). The Lagrange multipliers for demand-equals-supply and labor dynamics are denoted as $\mu_{I,t}$ and $\mu_{c,t}$, respectively.\\

The Lagrange equation for the informal sector after replacing $Y_{I,t}(j)=\frac{P_t}{P_{I,t}}\left(\frac{P_{I,t}(j)}{P_{I,t}}\right)^{-\epsilon}(1-\gamma) Y_t$ from Equation (\ref{eq:demand_eqs_informal})  is 

{\color{black}
\begin{equation}
\begin{split}
\mathcal{L}_I(j)=\mathbb{E}_0\sum_{t=0}^\infty \beta^t\Bigg\{&\zeta_{C,t}\Bigg[
\frac{P_{I,t}(j)}{P_t}\left(\frac{P_t}{P_{I,t}}\left(\frac{P_{I,t}(j)}{P_{I,t}}\right)^{-\epsilon}(1-\gamma) Y_t\right)-w_{c,t}L_{c,t}(j)-w_{s,t}L_{s,t}(j)
-\chi_I\bar z_I z_{I,t}V_{c,t}(j)\\
&\qquad\qquad-\frac{\psi_I}{2}\left(\frac{P_{I,t}(j)}{P_{I,t-1}(j)}-1\right)^2\frac{1}{\zeta_{C,t}}\Bigg]\\
&+\zeta_{C,t}\mu_{I,t}(j)\left[\bar z_I z_{I,t}L_{c,t}(j)^{\alpha_I}L_{s,t}(j)^{1-\alpha_I}-\left(\frac{P_t}{P_{I,t}}\left(\frac{P_{I,t}(j)}{P_{I,t}}\right)^{-\epsilon}(1-\gamma) Y_t\right)\right]\\
&+\zeta_{C,t}\mu_{c,t}(j)\left[(1-\lambda_c)L_{c,t-1}(j)+q_I(\theta_{I,t})V_{c,t}(j)-L_{c,t}(j)\right]\Bigg\}.
\end{split}
\label{eq:Lag_infor_firms}
\end{equation}
}


\subsubsection{FOCs from the formal firms' optimization} \label{appendix_formal_firm}

$\{L_{F,t}(i)\}$: $\mu_{F,t}(i)\left[\alpha_F\bar{z}_F z_{F,t} \left(\frac{K_t(i)}{L_{F,t}(i)}\right)^{1-\alpha_F}\right]=w_{p,t}+\mu_{p,t}-\beta (1-\lambda_p) \mathbb{E}_t\left[\frac{C_t}{C_{t+1}}\mu_{p,t+1}\right]$
\\
\\
$\{K_{t}(i)\}$: $\mu_{F,t}(i)\left[(1-\alpha_F)\bar{z}_F\left(\frac{L_{F,t}(i)}{K_t(i)}\right)^{\alpha_F}\right]=\frac{r_t}{z_{F,t}}$
\\
\\
$\{V_{p,t}(i)\}$: $\mu_{p,t}(i)q_{F}(\theta_{F,t})=\chi_F\bar{z}_F z_{F,t}$
\\
\\
$\{P_{F,t}(i)\}$:
\begin{equation*}
\begin{split}
        \frac{P_{F,t}(i)}{P_t}= \mu_{F,t}(i)\frac{\epsilon}{\epsilon-1}+\frac{1}{\gamma} &\frac{\psi_F}{\epsilon-1}\frac{C_t}{Y_t}\frac{P_{F,t}}{P_t}\left(\frac{P_{F,t}(i)}{P_{F,t}}\right)^\epsilon  \\ &\left[\beta\mathbb{E}_t\left[\left(\frac{P_{F,t+1}(i)}{P_{F,t}(i)}-1\right)\left(\frac{P_{F,t+1}(i)}{P_{F,t}(i)}\right)\right]-\left(\frac{P_{F,t}(i)}{P_{F,t-1}(i)}-1\right)\left(\frac{P_{F,t}(i)}{P_{F,t-1}(i)}\right)\right].
\end{split}
\end{equation*}
As the price of formal sector intermediate goods is set as the numeraire, the FOC for $\{P_{F,t}(i)\}$ is used to determine the terms of trade between formal and informal intermediate goods.

\subsubsection{FOCs from the informal firms' optimization}\label{appendix_informal_firm}

{\color{black}$\{L_{c,t}(j)\}$: $\mu_{I,t}(j)\left[\alpha_I\bar{z}_I z_{I,t} \left(\frac{L_{s,t}(j)}{L_{c,t}(j)}\right)^{1-\alpha_I}\right]=w_{c,t}+\mu_{c,t}-(1-\lambda_c)\beta \mathbb{E}_t\left[\frac{C_t}{C_{t+1}}\mu_{c,t+1}\right]$}
\\
\\
{\color{black}$\{L_{s,t}(j)\}$: $\mu_{I,t}(j)\left[(1-\alpha_I)\bar{z}_I z_{I,t}\left(\frac{L_{c,t}(j)}{L_{s,t}(j)}\right)^{\alpha_I}\right]=w_{s,t}$}
\\
\\
$\{V_{c,t}(j)\}$: $\mu_{c,t}(j)q_{I}(\theta_{I,t})=\chi_I\bar{z}_I z_{I,t}$
\\
\\
$\{P_{I,t}(i)\}$:
\begin{equation*}
\begin{split}
        \frac{P_{I,t}(j)}{P_t}= \mu_{I,t}(j)\frac{\epsilon}{\epsilon-1}+\frac{1}{1-\gamma} \frac{\psi_I}{\epsilon-1}&\frac{C_t}{Y_t}\frac{P_{I,t}}{P_t}\left(\frac{P_{I,t}(j)}{P_{I,t}}\right)^\epsilon \\ &\left[\beta\mathbb{E}_t\left[\left(\frac{P_{I,t+1}}{P_{I,t}}-1\right)\left(\frac{P_{I,t+1}}{P_{I,t}}\right)\right]-\left(\frac{P_{I,t}}{P_{I,t-1}}-1\right)\left(\frac{P_{I,t}}{P_{I,t-1}}\right)\right].
\end{split}
\end{equation*}

{\color{black}
\subsubsection{Sectoral inflation equations and aggregation}
Since the intermediate firms are symmetric, it results into the following
$\frac{P_{F,t}(i)}{P_{F,t}}=\left(\frac{1}{\phi}\right)^{\frac{1}{1-\varepsilon}}$ and $\frac{P_{I,t}(i)}{P_{I,t}}=\left(\frac{1}{1-\phi}\right)^{\frac{1}{1-\varepsilon}}$. Using these two expressions, we use equation (\ref{eq:real_for_cost}) and equation (\ref{eq:real_infor_cost}) and rewrite the pricing equations of the formal and informal sectors as follows,
\begin{equation}
\begin{split}
    & \left[\left(\frac{P_{F,t}}{P_{F,t-1}}-1\right)\left(\frac{P_{F,t}}{P_{F,t-1}}\right)-\beta\mathbb{E}_t\left[\left(\frac{P_{F,t+1}}{P_{F,t}}-1\right)\left(\frac{P_{F,t+1}}{P_{F,t}}\right)\right]\right]\\ &=\left[\mu_{F,t}\frac{\epsilon}{\epsilon-1}-\left(\frac{1}{\phi}\right)^{\frac{1}{1-\varepsilon}} A\gamma^\gamma (1-\gamma)^{1-\gamma} {{TT}_t}^{-(1-\gamma)}\right]\frac{\varepsilon-1}{\psi_F}\frac{Y_t}{C_t}\frac{\gamma}{A\gamma^\gamma (1-\gamma)^{1-\gamma}}(TT_t)^{1-\gamma}\phi^{\frac{\varepsilon}{\varepsilon-1}}
    \end{split}
    \label{eq:for_pric_deriv}
\end{equation}
and,
\begin{equation}
\begin{split}
    & \left[\left(\frac{P_{I,t}}{P_{I,t-1}}-1\right)\left(\frac{P_{I,t}}{P_{I,t-1}}\right)-\beta\mathbb{E}_t\left[\left(\frac{P_{I,t+1}}{P_{I,t}}-1\right)\left(\frac{P_{I,t+1}}{P_{I,t}}\right)\right]\right]\\ &=\left[\mu_{I,t}\frac{\epsilon}{\epsilon-1}-\left(\frac{1}{1-\phi}\right)^{\frac{1}{1-\varepsilon}} A\gamma^\gamma (1-\gamma)^{1-\gamma} {{TT}_t}^{\gamma}\right]\frac{\varepsilon-1}{\psi_I}\frac{Y_t}{C_t}\frac{1-\gamma}{A\gamma^\gamma (1-\gamma)^{1-\gamma}}(TT_t)^{-\gamma}(1-\phi)^{\frac{\varepsilon}{\varepsilon-1}}
    \end{split}
    \label{eq:infor_pric_deriv}
\end{equation}

\noindent where, from the F.O.Cs of formal sector firms, $\mu_{F,t}=\frac{r_t}{z_{F,t}\left[(1-\alpha_F)\bar{z}_F\left(\frac{L_{F,t}}{K_t}\right)^{\alpha_F}\right]}$ and
from the F.O.Cs of informal sector firms,
$\mu_{I,t}=\frac{w_{s,t}}{\left[(1-\alpha_I)\bar{z}_I z_{I,t}\left(\frac{L_{c,t}}{L_{s,t}}\right)^{\alpha_I}\right]}$.

\noindent Define gross aggregate and sectoral inflation as
\begin{equation}
\Pi_t\equiv 1+\pi_t,\qquad
\Pi_{F,t}\equiv \frac{P_{F,t}}{P_{F,t-1}},\qquad
\Pi_{I,t}\equiv \frac{P_{I,t}}{P_{I,t-1}}.
\end{equation}
\noindent The final-good price index and the definition of the terms of trade imply
\begin{equation}
\Pi_{F,t}=\Pi_t\left(\frac{TT_t}{TT_{t-1}}\right)^{-(1-\gamma)},\qquad
\Pi_{I,t}=\Pi_t\left(\frac{TT_t}{TT_{t-1}}\right)^\gamma,
\label{eq:inf_tt}
\end{equation}
with
\begin{equation}
\frac{TT_t}{TT_{t-1}}=\frac{\Pi_{I,t}}{\Pi_{F,t}},\qquad
\Pi_t=\Pi_{F,t}^{\gamma}\Pi_{I,t}^{1-\gamma}.
\end{equation}
Let \(\mathcal G(\Pi)\equiv \Pi(\Pi-1)\). Using Equation \ref{eq:inf_tt} the formal-sector pricing condition (Equation \ref{eq:for_pric_deriv}) becomes
\begin{equation}
\begin{split}
\mathcal G(\Pi_{F,t})=&\;\beta\mathbf E_t\mathcal G(\Pi_{F,t+1})\\
&+\frac{\gamma}{\psi_F}\frac{Y_t}{C_t}\left[
\frac{\epsilon r_t TT_t^{1-\gamma}}{A\gamma^\gamma(1-\gamma)^{1-\gamma}(1-\alpha_F)\bar z_F z_{F,t}k_{f,t}^{-\alpha_F}}
\phi^{-\frac{\epsilon}{\epsilon-1}}-\frac{\epsilon-1}{\phi}
\right].\\
\text{or, } \mathcal G\left((1+\pi_t)\left(\frac{TT_t}{TT_{t-1}}\right)^{-(1-\gamma)}\right)=&\;\beta\mathbf E_t\mathcal G\left((1+\pi_{t+1})\left(\frac{TT_{t+1}}{TT_{t}}\right)^{-(1-\gamma)}\right)\\
&+\frac{\gamma}{\psi_F}\frac{Y_t}{C_t}\left[
\frac{\epsilon r_t TT_t^{1-\gamma}}{A\gamma^\gamma(1-\gamma)^{1-\gamma}(1-\alpha_F)\bar z_F z_{F,t}k_{f,t}^{-\alpha_F}}
\phi^{-\frac{\epsilon}{\epsilon-1}}-\frac{\epsilon-1}{\phi}\right].
\end{split}
\label{eq:NKPC_formal_app}
\end{equation}
The informal-sector pricing condition (Equation \ref{eq:infor_pric_deriv}) becomes
\begin{equation}
\begin{split}
\mathcal G(\Pi_{I,t})=&\;\beta\mathbf E_t\mathcal G(\Pi_{I,t+1})\\
&+\frac{1-\gamma}{\psi_I}\frac{Y_t}{C_t}\left[
\frac{\epsilon w_{s,t}}{A\gamma^\gamma(1-\gamma)^{1-\gamma}TT_t^\gamma(1-\alpha_I)\bar z_I z_{I,t}L_{I,t}^{-\alpha_I}}
(1-\phi)^{-\frac{\epsilon}{\epsilon-1}}-\frac{\epsilon-1}{1-\phi}
\right].\\ 
\text{or, } \mathcal G\left((1+\pi_t)\left(\frac{TT_t}{TT_{t-1}}\right)^\gamma\right)=&\;\beta\mathbf E_t\mathcal G\left((1+\pi_{t+1})\left(\frac{TT_{t+1}}{TT_{t}}\right)^\gamma\right)\\
&+\frac{1-\gamma}{\psi_I}\frac{Y_t}{C_t}\left[
\frac{\epsilon w_{s,t}}{A\gamma^\gamma(1-\gamma)^{1-\gamma}TT_t^\gamma(1-\alpha_I)\bar z_I z_{I,t}L_{I,t}^{-\alpha_I}}
(1-\phi)^{-\frac{\epsilon}{\epsilon-1}}-\frac{\epsilon-1}{1-\phi}
\right]
\end{split}
\label{eq:NKPC_informal_app}
\end{equation}
Multiplying equation \eqref{eq:NKPC_formal_app} by \(\gamma\), multiplying equation \eqref{eq:NKPC_informal_app} by \(1-\gamma\), and adding gives the combined NKPC reported in equation \eqref{eq:NKPC_aggregate_quant1} in the main text.
}

\subsection{Wages}
Formal private-sector firms and workers negotiate wages using the Nash bargaining rule. The rule is described in equation (\ref{eq:nash_barg_formal}). Using equation (\ref{eq:nash_barg_formal}) and the FOCs for $\{L_{F,t}\}$ in the household optimization and in the formal firms' optimization, equation (\ref{eq:nash_barg_formal}) can be reworked as follows
\begin{equation}
\begin{split}
    (1-\tau)w_{p,t}=\varphi_F (1-\tau)&\mu_{F,t}(i)\left[\alpha_F\bar{z}_F z_{F,t} \left(\frac{K_t(i)}{L_{F,t}(i)}\right)^{1-\alpha_F}\right]\\&+(1-\lambda_p)(1-\varphi_F)\beta\mathbb{E}_t\left[\frac{\zeta_{C,t+1}}{\zeta_{C,t}}\frac{\zeta_{F,t+1}}{\zeta_{C,t+1}}f_F(\theta_{F,t+1})\right].
\end{split}
\label{eq:Nash_formal_app}
\end{equation}
Similarly, the wage of the casual worker is determined using equation (\ref{eq:nash_barg_informal}) and the FOC for $\{L_{c,t}\}$ in the household's and in informal firms' optimization problems. That is,
\begin{equation}
\begin{split}
    w_{c,t}=\varphi_I\mu_{I,t}(j)&\left[\alpha_I\bar{z}_I z_{I,t} \left(\frac{L_{s,t}(j)}{L_{c,t}(j)}\right)^{1-\alpha_I}\right]\\&+(1-\lambda_c)(1-\varphi_I)\beta\mathbb{E}_t\left[\frac{\zeta_{C,t+1}}{\zeta_{C,t}}\frac{\zeta_{I,t+1}}{\zeta_{C,t+1}}f_I(\theta_{I,t+1})\right].
\end{split}
\label{eq:Nash_informal_app}
\end{equation}
\pagebreak

\section{Appendix: NKPC Linearization}\label{Apnd_nkpc-derivation}
\setcounter{figure}{0}
\renewcommand{\thefigure}{F\arabic{figure}}

We linearize the two sectoral pricing equations around a deterministic
zero-inflation steady state, and then combine the resulting first-order
conditions to obtain the aggregate NKPC used in the main text. A bar denotes
a deterministic steady-state value and a hat denotes a log deviation from
that steady state:
\[
\widehat X_t
\equiv
\log\left(\frac{X_t}{\bar X}\right).
\]
We also define
\[
\Gamma_\gamma
\equiv
\gamma^\gamma(1-\gamma)^{1-\gamma},
\qquad
Q_t\equiv\frac{Y_t}{C_t},
\qquad
\bar Q(\phi)\equiv\frac{\bar Y(\phi)}{\bar C(\phi)}.
\]

\paragraph{Formal-sector NKPC.}

The nonlinear formal-sector pricing equation can be written as
\begin{equation}
\Pi_{F,t}(\Pi_{F,t}-1)
=
\beta\mathbf E_t
\left[
\Pi_{F,t+1}(\Pi_{F,t+1}-1)
\right]
+
\frac{\gamma}{\psi_F}Q_t B_{F,t},
\label{eq:app_nkpc_formal_nonlinear}
\end{equation}
where
\begin{equation}
B_{F,t}
\equiv
\frac{\epsilon\mu_{F,t}}{A\Gamma_\gamma}
TT_t^{1-\gamma}
\phi^{-\frac{\epsilon}{\epsilon-1}}
-
\frac{\epsilon-1}{\phi}.
\label{eq:app_BF}
\end{equation}

At the deterministic steady state,
\[
\bar\Pi_F=1.
\]
Hence the left-hand side of equation~\eqref{eq:app_nkpc_formal_nonlinear}
and its forward-looking counterpart are both zero, implying
\[
\bar B_F=0.
\]
Therefore,
\begin{equation}
\frac{\epsilon\bar\mu_F}{A\Gamma_\gamma}
\bar{TT}^{\,1-\gamma}
\phi^{-\frac{\epsilon}{\epsilon-1}}
=
\frac{\epsilon-1}{\phi}.
\label{eq:app_formal_ss_condition}
\end{equation}

Next, define
\[
\mathcal G(\Pi)\equiv\Pi(\Pi-1).
\]
Since
\[
\Pi_{F,t}=1+\pi_{F,t},
\]
we have
\[
\mathcal G(\Pi_{F,t})
=
(1+\pi_{F,t})\pi_{F,t}
=
\pi_{F,t}+\pi_{F,t}^2.
\]
Discarding second-order terms gives
\begin{equation}
\mathcal G(\Pi_{F,t})\approx\pi_{F,t},
\qquad
\mathbf E_t\mathcal G(\Pi_{F,t+1})
\approx
\mathbf E_t\pi_{F,t+1}.
\label{eq:app_formal_rotemberg_linear}
\end{equation}

For the terms-of-trade term, the first-order approximation is
\[
TT_t
\approx
\bar{TT}(1+\widehat{TT}_t),
\]
and therefore
\[
TT_t^{1-\gamma}
\approx
\bar{TT}^{\,1-\gamma}
\left[
1+(1-\gamma)\widehat{TT}_t
\right].
\]
Similarly,
\[
\mu_{F,t}
\approx
\bar\mu_F(1+\widehat\mu_{F,t}).
\]
Multiplying the two expressions and dropping the product of deviations gives
\[
\mu_{F,t}TT_t^{1-\gamma}
\approx
\bar\mu_F\bar{TT}^{\,1-\gamma}
\left[
1+\widehat\mu_{F,t}
+(1-\gamma)\widehat{TT}_t
\right].
\]

Substituting this approximation into equation~\eqref{eq:app_BF} and using
the steady-state condition~\eqref{eq:app_formal_ss_condition}, we obtain
\begin{equation}
B_{F,t}
\approx
\frac{\epsilon-1}{\phi}
\left[
\widehat\mu_{F,t}
+
(1-\gamma)\widehat{TT}_t
\right].
\label{eq:app_BF_linear}
\end{equation}

Importantly, although $Q_t=Y_t/C_t$ is time-varying, its first-order
deviation does not enter equation~\eqref{eq:app_BF_linear}. This follows
because the steady-state pricing bracket satisfies $\bar B_F=0$:
\[
d(Q_FB_F)
=
\bar B_F\,dQ_t
+
\bar Q\,dB_{F,t}
=
\bar Q\,dB_{F,t}.
\]
Thus only the steady-state ratio $\bar Q(\phi)$ enters the linearized
formal-sector NKPC.

Combining equations
\eqref{eq:app_nkpc_formal_nonlinear},
\eqref{eq:app_formal_rotemberg_linear},
and \eqref{eq:app_BF_linear} gives
\begin{equation}
\pi_{F,t}
=
\beta\mathbf E_t\pi_{F,t+1}
+
\kappa_F(\phi)
\left[
\widehat\mu_{F,t}
+
(1-\gamma)\widehat{TT}_t
\right],
\label{eq:app_formal_linear}
\end{equation}
where
\begin{equation}
\kappa_F(\phi)
\equiv
\frac{\gamma(\epsilon-1)}
{\psi_F\phi}
\frac{\bar Y(\phi)}{\bar C(\phi)}.
\label{eq:app_kappaF}
\end{equation}

\paragraph{Informal-sector NKPC.}

The nonlinear informal-sector pricing equation is
\begin{equation}
\Pi_{I,t}(\Pi_{I,t}-1)
=
\beta\mathbf E_t
\left[
\Pi_{I,t+1}(\Pi_{I,t+1}-1)
\right]
+
\frac{1-\gamma}{\psi_I}Q_t B_{I,t},
\label{eq:app_nkpc_informal_nonlinear}
\end{equation}
where
\begin{equation}
B_{I,t}
\equiv
\frac{\epsilon\mu_{I,t}}{A\Gamma_\gamma}
TT_t^{-\gamma}
(1-\phi)^{-\frac{\epsilon}{\epsilon-1}}
-
\frac{\epsilon-1}{1-\phi}.
\label{eq:app_BI}
\end{equation}

At the zero-inflation steady state,
\[
\bar B_I=0,
\]
and hence
\begin{equation}
\frac{\epsilon\bar\mu_I}{A\Gamma_\gamma}
\bar{TT}^{-\gamma}
(1-\phi)^{-\frac{\epsilon}{\epsilon-1}}
=
\frac{\epsilon-1}{1-\phi}.
\label{eq:app_informal_ss_condition}
\end{equation}

Using
\[
TT_t^{-\gamma}
\approx
\bar{TT}^{-\gamma}
\left[
1-\gamma\widehat{TT}_t
\right]
\]
and
\[
\mu_{I,t}
\approx
\bar\mu_I(1+\widehat\mu_{I,t}),
\]
we obtain
\[
\mu_{I,t}TT_t^{-\gamma}
\approx
\bar\mu_I\bar{TT}^{-\gamma}
\left[
1+\widehat\mu_{I,t}
-\gamma\widehat{TT}_t
\right].
\]
Using the steady-state condition then gives
\begin{equation}
B_{I,t}
\approx
\frac{\epsilon-1}{1-\phi}
\left[
\widehat\mu_{I,t}
-
\gamma\widehat{TT}_t
\right].
\label{eq:app_BI_linear}
\end{equation}

As in the formal sector, $\bar B_I=0$ implies that the time-varying
component of $Q_t=Y_t/C_t$ does not enter the first-order pricing equation.
Hence,
\begin{equation}
\pi_{I,t}
=
\beta\mathbf E_t\pi_{I,t+1}
+
\kappa_I(\phi)
\left[
\widehat\mu_{I,t}
-
\gamma\widehat{TT}_t
\right],
\label{eq:app_informal_linear}
\end{equation}
where
\begin{equation}
\kappa_I(\phi)
\equiv
\frac{(1-\gamma)(\epsilon-1)}
{\psi_I(1-\phi)}
\frac{\bar Y(\phi)}{\bar C(\phi)}.
\label{eq:app_kappaI}
\end{equation}

\paragraph{Aggregation.}

The aggregate price index implies
\[
\Pi_t
=
\Pi_{F,t}^{\gamma}
\Pi_{I,t}^{1-\gamma}.
\]
Linearizing around $\bar\Pi_F=\bar\Pi_I=1$ yields
\begin{equation}
\pi_t
=
\gamma\pi_{F,t}
+
(1-\gamma)\pi_{I,t}.
\label{eq:app_aggregate_inflation}
\end{equation}

Multiplying equation~\eqref{eq:app_formal_linear} by $\gamma$ and
equation~\eqref{eq:app_informal_linear} by $(1-\gamma)$, and adding, gives
\begin{equation}
\pi_t-\beta\mathbf E_t\pi_{t+1}
=
\Lambda_F(\phi)\widehat\mu_{F,t}
+
\Lambda_I(\phi)\widehat\mu_{I,t}
+
\Lambda_{TT}(\phi)\widehat{TT}_t,
\label{eq:app_linear_aggregate}
\end{equation}
where
\begin{equation}
\Lambda_F(\phi)
=
\gamma\kappa_F(\phi)
=
\frac{\gamma^2(\epsilon-1)}
{\psi_F\phi}
\frac{\bar Y(\phi)}{\bar C(\phi)},
\label{eq:app_LambdaF}
\end{equation}
\begin{equation}
\Lambda_I(\phi)
=
(1-\gamma)\kappa_I(\phi)
=
\frac{(1-\gamma)^2(\epsilon-1)}
{\psi_I(1-\phi)}
\frac{\bar Y(\phi)}{\bar C(\phi)},
\label{eq:app_LambdaI}
\end{equation}
and
\begin{equation}
\Lambda_{TT}(\phi)
=
\gamma(1-\gamma)
\left[
\kappa_F(\phi)-\kappa_I(\phi)
\right].
\label{eq:app_LambdaTT}
\end{equation}

\subsection{Comparative Statics of the Terms-of-Trade Component}
\label{app:TT_comparative_statics}

The terms-of-trade component of the linearized aggregate NKPC is
\[
\Lambda_{TT}(\phi)\widehat{TT}_t,
\]
where
\[
\Lambda_{TT}(\phi)
=
\gamma(1-\gamma)
\left[
\kappa_F(\phi)-\kappa_I(\phi)
\right].
\]
Unlike $\kappa_A(\phi)$, which summarizes the aggregate marginal-cost
loadings (or coefficients), $\Lambda_{TT}(\phi)$ determines the loading on the (deviation)
of the terms of trade term. We therefore distinguish the effect of formality
on the coefficient of $\hat{TT}$ from its effect on the realized TT-induced shift.\\

Allowing the steady-state output-consumption ratio to vary with formality,
write
\[
\bar Q(\phi)
\equiv
\frac{\bar Y(\phi)}{\bar C(\phi)}
\]
and define
\[
g_Q(\phi)
\equiv
\frac{d}{d\phi}\log\bar Q(\phi).
\]
Using
\[
\kappa_F(\phi)
=
\frac{\gamma(\epsilon-1)}
{\psi_F}
\frac{\bar Q(\phi)}{\phi},
\qquad
\kappa_I(\phi)
=
\frac{(1-\gamma)(\epsilon-1)}
{\psi_I}
\frac{\bar Q(\phi)}{1-\phi},
\]
The TT loading can be written as
\begin{equation}
\Lambda_{TT}(\phi)
=
\gamma(1-\gamma)(\epsilon-1)\bar Q(\phi)
\left[
\frac{\gamma}{\psi_F\phi}
-
\frac{1-\gamma}{\psi_I(1-\phi)}
\right].
\label{eq:app_LambdaTT_general}
\end{equation}

\noindent For convenience, define
\begin{equation}
D(\phi)
\equiv
\frac{\gamma}{\psi_F\phi}
-
\frac{1-\gamma}{\psi_I(1-\phi)}.
\label{eq:app_DTT}
\end{equation}
\noindent Then
\[
\Lambda_{TT}(\phi)
=
\gamma(1-\gamma)(\epsilon-1)
\bar Q(\phi)D(\phi).
\]

\noindent Taking the derivative with respect to $\phi$ gives
\begin{align}
\frac{d\Lambda_{TT}(\phi)}{d\phi}
&=
\gamma(1-\gamma)(\epsilon-1)\bar Q(\phi)
\left[
g_Q(\phi)D(\phi)+D'(\phi)
\right],
\label{eq:app_LambdaTT_derivative}
\end{align}
where
\begin{equation}
D'(\phi)
=
-\frac{\gamma}{\psi_F\phi^2}
-
\frac{1-\gamma}
{\psi_I(1-\phi)^2}
<0.
\label{eq:app_DTT_prime}
\end{equation}

Hence, in the general case, the sign of the change in the TT loading is
determined by
\begin{equation}
\frac{d\Lambda_{TT}(\phi)}{d\phi}>0
\quad\Longleftrightarrow\quad
g_Q(\phi)
\left[
\frac{\gamma}{\psi_F\phi}
-
\frac{1-\gamma}{\psi_I(1-\phi)}
\right]
>
\frac{\gamma}{\psi_F\phi^2}
+
\frac{1-\gamma}
{\psi_I(1-\phi)^2},
\label{eq:app_TT_loading_positive}
\end{equation}
with the reverse inequality determining
$d\Lambda_{TT}(\phi)/d\phi<0$.\\




The expression highlights two distinct channels. First, the direct
sectoral-composition effect changes the relative formal and informal
pricing coefficients. Second, the change in the deterministic
steady-state output-consumption ratio, captured by $g_Q(\phi)$,
scales the TT loading through $\bar Q(\phi)$.

The actual terms-of-trade contribution to the aggregate NKPC is
defined as
\begin{equation}
B_{TT}(\phi,t)
\equiv
\Lambda_{TT}(\phi)\widehat{TT}_t(\phi).
\label{eq:app_BTT}
\end{equation}

When comparing equilibrium responses across economies with different
degrees of formality, the total derivative is
\begin{equation}
\frac{d B_{TT}(\phi,t)}{d\phi}
=
\underbrace{
\frac{d\Lambda_{TT}(\phi)}{d\phi}
\widehat{TT}_t(\phi)
}_{\text{change in the TT loading}}
+
\underbrace{
\Lambda_{TT}(\phi)
\frac{d\widehat{TT}_t(\phi)}{d\phi}
}_{\text{change in the equilibrium TT deviation}}.
\label{eq:app_BTT_derivative}
\end{equation}

\noindent
The first term captures the direct change in the sensitivity of
aggregate inflation to terms-of-trade movements, holding the
terms-of-trade deviation fixed. The second term captures the
additional general-equilibrium effect arising because the
terms-of-trade response to a given shock may itself change
with the degree of formality.

Consequently, an increase in formality shifts the conditional
position of the aggregate NKPC upward when
\begin{equation}
\frac{d B_{TT}(\phi,t)}{d\phi}>0,
\end{equation}
and downward when
\begin{equation}
\frac{d B_{TT}(\phi,t)}{d\phi}<0.
\end{equation}

These conditions apply to the total TT contribution along the
equilibrium response to a shock. In general, the direction
of the shift cannot be determined from the change in the
TT loading alone, since the two components of the total
derivative may reinforce or offset each other.

At the deterministic steady state of each economy,
$\widehat{TT}_t(\phi)=0$. Hence, the TT contribution
vanishes at the steady state, and the shift discussed
above is relevant for nonzero deviations from steady
state, such as those following a monetary policy shock.

\noindent The benchmark with a fixed steady-state output-consumption ratio provides
a sharper analytical result. If
\[
g_Q(\phi)=0,
\]
then
\begin{equation}
\frac{d\Lambda_{TT}(\phi)}{d\phi}
=
-\gamma(1-\gamma)(\epsilon-1)\bar Q
\left[
\frac{\gamma}{\psi_F\phi^2}
+
\frac{1-\gamma}
{\psi_I(1-\phi)^2}
\right]
<0.
\label{eq:app_TT_loading_fixedQ}
\end{equation}

\noindent Thus, holding $\bar Y/\bar C$ fixed, an increase in formality
unambiguously reduces the coefficient on the terms-of-trade deviation.
\begin{equation}
\frac{d B_{TT}}{d\phi}
=
\frac{d\Lambda_{TT}}{d\phi}\widehat{TT}_t,
\end{equation}
so that
\begin{equation}
\widehat{TT}_t>0
\quad\Longrightarrow\quad
\frac{d B_{TT}}{d\phi}<0,
\end{equation}
whereas
\begin{equation}
\widehat{TT}_t<0
\quad\Longrightarrow\quad
\frac{d B_{TT}}{d\phi}>0.
\end{equation}

\noindent The comparative statics of formality can therefore be summarized by
three channels:
\[
\phi
\longrightarrow
\kappa_A(\phi)
\longrightarrow
\text{rotation of the NKPC},
\]
\[
\phi
\longrightarrow
\Lambda_{TT}(\phi),\,\widehat{TT}_t
\longrightarrow
\text{shift in the NKPC},
\]
and
\[
\phi
\longrightarrow
\frac{\bar Y(\phi)}{\bar C(\phi)}
\longrightarrow
\Lambda_F(\phi),\,\Lambda_I(\phi),\,\Lambda_{TT}(\phi).
\]

Hence, when the steady-state output-consumption ratio varies with
formality, a change in $\phi$ can affect both the slope and the position
of the aggregate NKPC. The slope is governed by the aggregate
marginal-cost loading $\kappa_A(\phi)$, while the conditional position
of the curve is additionally affected by the terms-of-trade component
$\Lambda_{TT}(\phi)\widehat{TT}_t$.
}

\subsection{Proof of Proposition~\ref{prop:formality_nkpc}}
\label{proof_propn1}

To summarize the response of the aggregate marginal-cost coefficients to
formality, define
\begin{equation}
\kappa_A(\phi)
\equiv
\Lambda_F(\phi)+\Lambda_I(\phi).
\label{eq:app_kappaA}
\end{equation}
Hence,
\begin{equation}
\kappa_A(\phi)
=
(\epsilon-1)\bar Q(\phi)
\left[
\frac{\gamma^2}{\psi_F\phi}
+
\frac{(1-\gamma)^2}{\psi_I(1-\phi)}
\right].
\label{eq:app_kappaA_general}
\end{equation}

\noindent Let
\begin{equation}
H(\phi)
\equiv
\frac{\gamma^2}{\psi_F\phi}
+
\frac{(1-\gamma)^2}
{\psi_I(1-\phi)}.
\label{eq:app_H}
\end{equation}
Then
\[
\kappa_A(\phi)
=
(\epsilon-1)\bar Q(\phi)H(\phi).
\]

\noindent Define
\begin{equation}
g_Q(\phi)
\equiv
\frac{d}{d\phi}\log\bar Q(\phi)
=
\frac{d}{d\phi}
\log\left(
\frac{\bar Y(\phi)}{\bar C(\phi)}
\right).
\label{eq:app_gQ}
\end{equation}

\noindent Taking the logarithmic derivative gives
\begin{equation}
\frac{1}{\kappa_A(\phi)}
\frac{d\kappa_A(\phi)}{d\phi}
=
g_Q(\phi)
+
\frac{H'(\phi)}{H(\phi)},
\label{eq:app_kappa_derivative}
\end{equation}
where
\begin{equation}
H'(\phi)
=
-\frac{\gamma^2}{\psi_F\phi^2}
+
\frac{(1-\gamma)^2}
{\psi_I(1-\phi)^2}.
\label{eq:app_Hprime}
\end{equation}

\noindent Therefore,
\begin{equation}
\frac{d\kappa_A(\phi)}{d\phi}>0
\quad\Longleftrightarrow\quad
g_Q(\phi)
>
-\frac{H'(\phi)}{H(\phi)}.
\label{eq:app_positive_condition}
\end{equation}

The endogenous threshold $\phi^\ast_{GE}$ is defined by
\begin{equation}
\boxed{
g_Q(\phi^\ast_{GE})
+
\frac{H'(\phi^\ast_{GE})}
     {H(\phi^\ast_{GE})}
=0.
}
\label{eq:app_phiGE}
\end{equation}

\noindent As a benchmark, suppose that $\bar Y/\bar C$ is held fixed. Then
$g_Q(\phi)=0$, and the threshold $\phi^\ast_0$ satisfies
\[
H'(\phi^\ast_0)=0,
\]
which gives
\begin{equation}
\phi^\ast_0
=
\frac{
\gamma\sqrt{\psi_I}
}{
(1-\gamma)\sqrt{\psi_F}
+
\gamma\sqrt{\psi_I}
}.
\label{eq:app_phi0}
\end{equation}

\noindent At this benchmark threshold,
\[
H'(\phi^\ast_0)=0.
\]
Evaluating the general derivative in equation~\eqref{eq:app_kappa_derivative}
at $\phi^\ast_0$ therefore gives
\begin{equation}
\left.
\frac{1}{\kappa_A}
\frac{d\kappa_A}{d\phi}
\right|_{\phi=\phi^\ast_0}
=
g_Q(\phi^\ast_0).
\label{eq:app_threshold_direction}
\end{equation}

\noindent Suppose that the aggregate marginal-cost slope
coefficient has a unique interior minimum and that its
derivative changes sign from negative to positive at
that minimum. Since $H'(\phi^\ast_0)=0$, the sign of
the derivative of $\kappa_A$ at the fixed-$\bar Q$
threshold is determined by $g_Q(\phi^\ast_0)$.
Consequently,
\begin{equation}
g_Q(\phi^\ast_0)>0
\quad\Longrightarrow\quad
\phi^\ast_{GE}<\phi^\ast_0,
\end{equation}
whereas
\begin{equation}
g_Q(\phi^\ast_0)<0
\quad\Longrightarrow\quad
\phi^\ast_{GE}>\phi^\ast_0.
\end{equation}
If $g_Q(\phi^\ast_0)=0$, the benchmark threshold
remains a stationary point of the general-equilibrium
slope coefficient.

\begin{figure}[htbp!]

\begin{tikzpicture}[scale=0.80]

    \draw[->] (0,0) -- (9.4,0) node[right] {$\phi$};
    \draw[->] (0,0) -- (0,5.2) node[above] {$\kappa_A(\phi)$};

    \draw[
        domain=0.9:8.1,
        smooth,
        variable=\x,
        thick,
        dashed
    ]
    plot
    ({\x},
     {1.15 + 3.8/(\x+0.4) + 3.8/(9.4-\x)});

    \draw[
        domain=0.9:8.1,
        smooth,
        variable=\x,
        thick
    ]
    plot
    ({\x},
     {0.95
      + 3.3/(\x+0.4)
      + 5.0/(9.4-\x)});

    \draw[dash dot] (3.35,0) -- (3.35,2.08);
    \fill (3.35,2.08) circle (1.4pt);
    \node[below=5pt] at (3.35,0) {$\phi^\ast_{GE}$};

    \draw[dotted] (4.5,0) -- (4.5,2.19);
    \fill (4.5,2.19) circle (1.4pt);
    \node[below=5pt] at (4.5,0) {$\phi^\ast_0$};

    \draw[->,thick] (4.15,0.72) -- (3.65,0.72);
    \node[above] at (3.90,0.72) {$g_Q>0$};

    \begin{scope}[shift={(7.65,2.25)}]
        \draw[thick] (0,0) -- (0.8,0);
        \node[anchor=west] at (0.95,0)
        {changing $\bar Y(\phi)/\bar C(\phi)$};

        \draw[thick,dashed] (0,-0.55) -- (0.8,-0.55);
        \node[anchor=west] at (0.95,-0.55)
        {fixed $\bar Y/\bar C$};
    \end{scope}

\end{tikzpicture}
\caption{Effect on the slope coefficient if \(g_Q>0\)}
\end{figure}

\begin{figure}[htbp!]

\begin{tikzpicture}[scale=0.72]

    \draw[->] (0,0) -- (9.4,0) node[right] {$\phi$};
    \draw[->] (0,0) -- (0,5.2) node[above] {$\kappa_A(\phi)$};

    \draw[domain=0.9:8.1,smooth,variable=\x,thick,dashed]
    plot ({\x},{1.15 + 3.8/(\x+0.4) + 3.8/(9.4-\x)});

    \draw[domain=0.9:8.1,smooth,variable=\x,thick]
    plot ({\x},{1.30 + 4.8/(\x+0.4) + 3.2/(9.4-\x)});

    \draw[dotted] (4.5,0) -- (4.5,2.19);
    \fill (4.5,2.19) circle (1.4pt);
    \node[below=5pt] at (4.5,0) {$\phi^\ast_0$};

    \draw[dash dot] (5.65,0) -- (5.65,2.08);
    \fill (5.65,2.08) circle (1.4pt);
    \node[below=5pt] at (5.65,0) {$\phi^\ast_{GE}$};

    \draw[->,thick] (4.85,0.72) -- (5.35,0.72);
    \node[above] at (5.10,0.72) {$g_Q<0$};

    \begin{scope}[shift={(7.45,1.25)}]
        \draw[thick] (0,0) -- (0.8,0);
        \node[anchor=west] at (0.95,0)
        {changing $\bar Y(\phi)/\bar C(\phi)$};

        \draw[thick,dashed] (0,-0.55) -- (0.8,-0.55);
        \node[anchor=west] at (0.95,-0.55)
        {fixed $\bar Y/\bar C$};
    \end{scope}

\end{tikzpicture}
    \caption{Effect on the slope coefficient if \(g_Q<0\) > 0}
\end{figure}

\noindent The terms-of-trade component can be treated separately. From
\[
\Lambda_{TT}(\phi)
=
\gamma(1-\gamma)
\left[
\kappa_F(\phi)-\kappa_I(\phi)
\right],
\]
and
\[
\kappa_F(\phi)
=
\frac{\gamma(\epsilon-1)}
{\psi_F}
\frac{\bar Q(\phi)}{\phi},
\qquad
\kappa_I(\phi)
=
\frac{(1-\gamma)(\epsilon-1)}
{\psi_I}
\frac{\bar Q(\phi)}{1-\phi},
\]
we obtain
\begin{equation}
\Lambda_{TT}(\phi)
=
\gamma(1-\gamma)(\epsilon-1)\bar Q(\phi)
\left[
\frac{\gamma}{\psi_F\phi}
-
\frac{1-\gamma}{\psi_I(1-\phi)}
\right].
\label{eq:app_LambdaTT_proof}
\end{equation}

\noindent Define
\begin{equation}
D(\phi)
\equiv
\frac{\gamma}{\psi_F\phi}
-
\frac{1-\gamma}{\psi_I(1-\phi)}.
\label{eq:app_D_proof}
\end{equation}
Then
\[
\Lambda_{TT}(\phi)
=
\gamma(1-\gamma)(\epsilon-1)
\bar Q(\phi)D(\phi).
\]
Taking the derivative with respect to $\phi$ gives
\begin{equation}
\frac{d\Lambda_{TT}(\phi)}{d\phi}
=
\gamma(1-\gamma)(\epsilon-1)\bar Q(\phi)
\left[
g_Q(\phi)D(\phi)+D'(\phi)
\right],
\label{eq:app_dLambdaTT}
\end{equation}
where
\begin{equation}
D'(\phi)
=
-\frac{\gamma}{\psi_F\phi^2}
-
\frac{1-\gamma}
{\psi_I(1-\phi)^2}
<0.
\label{eq:app_Dprime}
\end{equation}

\noindent The terms-of-trade contribution to the linearized
aggregate NKPC is defined as
\begin{equation}
B_{TT}(\phi,t)
\equiv
\Lambda_{TT}(\phi)\widehat{TT}_t(\phi),
\label{eq:app_BTT_proof}
\end{equation}
where the dependence of the equilibrium terms-of-trade
deviation on $\phi$ is made explicit.

\noindent Taking the total derivative with respect to
the degree of formality yields
\begin{equation}
\begin{split}
\frac{dB_{TT}(\phi,t)}{d\phi}
={}&
\underbrace{
\frac{d\Lambda_{TT}(\phi)}{d\phi}
\widehat{TT}_t(\phi)
}_{\text{change in the TT loading}}
\\[6pt]
&+
\underbrace{
\Lambda_{TT}(\phi)
\frac{d\widehat{TT}_t(\phi)}{d\phi}
}_{\text{equilibrium TT adjustment}}.
\end{split}
\label{eq:app_dBTT}
\end{equation}

\noindent Substituting equations
\eqref{eq:app_LambdaTT_proof} and
\eqref{eq:app_dLambdaTT} gives
\begin{equation}
\begin{split}
\frac{dB_{TT}(\phi,t)}{d\phi}
={}&
\gamma(1-\gamma)(\epsilon-1)\bar Q(\phi)
\Bigg\{
\left[
g_Q(\phi)D(\phi)+D'(\phi)
\right]\widehat{TT}_t(\phi)
\\
&\qquad\qquad+
D(\phi)
\frac{d\widehat{TT}_t(\phi)}{d\phi}
\Bigg\}.
\end{split}
\label{eq:app_dBTT_expanded}
\end{equation}

\noindent Thus, the effect of formality on the
terms-of-trade contribution depends on two channels.
The first operates through changes in the loading
$\Lambda_{TT}(\phi)$, reflecting changes in the
relative sectoral pricing sensitivities and the
steady-state output-consumption ratio. The second
operates through the endogenous response of the
terms-of-trade deviation to formality. Consequently,
the overall sign of the terms-of-trade contribution
cannot be determined from the change in the
loading alone.

\medskip

\noindent In the benchmark case where
$\bar Y/\bar C$ is held fixed, $g_Q(\phi)=0$,
so equation~\eqref{eq:app_dLambdaTT} reduces to
\begin{equation}
\frac{d\Lambda_{TT}(\phi)}{d\phi}
=
-\gamma(1-\gamma)(\epsilon-1)\bar Q
\left[
\frac{\gamma}{\psi_F\phi^2}
+
\frac{1-\gamma}{\psi_I(1-\phi)^2}
\right]
<0.
\label{eq:app_dLambdaTT_fixedQ}
\end{equation}

\noindent Therefore, holding the steady-state
output-consumption ratio fixed, greater formality
unambiguously reduces the signed loading on
the terms-of-trade deviation. Nevertheless,
the sign of the total change in $B_{TT}(\phi,t)$
remains ambiguous because it depends on both
the realized terms-of-trade deviation and its
endogenous response to formality.

\pagebreak
\section{Appendix: Model Equations } \label{Apnd_modelequations}

The model block has 29 equations and 29 variables. The complete set of equations that we have used in our calibration is as follows:
\begin{enumerate}
    \item {Euler equation for bonds}
    \begin{equation}
       \dfrac{1}{R_{t}}=\beta\mathbf{E}_{t}\left[\dfrac{C_{t}}{C_{t+1}}\dfrac{1}{1+\pi_{t+1}}\right] 
    \end{equation}
    Variables: \(\textcolor{teal}{R_{t}, C_{t},\pi_{t}}\)
  \item {Consumption Euler equation}
  \begin{equation}
      1=\beta\mathbf{E}_{t}\left[\dfrac{C_{t}}{C_{t+1}}(1-\delta+r_{t+1})\right]
  \end{equation}
  Variables: \(\textcolor{teal}{r_{t}, C_{t}}\)
  \item {Private and public formal job equivalence}
  \begin{align}
w_{p,t}
={}&
w_g z_{F,t}^{\alpha_g}
\nonumber\\
&+
(1-\lambda_g)\beta\mathbf{E}_t
\Bigg[
\frac{C_t}{C_{t+1}}
\left(
w_{p,t+1}
-
\frac{1-\lambda_p}{1-\lambda_g}
w_g z_{F,t+1}^{\alpha_g}
\right)
\left(1-f_F(\theta_{F,t+1})\right)
\Bigg].
\label{eq:pvt_pub_equv}
\end{align}
  Variables: \(\textcolor{teal}{w_{p,t}, C_{t},\theta_{f,t}}\)
  \item {Formal sector private job wage determination}


\begin{equation}
\begin{aligned}
w_{p,t}
={}&
\varphi_F
\frac{\alpha_F}{1-\alpha_F}
r_t k_{F,t}
\\[4pt]
&+
(1-\varphi_F)
\frac{(1-\lambda_p)(1-\lambda_g)}
{\lambda_p-\lambda_g}
\beta E_t
\left[
\frac{C_t}{C_{t+1}}
\left(
w_{p,t+1}
-
\frac{1-\lambda_p}{1-\lambda_g}
\bar w_g z_{F,t+1}^{\alpha_g}
f_F(\theta_{F,t+1})
\right)
\right].
\end{aligned}
\label{eq:app_formal_wage}
\end{equation}

\noindent
Variables: \textcolor{teal}{
$w_{p,t}$, $r_t$, $k_{F,t}$,
$C_t$, $\theta_{F,t}$.}

  \item {Labor demand equation (formal sector private firms')}
  \begin{align}
\frac{w_{p,t}}{z_{F,t}}
={}&
\frac{\alpha_F}{1-\alpha_F}
\frac{r_t k_{F,t}}{z_{F,t}}
-
\frac{\chi_F\bar z_F}
{q_F(\theta_{F,t})}
\nonumber\\
&+
(1-\lambda_p)\beta\mathbf{E}_t
\Bigg[
\frac{C_t}{C_{t+1}}
\frac{\chi_F\bar z_F}
{q_F(\theta_{F,t+1})}
\frac{z_{F,t+1}}{z_{F,t}}
\Bigg].
\label{eq:foc_formal_firm}
\end{align}
  Variables: \(\textcolor{teal}{w_{p,t}, r_{t},k_{F,t},C_{t},\theta_{F,t}}\)
  \item {Public sector labor demand equation}
  {\color{black}
  \begin{equation} 
      \frac{\phi L_{g,t}}{z_{F,t}}=\left(\dfrac{\Bar{w}_{g}}{\Bar{z}_{g}\alpha_{g}}\right)^{\dfrac{1}{\alpha_{g}-1}}
  \end{equation}
  }
  Variable: \(\textcolor{teal}{L_{g,t}}\)
  \item {Dynamic labor supply constraint in the formal sector}
  \begin{align}
L_{p,t}+L_{g,t}
={}&
(1-\lambda_p)L_{p,t-1}
+
(1-\lambda_g)L_{g,t-1}
\nonumber\\
&+
f_F(\theta_{F,t})
\Big[
1
-
(1-\lambda_p)L_{p,t-1}
-
(1-\lambda_g)L_{g,t-1}
\Big].
\label{eq:dynamic_labor_supply}
\end{align}
  Variables: \(\textcolor{teal}{L_{p,t},L_{g,t},\theta_{F,t}}\)
  \item {Per capita capital to total capital demand}
  \begin{equation}
      K_{t}=L_{p,t}k_{f,t}
  \end{equation}
  Variables: \(\textcolor{teal}{L_{p,t},k_{f,t},K_{t}}\)
  \item {Production function for formal sector}
  \begin{equation}
      Y_{F,t}=\Bar{z}_F z_{F,t}L_{p,t}^{\alpha_{F}}K_{t}^{1-\alpha_{F}}
      \label{eq:formal_output}
  \end{equation}
  Variables: \(\textcolor{teal}{Y_{F,t},L_{p,t},K_{t}}\)
  \item {Vacancy posting for private job in the formal sector}
  \begin{equation}
V_{p,t}
=
\frac{
L_{p,t}-(1-\lambda_p)L_{p,t-1}
}{
q_F(\theta_{F,t})
}.
\label{eq:vacancy_formal_equation}
\end{equation}
  Variables: \(\textcolor{teal}{V_{p,t}, L_{p,t},\theta_{F,t}}\)
  \item {Vacancy posting for public job in the formal sector}
  \begin{equation}
V_{g,t}
=
\frac{
L_{g,t}-(1-\lambda_g)L_{g,t-1}
}{
q_F(\theta_{F,t})
}.
\end{equation}
  Variables: \(\textcolor{teal}{V_{g,t}, L_{g,t},\theta_{F,t}}\)
  \item {Total formal vacancy}
  \begin{equation}
      V_{F,t}=V_{p,t}+V_{g,t}
  \end{equation}
  Variables: \(\textcolor{teal}{V_{F,t}, V_{p,t},V_{g,t}}\)
  \item {Informal sector, casual and self-employed job equivalence}
     \begin{align}
w_{c,t}
={}&
\frac{w_{s,t}}{f_I(\theta_{I,t})}
\nonumber\\
&-
(1-\lambda_c)\beta\mathbf{E}_t
\Bigg[
\frac{C_t}{C_{t+1}}
\frac{w_{s,t+1}}{f_I(\theta_{I,t+1})}
\left(
1-f_I(\theta_{I,t+1})
\right)
\Bigg].
\label{eq:self_wage_det}
\end{align}
  Variables: \(\textcolor{teal}{w_{c,t}, w_{s,t},c_{t},\theta_{I,t}}\)
  \item {Casual wage determination}
  \begin{align}
      w_{c,t}=\varphi_{I}\dfrac{\alpha_{I}}{1-\alpha_{I}}w_{s,t}L_{I,t}+(1-\varphi_{I})(1-\lambda_{c})\beta\mathbf{E}_{t}\left[\dfrac{C_{t}}{C_{t+1}}w_{s,t+1}\right]
      \label{eq:casual_wage_det}
  \end{align}
  Variables: \(\textcolor{teal}{w_{c,t}, w_{s,t},C_{t},L_{I,t}}\)
  \item {Casual labor demand}
  \begin{align}
\frac{w_{c,t}}{z_{I,t}}
={}&
\frac{\alpha_I}{1-\alpha_I}
\frac{w_{s,t}}{z_{I,t}}
L_{I,t}
-
\frac{\chi_I\bar z_I}
{q_I(\theta_{I,t})}
\nonumber\\
&+
(1-\lambda_c)\beta\mathbf{E}_t
\Bigg[
\frac{C_t}{C_{t+1}}
\frac{z_{I,t+1}}{z_{I,t}}
\frac{\chi_I\bar z_I}
{q_I(\theta_{I,t+1})}
\Bigg].
\label{eq:casual_lab_demand}
\end{align}
  Variables: \(\textcolor{teal}{w_{c,t}, w_{s,t},L_{I,t},\theta_{I,t},C_t}\)
  \item {Dynamic labor supply constraint in the informal sector}
  \begin{align}
L_{c,t}
={}&
(1-\lambda_c)L_{c,t-1}
\nonumber+
\Big[
1
-
(1-\lambda_c)L_{c,t-1}
-
L_{c,t}L_{I,t}
\Big]
f_I(\theta_{I,t}).
\end{align}
  Variables: \(\textcolor{teal}{L_{c,t}, L_{I,t},\theta_{I,t}}\)
  \item {Total self-employed labor demand}
  \begin{equation}
      L_{s,t}=L_{c,t}L_{I,t}
  \end{equation}
  Variables: \(\textcolor{teal}{L_{c,t}, L_{I,t},L_{s,t}}\)
  \item {Casual vacancy posting}
  \begin{equation}
V_{c,t}
=
\frac{
L_{c,t}-(1-\lambda_c)L_{c,t-1}
}{
q_I(\theta_{I,t})
}.
\end{equation}
  Variables: \(\textcolor{teal}{V_{c,t}, L_{c,t},\theta_{I,t}}\)
  \item {Informal sector production function}
  \begin{equation}
      Y_{I,t}=\Bar{z}_I z_{I,t}L_{c,t}^{\alpha_{I}}L_{s,t}^{1-\alpha_{I}}
  \end{equation}
  Variables: \(\textcolor{teal}{Y_{I,t}, L_{s,t},L_{c,t}}\)
  \item {Law of Motion of Capital}
  \begin{equation}
      K_{t+1}=I_{t}+(1-\delta)K_{t}
  \end{equation}
  Variables: \(\textcolor{teal}{K_{t},I_{t}}\). \(K_{t}\) is the \textit{predetermined} variable
  \item {Economy-wide production function}
  \begin{equation}
      Y_{t}=A\left(\phi^{\frac{\epsilon}{\epsilon-1}}Y_{F,t}\right)^{\gamma}\left((1-\phi)^{\frac{\epsilon}{\epsilon-1}}Y_{I,t}\right)^{1-\gamma}
      \label{eq:final_prod_fn_appendix}
  \end{equation}
  Variables: \(\textcolor{teal}{Y_{t}, Y_{F,t},Y_{I,t}}\)
  \item {Consumption demand}
  {\color{black}
  \begin{equation}
  \begin{split}
      C_t=&\;Y_t-\phi\chi_F\Bar z_F z_{F,t}V_{p,t}-\phi\chi_g\Bar z_g z_{F,t}V_{g,t}
      -(1-\phi)\chi_I\Bar z_I z_{I,t}V_{c,t}-\phi I_t\\
      &-\phi\frac{\psi_F}{2}C_t\left[(1+\pi_t)\left(\frac{TT_t}{TT_{t-1}}\right)^{-(1-\gamma)}-1\right]^2\\
      &-(1-\phi)\frac{\psi_I}{2}C_t\left[(1+\pi_t)\left(\frac{TT_t}{TT_{t-1}}\right)^\gamma-1\right]^2.
  \end{split}
  \end{equation}
  }
  Variables: \(\textcolor{teal}{Y_{t}, V_{F,t},V_{g,t},C_{t},i_{t},\pi_{t}}\)




\item{Pricing Equation for Formal Sector}

\begin{align*}
&\mathcal G\!\left(
(1+\pi_t)
\left(\frac{TT_t}{TT_{t-1}}\right)^{-(1-\gamma)}
 \right)= 
\beta\mathbf E_t \Bigg[
\, \mathcal G\!\left(
 (1+\pi_{t+1})
\left(\frac{TT_{t+1}}{TT_t}\right)^{-(1-\gamma)}
\right)\Bigg]\\ &+
\frac{Y_t}{C_t}
\Bigg\{
\frac{\gamma}{\psi_F}
\left[
\frac{
\epsilon r_t TT_t^{1-\gamma}
}{
A\gamma^\gamma(1-\gamma)^{1-\gamma}
(1-\alpha_F)\bar z_F z_{F,t}k_{f,t}^{-\alpha_F}
}
\phi^{-\frac{\epsilon}{\epsilon-1}}
-
\frac{\epsilon-1}{\phi}
\right]\Bigg\}
\end{align*}
where,
\[
\mathcal G(x)\equiv x(x-1).
\]

Variables:
\(
\textcolor{teal}{
\pi_t,\,
TT_t,\,
Y_t,\,
C_t,\,
r_t,\,
k_{f,t},\,
z_{F,t}
}
\)



\item{Pricing Equation of Informal Sector}
\begin{align*}
&\mathcal G\!\left(
(1+\pi_t)
\left(\frac{TT_t}{TT_{t-1}}\right)^{\gamma}
\right) = \beta\mathbf E_t\Bigg[\mathcal G\!\left(
(1+\pi_{t+1})
\left(\frac{TT_{t+1}}{TT_t}\right)^{\gamma}
\right)
\Bigg]\\&
+\frac{Y_t}{C_t}
\Bigg\{
\frac{(1-\gamma)}{\psi_I}
\left[
\frac{
\epsilon w_{s,t}
}{
A\gamma^\gamma(1-\gamma)^{1-\gamma}
TT_t^\gamma
(1-\alpha_I)\bar z_I z_{I,t}L_{I,t}^{-\alpha_I}
}
(1-\phi)^{-\frac{\epsilon}{\epsilon-1}}
-
\frac{\epsilon-1}{1-\phi}
\right]\Bigg\}
\end{align*}

Variables:
\(
\textcolor{teal}{
\pi_t,\,
TT_t,\,
Y_t,\,
C_t,\,
w_{s,t},\,
L_{I,t},\,
z_{I,t}
}
\)

  \item{Taylor Rule}
 
  \begin{equation}
      R_{t}=R_{0}\Big(\dfrac{R_{t-1}}{R_{0}}\Big)^{\rho_{r}}(1+\pi_{t})^{\rho_{\pi}(1-\rho_{r})}\varrho_{t}
  \end{equation}
  Variables: \(\textcolor{teal}{R_{t}, \pi_{t}}\)
  \item {Real interest rate}
  \begin{equation}
      RR_{t}=\frac{R_{t}}{1+\pi_{t+1}}
  \end{equation}
  Variables: \(\textcolor{teal}{RR_{t}, R_{t},\pi_{t}}\)
  \item {Total informal sector employment}
\begin{equation}
    Inf_{emp,t}=L_{c,t}+L_{s,t}
\end{equation}
Variables: \(\textcolor{teal}{Inf_{emp,t}, L_{c,t},L_{s,t}}\)
\item {Total formal sector employment}
  \begin{equation}
       For_{emp,t}=
L_{p,t}+L_{g,t}
  \end{equation}
  Variables: \(\textcolor{teal}{For_{emp,t}, L_{p,t},L_{g,t}}\)
  \item {Stochastic discount factor}
  \vspace{0.3cm}
  \begin{equation}
      SDF_{t}=\beta\mathbf{E}_{t}\Big(\dfrac{C_{t}}{C_{t+1}}\Big)
  \end{equation}
  Variables: \(\textcolor{teal}{SDF_{t},C_{t}}\)
\end{enumerate}

\begin{itemize}
\item {Total number of variables: 29}

\item {Total equations: 29} 
    \item{Variable list}
    
    \(SDF_{t}, C_{t}, For_{emp,t}, L_{p,t}, L_{g,t},  Inf_{emp,t}, L_{c,t}, L_{s,t}, RR_{t},R_{t}, \pi_{t}, Y_{t},\\  TT_{t}, L_{I,t}, w_{s,t}, V_{F,t}, V_{g,t}, I_{t}, Y_{F,t}, Y_{I,t}, K_{t}, \theta_{I,t}, V_{c,t}, w_{c,t}, k_{f,t}, V_{p,t}, \theta_{F,t}, r_{t}, w_{p,t}   \)
\end{itemize}

\newpage
\textbf{Description of Variables}
\begin{enumerate}
    \item 
    \(SDF_{t}\): The stochastic discount factor
    \item 
    \(C_{t}\): Consumption
    \item 
    \(For_{emp,t}\): Total formal employment
    \item 
    \(L_{p,t}\): Labor in private enterprises(formal)
    \item 
    \(L_{g,t}\): Labor in public sector (public)
    \item 
    \(Inf_{emp,t}\): Total informal employment
    \item 
    \(L_{c,t}\): Casual labor
    \item 
    \(L_{s,t}\): Self-Employed labor
    \item 
    \(RR_{t}\): Real Interest rate
    \item 
    \(R_{t}\): Gross nominal interest rate on bonds
    \item 
    \( \pi_{t}\): Inflation rate
    \item 
    \(Y_{t}\): Total Output
    \item 
    \(TT_{t}\): Terms of Trade
    \item 
    \(L_{I,t}\): Ratio of self-employment to casual labor (auxiliary variable)
    \item 
    \(w_{s,t}\): Wage in self sector
    \item 
    \(V_{F,t}\): Formal vacancy rate
    \item 
    \(V_{g,t}\): Vacancy in public sector
    \item 
    \(I_{t}\): Investment rate
    \item 
    \(Y_{F,t}\): Total formal output
    \item 
    \(Y_{I,t}\): Total informal output
    \item 
    \( K_{t}\): Capital Stock
    \item 
    \(\theta_{I,t}\): Labor market tightness in informal sector
    \item 
    \(\theta_{F,t}\): Labor market tightness in formal sector
    \item 
    \(V_{c,t}\): Vacancy in casual sector
    \item 
    \(w_{c,t}\): Wages in casual sector
    \item 
    \(k_{f,t}\): Ratio of capital stock to formal labor (auxiliary variable)
    \item 
    \(V_{p,t}\): Vacancy in private sector
    \item 
    \(r_{t}\): Gross interest rate on capital (rental rate)
    \item 
    \( w_{p,t} \): Wages in private sector
\end{enumerate}

\pagebreak
\section{Baseline IRFs for Annual Frequency}

\setcounter{figure}{0}
\renewcommand{\thefigure}{G\arabic{figure}}

\begin{figure}[htbp!]
    \centering

    \subfloat[]{\includegraphics[scale=0.5]    {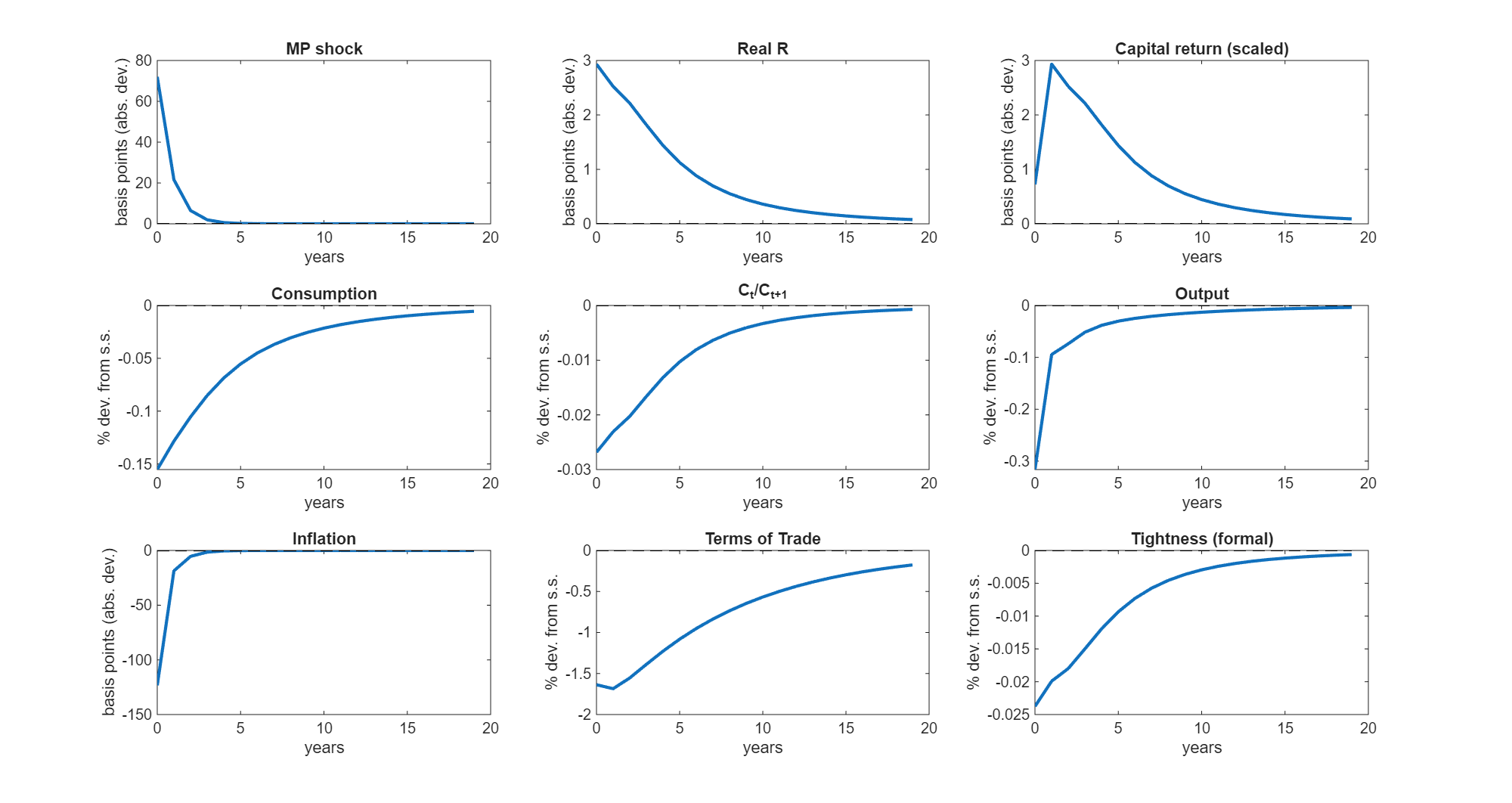}\label{fig:mp_irf_annual_1}}
    \caption{Impulse Response of a Monetary Policy Shock (continued on next page)}
    \label{fig:mp_irf_annual}
\end{figure}

\begin{figure}[htbp!]
    \ContinuedFloat
    \centering

    \setcounter{subfigure}{1}

    \subfloat[]{\includegraphics[scale=0.5]{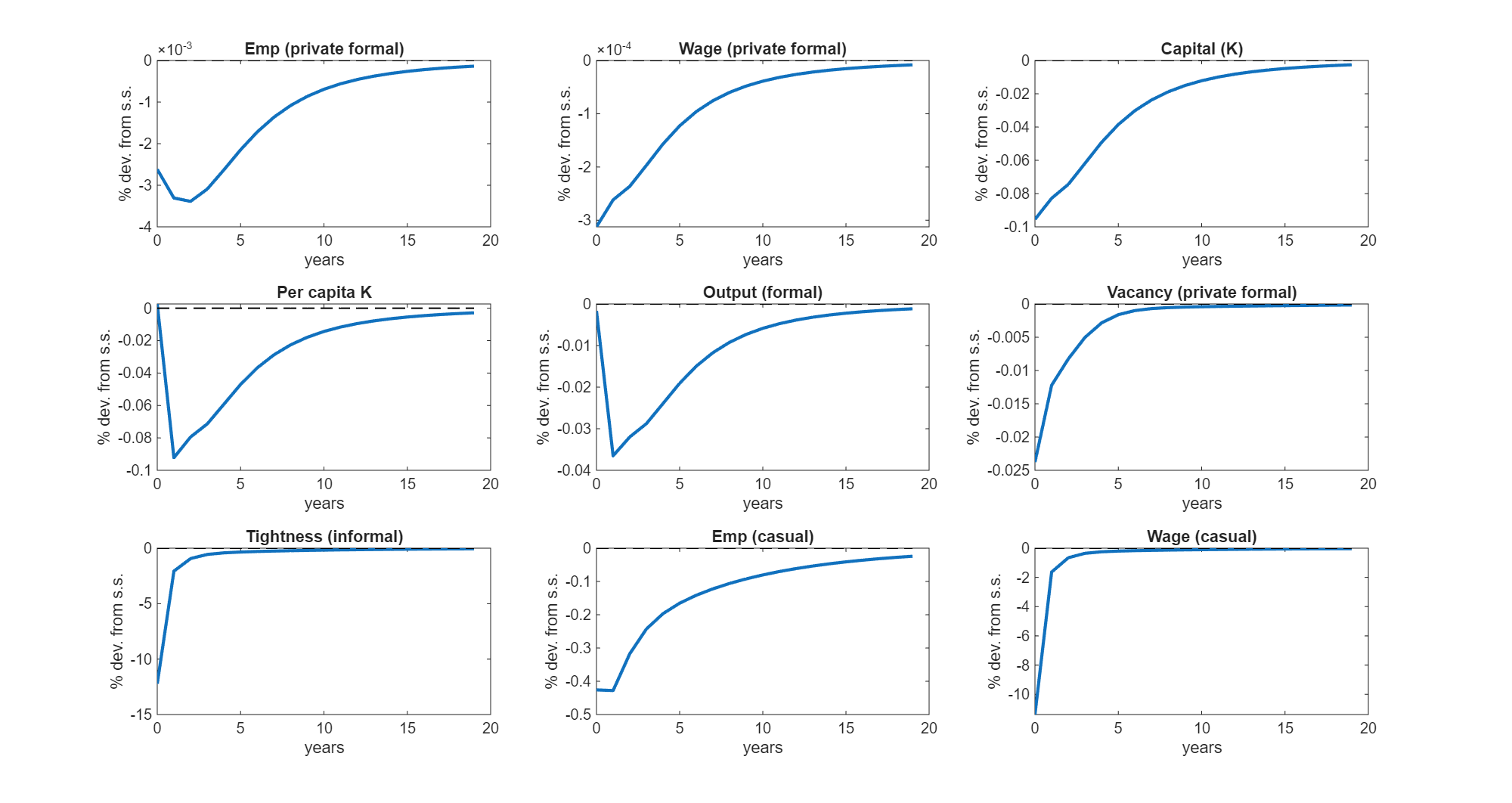}
    \label{fig:mp_irf_annual_2}}\\
    \subfloat[]{\includegraphics[scale=0.5]{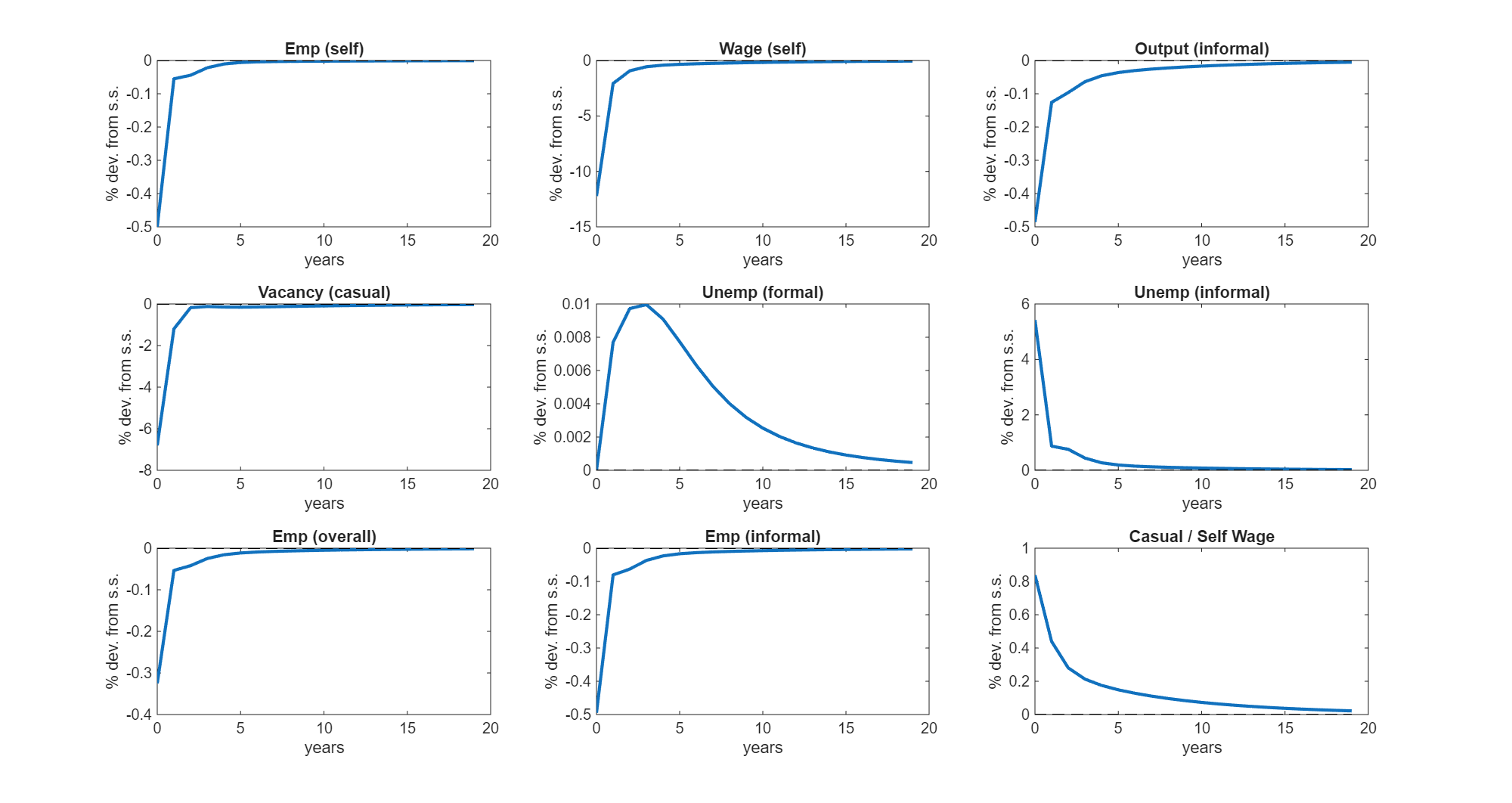}\label{fig:mp_irf_annual_3}}

    \caption{Impulse Response of a Monetary Policy Shock: Annual Frequency}
\end{figure}

The model is calibrated and solved at an annual frequency, and the impulse responses reported here are its native annual responses — no frequency conversion or interpolation is applied. The monetary-policy innovation is set to its empirically estimated size rather than to a volatility target. We measure the one-standard-deviation monetary surprise from the overnight-indexed-swap (OIS) market: it equals 0.032 of the policy rate at monthly frequency, i.e. 21 basis points, which aggregates to 72 basis points per annum $(\times \sqrt{12})$ under serially-uncorrelated monthly surprises. We therefore set 0.0072, so that the reported magnitudes correspond to empirical surprise. Rate variables (inflation, the policy rate, the interest-rate wedge, and the real rate) are reported in basis points; all other variables are in percentage deviation from steady state.

\end{document}